\documentclass[letterpaper]{article}

\usepackage[T1]{fontenc}

\usepackage{geometry}
\usepackage{setspace}

\usepackage[articletitle=true]{achemso}

\usepackage{amsmath,amssymb}   
\usepackage{xcolor}            
\usepackage{siunitx}
\usepackage{physics}
\AtBeginDocument{\RenewCommandCopy\qty\SI}  
\usepackage{booktabs}
\usepackage{lineno}
\usepackage{listings}
\usepackage{hyperref}          
\usepackage{cleveref}          
\crefname{listing}{Listing}{Listings}
\Crefname{listing}{Listing}{Listings}
\usepackage{graphicx}
\usepackage{float}
\newfloat{scheme}{htbp}{los}
\floatname{scheme}{Scheme}
\floatname{chart}{Chart}
\newfloat{graph}{htbp}{loh}

\usepackage{chemformula} 
\usepackage[version = 4]{mhchem} 

\usepackage{authblk}
\author[1, *]{Mariia Poleva}
\author[1]{Marjan Krsti\'c}
\affil[1]{Institute of Theoretical Solid State Physics,
Karlsruhe Institute of Technology (KIT),
Kaiserstr. 12, 76131 Karlsruhe, Germany}
\author[1,2,3]{Carsten Rockstuhl}
\affil[2]{Institute of Nanotechnology,
Karlsruhe Institute of Technology (KIT), Kaiserstr. 12, 76131 Karlsruhe, Germany}
\affil[3]{Center for Integrated Quantum Science and Technology (IQST), Karlsruhe Institute of Technology, Wolfgang-Gaede-Str. 1, 76131 Karlsruhe, Germany}
\author[2]{Ivan Fernandez-Corbaton}

\title{Off-Axis Circular Dichroism and Second-Harmonic Circular Dichroism in Molecular Solutions}
\date{*mariia.poleva@kit.edu}

\begin{document}

\maketitle

\begin{abstract}
Molecular chirality links structure and function. Chirality means that molecules with identical composition and connectivity can exhibit different behaviour because they have opposite handedness. Sensing the handedness is important for various applications and can be achieved using optical measurements. In the linear regime, circular dichroism (CD) probes molecular chirality in solution by measuring the often small difference in optical response to left- and right-circularly polarized light. In the nonlinear regime, second-harmonic circular dichroism (SHG-CD) probes the difference in SHG signal from molecules when excited with left- and right-circularly polarized light. SHG-CD can offer greater chiral contrast, although the second-harmonic signal from molecular solutions can be weak. The question concerning which of the two measurement techniques is more suitable has remained open so far. Here, we combine {\em ab-initio} quantum chemistry calculations with T-matrix and hyper-T-matrix theory to compare CD and SHG-CD in molecular solutions, and examine their dependence on the angle of measurement. For the molecules studied, the absolute values of SHG-CD consistently exceed those of linear CD by two orders of magnitude. Both CD and SHG-CD vary little over the detection angles for most wavelengths. We estimate how many photons would reach the detector per second and find that the rates are high enough to measure both the linear and second-harmonic signals. Accounting for pump depletion by two-photon absorption has little effect on the second-harmonic photon rates. These findings suggest that SHG-CD may offer an advantage over CD in the linear optical regime as an optical probe of chirality in molecular solutions.
\end{abstract}

\section*{Keywords}

chirality, molecular solutions, circular dichroism, second-harmonic circular dichroism, time-dependent density-functional theory, T-matrix theory

\section{Introduction}

Chirality is a form of asymmetry found throughout nature and in artificially designed structures. An object is chiral if it cannot be superimposed on its mirror image. Chirality occurs across very different length scales, with familiar examples including human hands, DNA, and other helical structures, as well as chiral molecules and engineered nanostructures. 

Pairs of chiral molecules with opposite handedness are called enantiomers. Although enantiomers have the same chemical composition, they can exhibit very different biological activity, with one enantiomer being therapeutic and the other harmful \cite{Williams1985Oct, Vargesson2015Jun}. Developing reliable sensing techniques allowing for distinguishing between enantiomers is therefore of great importance. One of the most established approaches relies on chiroptical measurements, which use the polarization of light to probe molecular chirality. Chirality can be detected either by circular dichroism (CD), which compares the strength of the response to left- and right-circularly polarized incident light that propagates through a chiral material, or by optical rotation (OR), which measures the rotation of the plane of polarization for linearly polarized incident light.

While, most typically, both CD and OR are measured along the optical axis, that is, in the forward direction of the incident beam, it is also possible to perform off-axis measurements at given scattering angles. Even though the total scattering signals are weaker than in the forward direction, such a scheme is beneficial because the measured signals do not contain the incident beam~\cite{Okuom2015Jan, Vidal2015,McArthur2025Dec, Puente2026RayOA}. When sufficient photons can be detected, the signal in off-axis measurements has the advantage of being free of the background due to the incident light \cite{Cameron2024} and also of providing chiral signatures independent of the angle of measurement, molecular concentration, and path-length \cite{Olmos2026}.

A major limitation of linear chiroptical methods is their low sensitivity, as the chiral molecular response arising from mixed electric–magnetic dipole interactions is often much weaker than the achiral electric-dipole contribution~\cite{Verreault2020Jan, Bonvicini2023May, Schellman1975Jun}. Nonlinear chiroptical methods, such as Hyper–Rayleigh scattering optical activity (HRS-OA), first predicted theoretically \cite{Andrews1979Jan}, can provide higher sensitivity \cite{Fischer2005}. Nonlinear optical activity has been measured in nanocrystals \cite{Ji2026Jul} and engineered chiral nanostructures \cite{Collins2018,Collins2019Feb,Koshelev2023Jan,Olohan2024Jul, Choi2026}. Although nonlinear signals from molecular solutions are generally much weaker than those from nanostructures, HRS-OA has also been observed experimentally for large chiral molecules using the common $90^\circ$ scattering geometry~\cite{Verreault2020Jan,Borges-Anastacio2025Jul}. HRS-OA was also computed numerically using quantum chemical methods ~\cite{Bonvicini2023May,Bonvicini2024CarvonePinene, Kaka2026Foldamers}.

In light of the diverse possibilities, it should be noted that a systematic and quantitative theoretical comparison of linear and nonlinear chirooptical techniques for molecular solutions is missing in the literature. Such a comparison is needed to establish whether enhanced chiral contrast in the nonlinear regime translates into a practical experimental advantage.

In this work, we provide such a missing piece by using a novel computational approach for the quantitative prediction and comparison of off-axis linear circular dichroism (CD) and second-harmonic generation circular dichroism (SHG-CD) in isotropic solutions of chiral molecules. We examine how both quantities vary with detection angle and estimate the photon rates at the detector to assess the feasibility of measuring SHG-CD in molecular solutions and possibly find optimal measuring conditions. We also investigate whether two-photon absorption (TPA) attenuates the second-harmonic signal enough to affect its detectability.

The methodology is based on the linear and second-harmonic dipolar responses of a single molecule, which are computed using linear~\cite{waterman1965matrix} and nonlinear~\cite{Zerulla2024Feb, Sekulic2025} T-matrix methods, respectively. For the latter, we use the hyper-T-matrix introduced by Zerulla et al~\cite{Zerulla2024Feb}. The response of a single molecule is averaged over molecular orientations to mimic the isotropic solutions. The molecular T-matrix and hyper-T-matrix are obtained, respectively, from the linear polarizability computed with time-dependent density functional theory (TD-DFT), and from the non-linear hyper-polarizability computed with TD-DFT and sum-over-states.

For the chiral solutions studied, our calculations show that SHG-CD consistently exceeds linear CD in signal strength by two orders of magnitude and that both quantities vary only weakly with detection angle for most wavelengths. In contrast, a strong angle dependence, including sign changes, is found when linearly polarized incident light and polarization analysis are used for sensing chiral molecules. The estimated photon rates confirm that both the linear and second-harmonic signals should be detectable in an experiment. For the studied systems, TPA has little effect on the predicted second-harmonic photon rates.

\begin{figure}[htbp]
    \centering
    \includegraphics[width=0.52\linewidth]{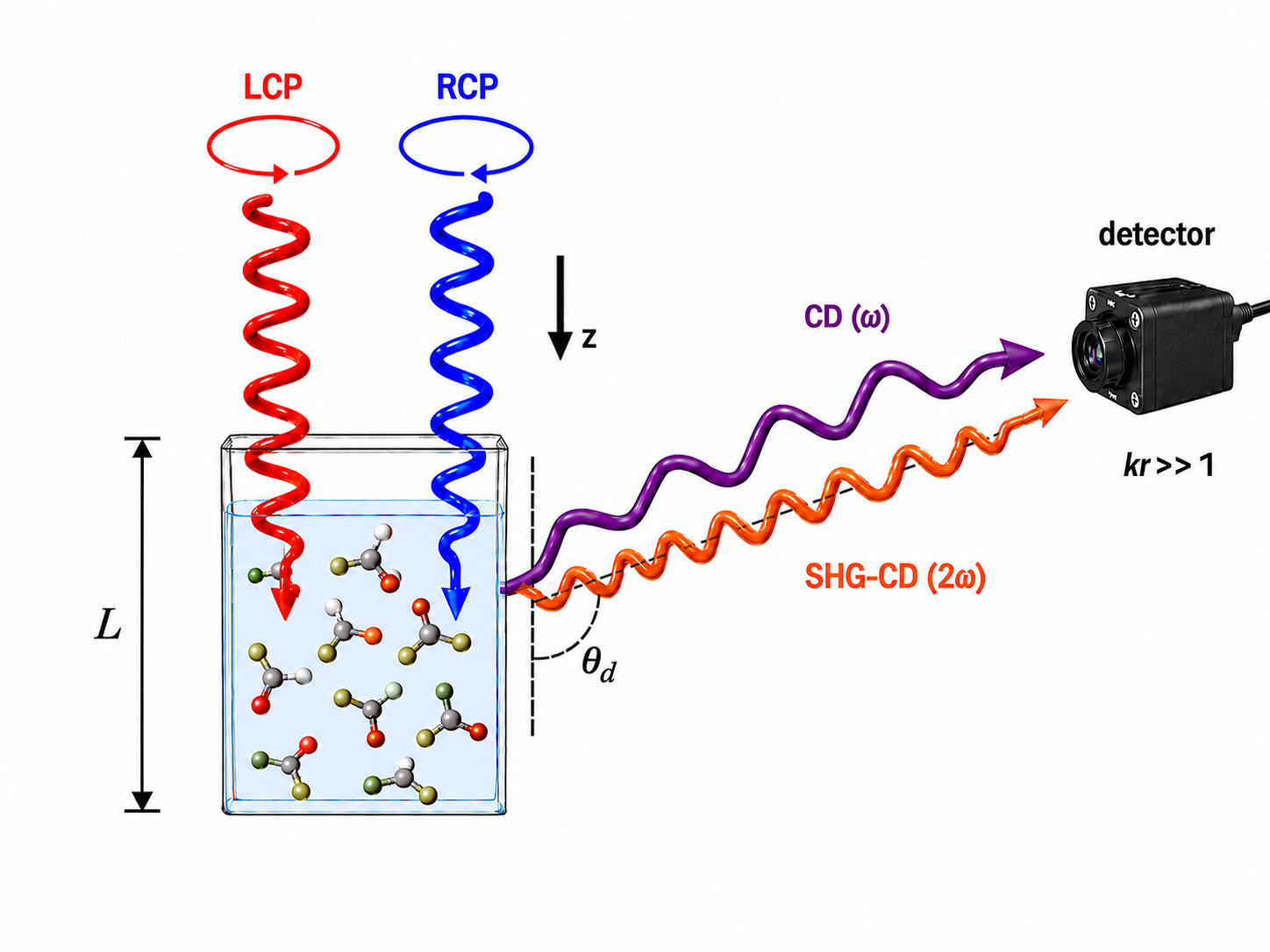}
    \caption{Schematic representation of the detection scheme considered for CD and SHG-CD. The illustration was created with ChatGPT (GPT-5.6 Sol, OpenAI).}
    \label{fig:idea}
\end{figure}

A schematic illustration of the setup considered in this work is shown in Fig.~\ref{fig:idea}. We consider incident light propagating along the $z$-axis with helicity $\lambda=\pm1$, corresponding to left- and right-circularly polarized light (LCP and RCP). The scattered light from a solution of molecules is detected at an angle $\theta_d$ with respect to the $z$-axis. The detected signals for the two incident helicities are then used to evaluate the CD and SHG-CD.

\section{Methods}
To model the response of the molecular solution, we first determine the relevant properties of an individual molecule using quantum-chemical calculations. We then calculate the optical scattering response of a single molecule and subsequently perform a rotational average over molecular orientations to model a solution of randomly oriented molecules. Note that the rotationally averaged response can also be estimated analytically from the properties of a single molecule, without explicitly performing scattering simulations \cite{Andrews1977Dec}.

The first two steps of our procedure concern the properties and optical response of an individual molecule. Specifically, we calculate the single-molecule scattering response using a combination of TD-DFT and the T-matrix formalism \cite{waterman1965matrix}. Examples of applications of such a workflow can be found in Refs.~\cite{Fernandez-Corbaton2020May,Zerulla2022May, Zerulla2024Feb, poleva2025predicting}. As a first step, TD-DFT is applied to calculate frequency-dependent polarizabilities and first hyperpolarizabilities of a single molecule of interest in the dipolar approximation, including both electric, magnetic, and cross-terms. The hyperpolarizability tensors are calculated using a sum-over-states (SOS) approach, with excitation energies and transition moments obtained from TD-DFT \cite{10.1021/jp035362i}. The resulting hyperpolarizabilities are expressed in atomic units. For their subsequent use within the T-matrix formalism, they are converted to SI units according to
\begin{equation}
    \beta_{\mathrm{SI}}^{abc}
    =
    C^{abc}\,
    \beta_{\mathrm{a.u.}}^{abc},
    \qquad a,b,c\in\{e,m\}\,.
\end{equation}
The resulting conversion factors are summarized in Table~\ref{tab:beta_conversion}. More details on the TD-DFT calculations can be found in the Supplementary Information, including the calculated hyperpolarizabilities for R-BINOL and for the two enantiomers of CHBrClF. These two enantiomers transform into each other by a mirror reflection across the YZ plane. The calculated hyperpolarizabilities reflect the effect of such a reflection. Some elements are equal for both enantiomers, and some elements have the opposite sign. Whether a given element of the $\beta^{abc}$ tensor changes sign or not can be deduced from the transformation of electric and magnetic vectors, be they fields or dipole moments, upon the mirror reflection across the YZ-plane: 
\begin{equation}
(e_x,e_y,e_z)\rightarrow (-e_x,e_y,e_z),\ (m_x,m_y,m_z)\rightarrow (m_x,-m_y,-m_z)\,,
\end{equation}
where the different behavior of electric and magnetic vectors is due to their polar and axial character, respectively.

\begin{table}[htbp]
    \centering
    \caption{Conversion factors for the first hyperpolarizability tensors up to the magnetic dipole order from
    atomic units to SI units. Here, $e$ is the elementary charge, $a_0$ is the Bohr radius, $E_{\mathrm h}$ is the Hartree energy, and $\mu_{\mathrm B}$ is the Bohr magneton.}
    \label{tab:beta_conversion}
    \begin{tabular}{@{}llll@{}}
        \toprule
        Tensor components
        & Conversion factor \(C^{abc}\)
        & Numerical value
        & SI unit \\
        \midrule
        \(\beta^{eee}\)
        & \(\displaystyle \frac{(e a_0)^3}{E_{\mathrm h}^{2}}\)
        & \(3.20636\times10^{-53}\)
        & \(\mathrm{C^3\,m^3\,J^{-2}}\) \\[0.4em]

        \(\beta^{eem},\,\beta^{eme},\,\beta^{mee}\)
        & \(\displaystyle \frac{(e a_0)^2(2\mu_{\mathrm B})}{E_{\mathrm h}^{2}}\)
        & \(7.01453\times10^{-47}\)
        & \(\mathrm{C^3\,m^4\,s^{-1}\,J^{-2}}\) \\[0.4em]

        \(\beta^{emm},\,\beta^{mem},\,\beta^{mme}\)
        & \(\displaystyle \frac{(e a_0)(2\mu_{\mathrm B})^2}{E_{\mathrm h}^{2}}\)
        & \(1.53456\times10^{-40}\)
        & \(\mathrm{C^3\,m^5\,s^{-2}\,J^{-2}}\) \\[0.4em]

        \(\beta^{mmm}\)
        & \(\displaystyle \frac{(2\mu_{\mathrm B})^3}{E_{\mathrm h}^{2}}\)
        & \(3.35715\times10^{-34}\)
        & \(\mathrm{C^3\,m^6\,s^{-3}\,J^{-2}}\) \\
        \bottomrule
    \end{tabular}
\end{table}
The next step is to convert the polarizabilities and hyper-polarizabilities into T-matrices and hyper-T-matrices, which are the analogues of the T-matrix for the SHG process, respectively. In the linear case, the T-matrix maps one incident field at frequency $\omega$ onto the scattered field at the same frequency. In the nonlinear case, for the SHG, the hyper-T-matrix combines two incident fields at $\omega$ and produces the scattered field at the second-harmonic frequency $\omega_{\mathrm{SH}}=2\omega$. The conversion of polarizabilities into the T-matrices can be found in the Supplementary Information. The expression connecting hyper-polarizabilities $\beta^{abc}$ with hyper-T-matrix up to a dipolar order is
\begin{equation}
\label{eq:hyper-T}
\begin{gathered}
T^{\mathrm{Hyper},abc}_{mrs}(-\omega_{\mathrm{SH}})
=
\mathcal{F}^{abc}\left(\omega_{\mathrm{SH}}\right)
\sum_{i,j,k}
A_{mi}\,
\beta^{abc}_{ijk}(-\omega_{\mathrm{SH}})\,
\bigl[\mathbf{A}^{-1}\bigr]_{jr}
\bigl[\mathbf{A}^{-1}\bigr]_{ks}\,,
\\[-0.2em]
a,b,c\in\{\mathrm{e},\mathrm{m}\}\,,
\quad
i,j,k\in\{x,y,z\}\,,
\quad
m,r,s\in\{-1,0,1\}\,.
\end{gathered}
\end{equation}
$T^{\mathrm{Hyper},abc}_{mrs}(-\omega_{\mathrm{SH}})$ denotes different contributions to the dipolar hyper-T-matrix tensor, each of size $3 \times 3 \times 3$, $A$ is a matrix that transforms the vector from Cartesian to spherical coordinates and is defined in the Supplementary Information; $\mathcal{F}^{abc}\left(\omega_{\mathrm{SH}}\right)$ is a frequency-dependent prefactor defined in Table~\ref{tab:hyperT_prefactors}. The prefactors were derived using Ref.~\cite{Fernandez-Corbaton2020May}. The vector spherical wave functions defining the basis in which the T-matrix and hyper-T-matrix are represented are given in the Supplementary Information. Note that the hyper-T-matrix $\mathbf T^{\mathrm{Hyper}}$ in
Eq.~\eqref{p_SHG} includes all eight possible electric--magnetic
contributions, and consequently has dimensions
$6\times6\times6$. 
\begin{table}[htbp]
\centering
\caption{Prefactors $\mathcal{F}^{abc}(\omega_{\mathrm{SH}})$ relating the
hyperpolarizability components $\beta^{abc}$ to the corresponding
hyper-$T$-matrix blocks. Here,
$C(\omega_{\mathrm{SH}})=k^3(\omega_{\mathrm{SH}})/[2(6\pi)^{3/2}]$ with $k(\omega_{\mathrm{SH}})$ denoting the wavenumber, $Z(\omega_{\mathrm{SH}})$ the wave
impedance, and $c(\omega_{\mathrm{SH}})$ the speed of light in the host medium, all
evaluated at the second-harmonic frequency $\omega_{\mathrm{SH}}$.}
\label{tab:hyperT_prefactors}
\begin{tabular}{cc}
\hline
$abc$ & $\mathcal{F}^{abc}(\omega_{\mathrm{SH}})$ \\
\hline
$eee$ & $-Z(\omega_{\mathrm{SH}})c(\omega_{\mathrm{SH}})\,C(\omega_{\mathrm{SH}})$ \\[2pt]
$eem$ & $ i\,c(\omega_{\mathrm{SH}})\,C(\omega_{\mathrm{SH}})$ \\[2pt]
$eme$ & $ i\,c(\omega_{\mathrm{SH}})\,C(\omega_{\mathrm{SH}})$ \\[2pt]
$emm$ & $\dfrac{c(\omega_{\mathrm{SH}})}{Z(\omega_{\mathrm{SH}})}\,C(\omega_{\mathrm{SH}})$ \\[5pt]
$mee$ & $-i\,Z(\omega_{\mathrm{SH}})\,C(\omega_{\mathrm{SH}})$ \\[2pt]
$mem$ & $-C(\omega_{\mathrm{SH}})$ \\[2pt]
$mme$ & $-C(\omega_{\mathrm{SH}})$ \\[2pt]
$mmm$ & $\dfrac{i}{Z(\omega_{\mathrm{SH}})}\,C(\omega_{\mathrm{SH}})$ \\
\hline
\end{tabular}
\end{table}

Having calculated both linear and hyper-T-matrices, we calculate the response of a single molecule to the incident light using the \textit{treams} software \cite{Beutel2024Apr} and then use rotational averaging to approximate the response of molecular solutions. The incident field propagates along
$\hat{\mathbf z}$ with helicity $\lambda=\pm1$, and frequency $\omega$. The amplitude of the incident field is $E_0$. For a single molecule with orientation $R\equiv(\phi,\vartheta,\gamma)$ parameterized by the three Euler angles in the zyz convention, the scattered-field expansion
coefficients in the linear and SHG cases are given by

\begin{equation}\label{p_lin}
\mathbf p_{\lambda}\left(\omega,R\right)
=
E_0\mathbf D(R)\,
\mathbf T(\omega)\,
\mathbf D^{-1}(R)
\left|\hat{\mathbf z},\omega,\lambda\right\rangle \,.
\end{equation}

\begin{equation}\label{p_SHG}
\mathbf p_{\lambda}\left(\omega_{\mathrm{SH}},R\right)
=
E_0^2\mathbf D(R)\,
\mathbf T^{\mathrm{Hyper}}(-\omega_{\mathrm{SH}})\,
\left[
\mathbf D^{-1}(R)\otimes\mathbf D^{-1}(R)
\right]
\left(
\left|\hat{\mathbf z},\omega_{\mathrm{SH}},\lambda\right\rangle
\otimes
\left|\hat{\mathbf z},\omega_{\mathrm{SH}},\lambda\right\rangle
\right)\,.
\end{equation}
where $\mathbf p_{\lambda}\left(\nu, R\right)$ denotes the scattered-field
coefficient vector for a given molecular orientation (see the Supplementary Information), with
$\nu=\omega$ for linear scattering and $\nu=\omega_{\mathrm{SH}}$ for SHG. The subscript $\lambda$ in $\mathbf p_{\lambda}\left(\nu, R\right)$ refers exclusively to the helicity of the incident field, while in the general case the scattered field is a mixture of polarizations. $\mathbf D(R)$ is the matrix representation of the corresponding
rotation in the spherical-wave basis. Its matrix elements are given by Wigner D-matrices $D^\ell_{mm'}(R)$, where $\ell$ is the angular
momentum index and $m$ and $m'$ are its projections. The Wigner D-matrix elements are defined as
\begin{equation}
D^{\ell}_{mm'}(\phi,\theta,\gamma)
=
e^{-im\phi}\,
d^{\ell}_{mm'}(\theta)\,
e^{-im'\gamma}\,,
\end{equation}
where $d^{\ell}_{mm'}(\theta)$ are the elements of the Wigner d–matrices~\cite{Varshalovich1988Oct}. The tensor products in Eq.~\eqref{p_SHG} accommodate the two instances of the incident field at the fundamental frequency. 

To obtain the scattering signal measured by the detector, the scattered-field
coefficients are projected onto a plane-wave state propagating in the
detector direction $\hat{\mathbf k}_{\mathrm d}$ specified by
the polar angle $\theta_{\mathrm d}$ (see Fig.~\ref{fig:idea}) with helicity
$\lambda_{\mathrm d}$. For an isotropic molecular ensemble, the orientation-averaged
angle-resolved linear scattering signal for the incident field with helicity
$\lambda=\pm1$ is
\begin{equation}
\label{eq:linear_signal}
\mathcal{S}^{\mathrm{lin}}_{\lambda}
\left(\omega,\theta_{\mathrm d}\right)
=
\frac{1}{8\pi^{2}}
\sum_{\lambda_{\mathrm d}=\pm1}
\int_{\mathrm{SO}(3)}
\left|
\left\langle
\hat{\mathbf k}_{\mathrm d},\omega,\lambda_{\mathrm d}
\middle|
\mathbf p_{\lambda}\left(\omega,R\right)
\right\rangle
\right|^{2}
\,\mathrm dR \,.
\end{equation}

The corresponding SH scattering signal is
\begin{equation}
\label{eq:SHG_signal}
\mathcal{S}^{\mathrm{SHG}}_{\lambda}
\left(\omega_{\mathrm{SH}},\theta_{\mathrm d}\right)
=
\frac{1}{8\pi^{2}}
\sum_{\lambda_{\mathrm d}=\pm1}
\int_{\mathrm{SO}(3)}
\left|
\left\langle
\hat{\mathbf k}_{\mathrm d},\omega_{\mathrm{SH}},\lambda_{\mathrm d}
\middle|
\mathbf p_{\lambda}\left(\omega_{\mathrm{SH}},R\right)
\right\rangle
\right|^{2}
\,\mathrm dR \,.
\end{equation}

The normalized average over
$\mathrm{SO}(3)$ is evaluated using
$\mathrm dR=\mathrm d\phi\,\sin\vartheta\,\mathrm d\vartheta\,
\mathrm d\gamma$, with $\phi,\gamma\in[0,2\pi)$ and
$\vartheta\in[0,\pi]$. Further details on the rotational averaging procedure, including the number of angles used and their specific values, are provided in the Supplementary Information. The sum over
$\lambda_{\mathrm d}$ accounts for both helicities of the scattered
field. Note that, in general, the detector direction is specified by the two angles $\theta_{\mathrm d}$ and $\phi_{\mathrm d}$. However, due to rotational averaging, the result is independent of the azimuthal angle $\phi_{\mathrm d}$.

The linear and second-harmonic circular-dichroism signals are then
calculated as
\begin{equation}
\label{eq:CD_definition}
\mathrm{CD}\left(\omega,\theta_{\mathrm d}\right)
=
2\,
\frac{
\mathcal{S}^{\mathrm{lin}}_{-}\left(\omega,\theta_{\mathrm d}\right)
-
\mathcal{S}^{\mathrm{lin}}_{+}\left(\omega,\theta_{\mathrm d}\right)
}{
\mathcal{S}^{\mathrm{lin}}_{-}\left(\omega,\theta_{\mathrm d}\right)
+
\mathcal{S}^{\mathrm{lin}}_{+}\left(\omega,\theta_{\mathrm d}\right)
}\,,
\end{equation}

\begin{equation}
\label{eq:SHG_CD_definition}
\mathrm{SHG\!-\!CD}\left(\omega,\theta_{\mathrm d}\right)
=
2\,
\frac{
\mathcal{S}^{\mathrm{SHG}}_{-}\left(\omega_{\mathrm{SH}},\theta_{\mathrm d}\right)
-
\mathcal{S}^{\mathrm{SHG}}_{+}\left(\omega_{\mathrm{SH}},\theta_{\mathrm d}\right)
}{
\mathcal{S}^{\mathrm{SHG}}_{-}\left(\omega_{\mathrm{SH}},\theta_{\mathrm d}\right)
+
\mathcal{S}^{\mathrm{SHG}}_{+}\left(\omega_{\mathrm{SH}},\theta_{\mathrm d}\right)
}\,.
\end{equation}

Note that first, we average the signal over all molecular orientations, and then evaluate the
circular dichroism.

The projection of the
scattered-field coefficient vector onto a plane wave propagating in the
detector direction is directly related to the corresponding scattered
electric field in the far field,
\begin{equation}
\label{eq:farfield_projection}
\left|
\mathbf E_{\mathrm{sc},\lambda}
(\hat{\mathbf k}_{\mathrm d},r,\nu, R)
\right|^2
=
\frac{1}{16\pi^2[k(\nu)r]^2}
\sum_{\lambda_{\mathrm d}=\pm1}\left|
\left\langle
\hat{\mathbf k}_{\mathrm d},\nu,\lambda_{\mathrm d}
\middle|
\mathbf p_{\lambda}\left(\nu, R\right)
\right\rangle
\right|^2 \,,
\qquad k(\nu)r\gg1 \,,
\end{equation}
where $r$ is a distance at which the far-field is measured, and $k(\nu)$ is the scattered wave wavenumber. A derivation of Eq.~\eqref{eq:farfield_projection} is given in the
Supplementary Information. Equation~\eqref{eq:farfield_projection} makes it clear why the scalar
products used in Eqs.~\eqref{eq:linear_signal}-\eqref{eq:SHG_signal} provide the appropriate quantities for evaluating the
angle-resolved circular dichroism.

Note that in the forward direction, $\theta_{\mathrm d}=0$, the incident and
scattered fields propagate in the same direction and must therefore both enter the equations. The expression for rotationally averaged forward-direction CD (transmission CD) has
been derived in Ref.~\cite{Whittam2024Jul}.

An alternative chiro-optical measurement uses a fixed linearly polarized incident light, for example, TM-polarized light. In this case, the scattered field is decomposed into its left- and right-circularly polarized components, and the corresponding contributions are compared. Accordingly, the expressions corresponding to Eqs.~\eqref{eq:CD_definition} and \eqref{eq:SHG_CD_definition} are
\begin{equation}\label{CD_TM}
\mathrm{CD}^{\mathrm{TM}}(\omega,\theta_{\mathrm d})
=
2\,
\frac{
\displaystyle
\int_{\mathrm{SO}(3)}
\left[
\left|
\left\langle
\hat{\mathbf k}_{\mathrm d},\omega,-1
\middle|
\mathbf p_{\mathrm{TM}}(\omega,R)
\right\rangle
\right|^{2}
-
\left|
\left\langle
\hat{\mathbf k}_{\mathrm d},\omega,+1
\middle|
\mathbf p_{\mathrm{TM}}(\omega,R)
\right\rangle
\right|^{2}
\right]
\,\mathrm dR
}{
\displaystyle
\int_{\mathrm{SO}(3)}
\left[
\left|
\left\langle
\hat{\mathbf k}_{\mathrm d},\omega,-1
\middle|
\mathbf p_{\mathrm{TM}}(\omega,R)
\right\rangle
\right|^{2}
+
\left|
\left\langle
\hat{\mathbf k}_{\mathrm d},\omega,+1
\middle|
\mathbf p_{\mathrm{TM}}(\omega,R)
\right\rangle
\right|^{2}
\right]
\,\mathrm dR
}\,,
\end{equation}

\begin{equation}\label{SHG_CD_TM}
\mathrm{SHG\!-\!CD}^{\mathrm{TM}}(\omega,\theta_{\mathrm d})
=
2\,
\frac{
\displaystyle
\int_{\mathrm{SO}(3)}
\left[
\left|
\left\langle
\hat{\mathbf k}_{\mathrm d},\omega_{\mathrm{SH}},-1
\middle|
\mathbf p_{\mathrm{TM}}(\omega_{\mathrm{SH}},R)
\right\rangle
\right|^{2}
-
\left|
\left\langle
\hat{\mathbf k}_{\mathrm d},\omega_{\mathrm{SH}},+1
\middle|
\mathbf p_{\mathrm{TM}}(\omega_{\mathrm{SH}},R)
\right\rangle
\right|^{2}
\right]
\,\mathrm dR
}{
\displaystyle
\int_{\mathrm{SO}(3)}
\left[
\left|
\left\langle
\hat{\mathbf k}_{\mathrm d},\omega_{\mathrm{SH}},-1
\middle|
\mathbf p_{\mathrm{TM}}(\omega_{\mathrm{SH}},R)
\right\rangle
\right|^{2}
+
\left|
\left\langle
\hat{\mathbf k}_{\mathrm d},\omega_{\mathrm{SH}},+1
\middle|
\mathbf p_{\mathrm{TM}}(\omega_{\mathrm{SH}},R)
\right\rangle
\right|^{2}
\right]
\,\mathrm dR
}\,.
\end{equation}

Here, $\mathbf{p}_{\mathrm{TM}}(\nu,R)$, with $\nu=\omega_{\mathrm{SH}}$ for linear scattering and $\nu=\omega_{\mathrm{SH}}$ for SHG, is defined analogously to Eqs.~\ref{p_lin} and \ref{p_SHG}, respectively, for incident linearly polarized TM light.

\section{Circular dichroism and second harmonic circular dichroism}

\begin{figure*}[htbp]
    \centering

    \begin{minipage}[t]{0.51\linewidth}
        \raggedright
        \textbf{(a)}\par
        \includegraphics[width=\linewidth]{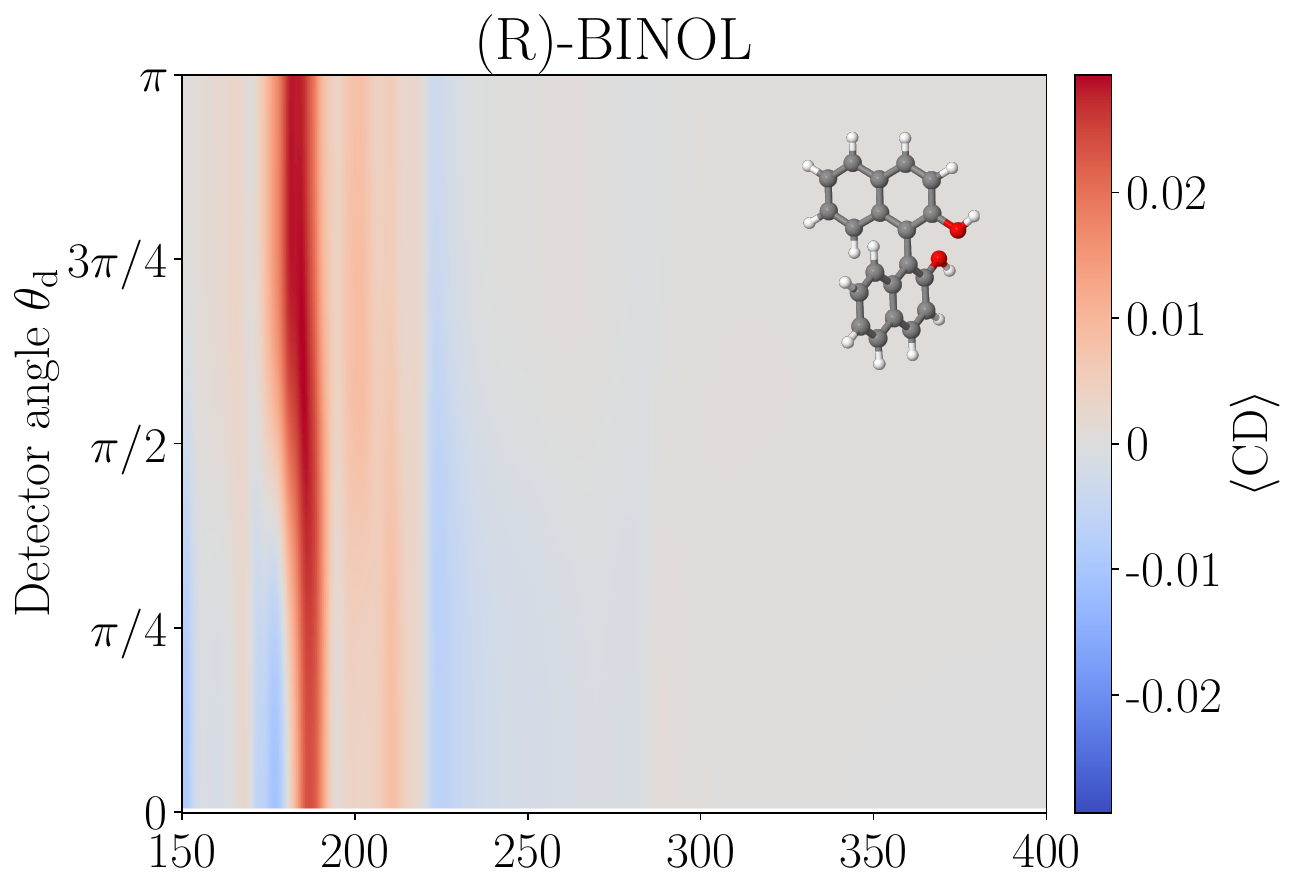}
    \end{minipage}\hfill%
    \begin{minipage}[t]{0.465\linewidth}
        \raggedright
        \textbf{(b)}\par
        \includegraphics[width=\linewidth]{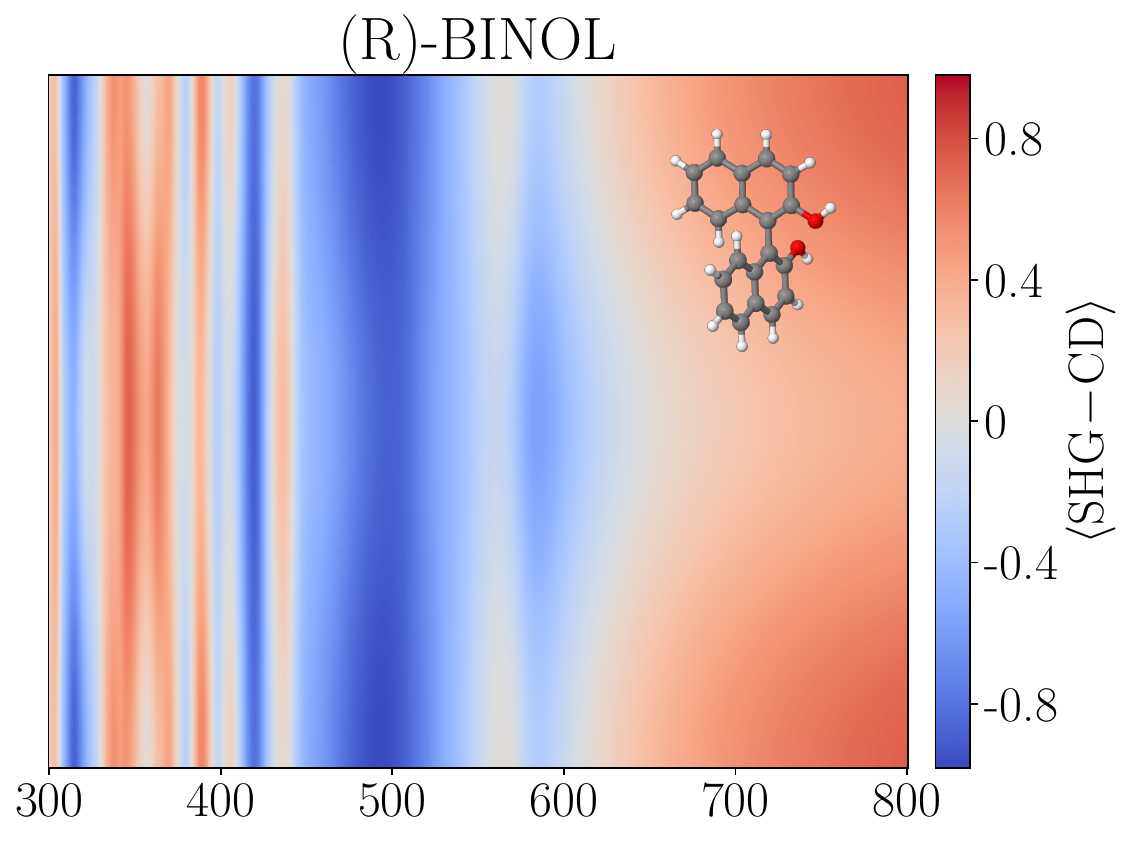}
    \end{minipage}

    \par\vspace{0.5em}

    \begin{minipage}[t]{0.534\linewidth}
        \raggedright
        \textbf{(c)}\par
        \includegraphics[width=\linewidth]{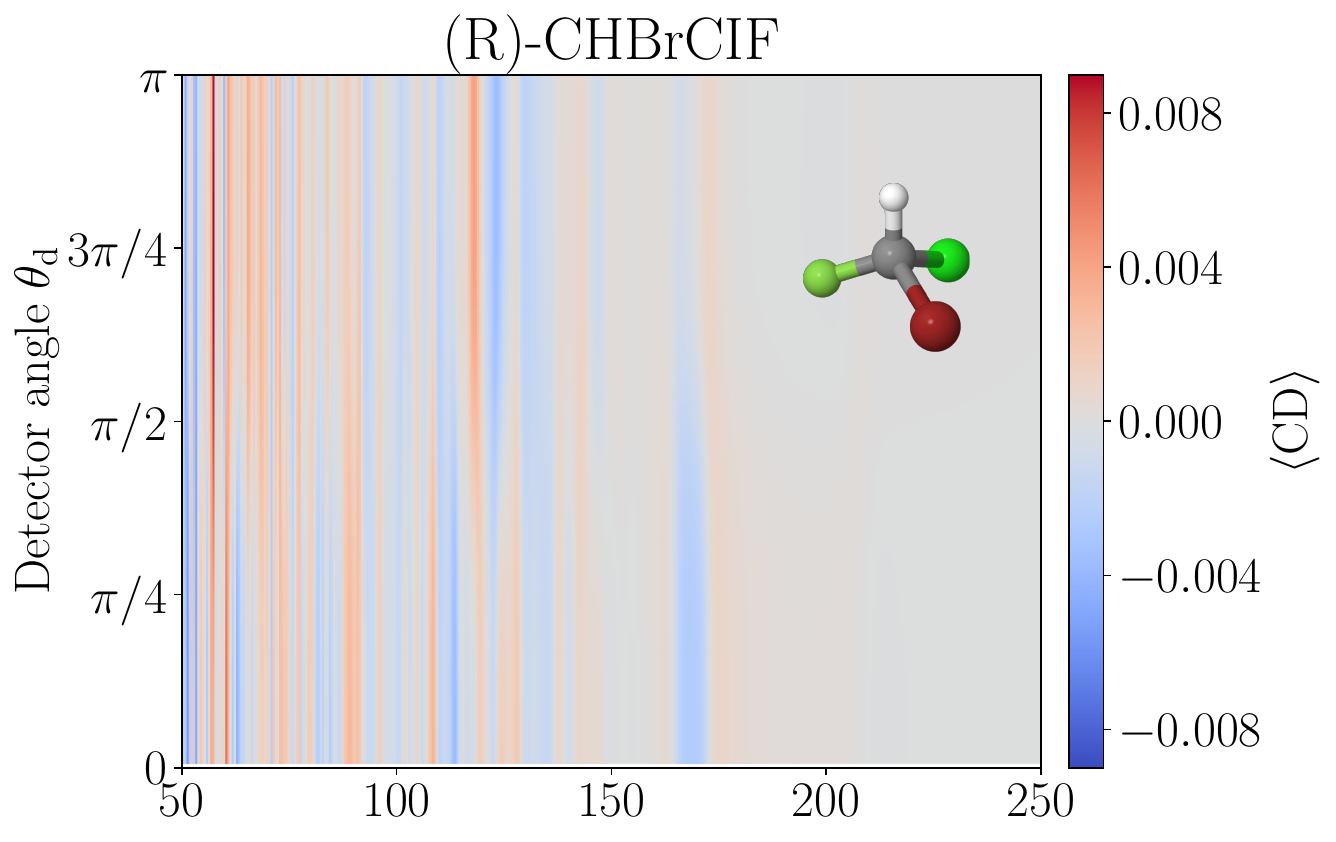}
    \end{minipage}\hfill%
    \begin{minipage}[t]{0.463\linewidth}
        \raggedright
        \textbf{(d)}\par
        \includegraphics[width=\linewidth]{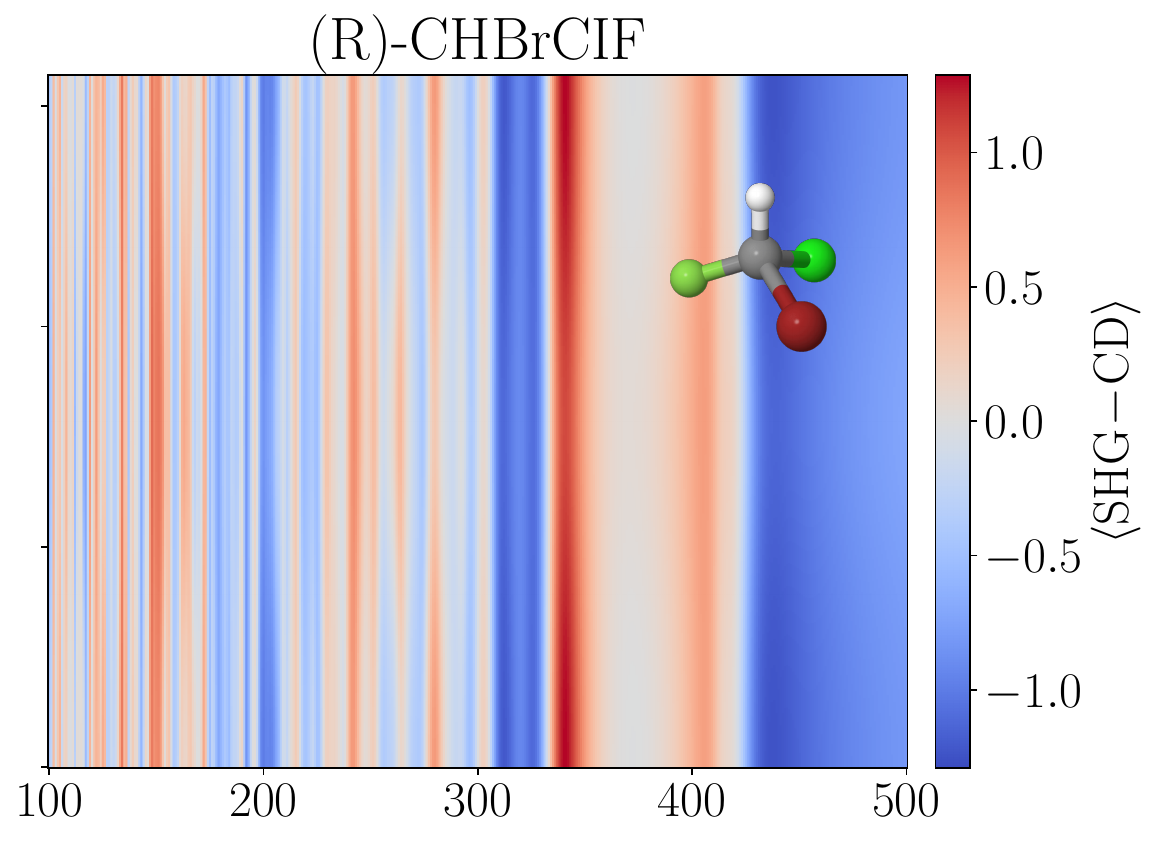}
    \end{minipage}

    \par\vspace{0.5em}

    \begin{minipage}[t]{0.515\linewidth}
        \raggedright
        \textbf{(e)}\par
        \includegraphics[width=\linewidth]{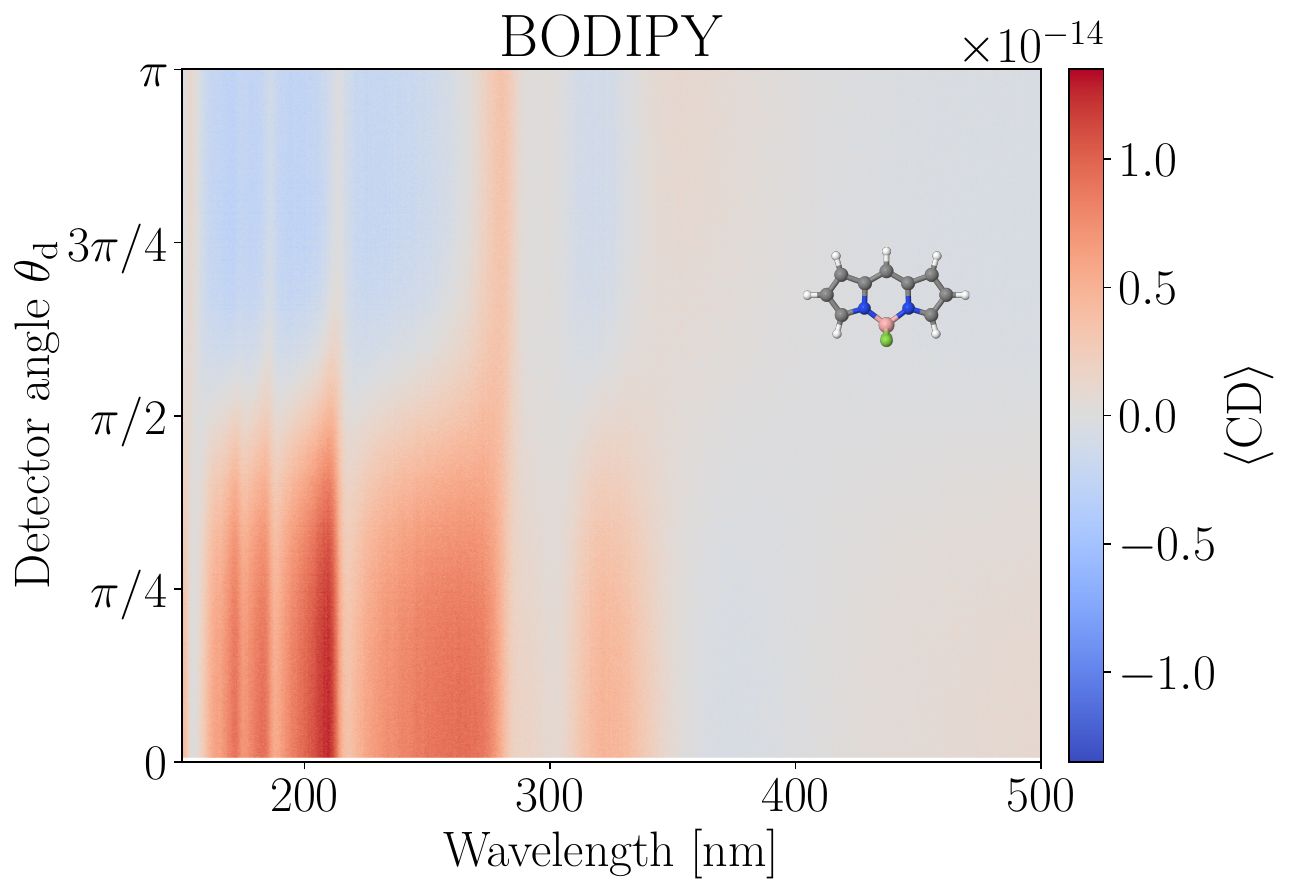}
    \end{minipage}\hfill%
    \begin{minipage}[t]{0.475\linewidth}
        \raggedright
        \textbf{(f)}\par
        \includegraphics[width=\linewidth]{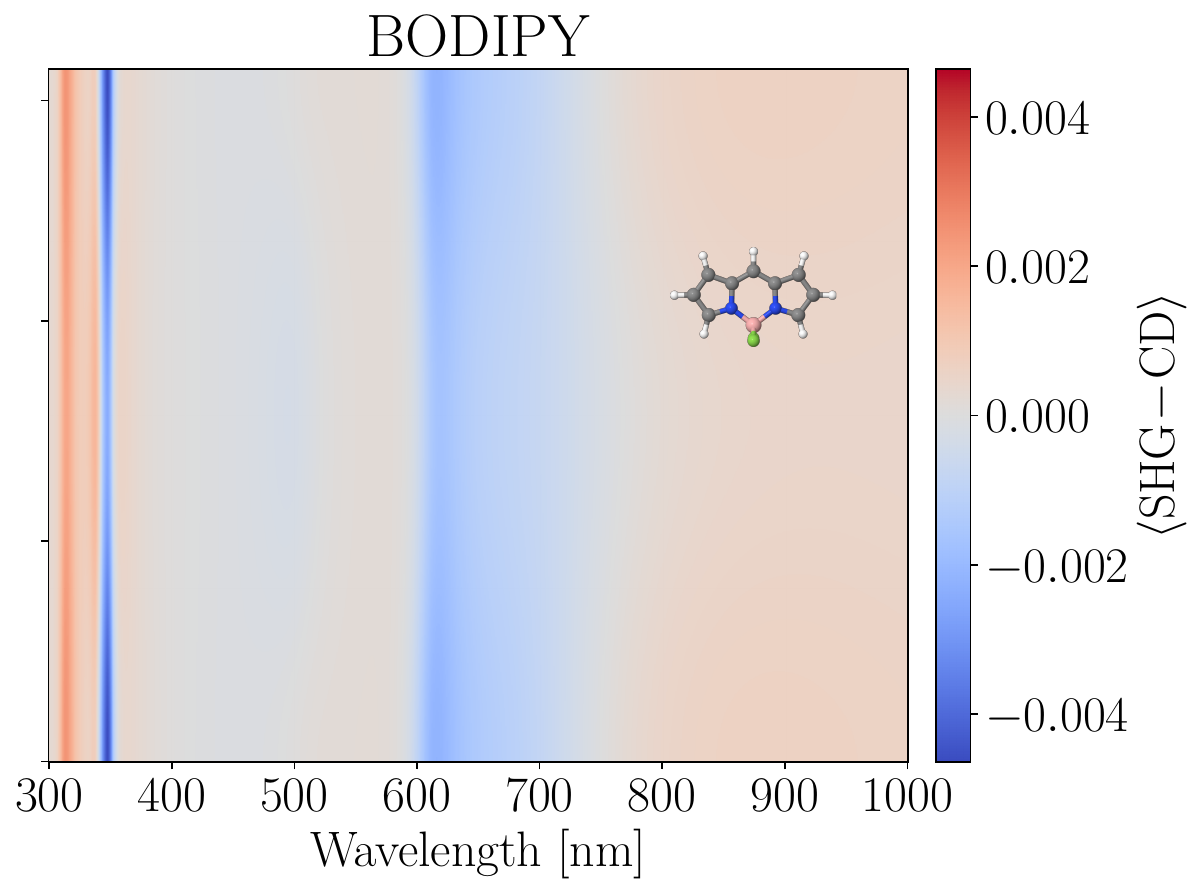}
    \end{minipage}

    \caption{Angle-resolved CD and SHG-CD maps for (R)-BINOL, (R)-CHBrClF, and BODIPY, showing the dependence on the fundamental wavelength and detector angle $\theta_{\mathrm{d}}$ calculated using Eqs.~\eqref{eq:CD_definition} and \eqref{eq:SHG_CD_definition}. The incident light is circularly polarized. The thin white band at $\theta_{\mathrm{d}}=0$ in the linear CD maps marks the excluded forward direction, which requires a separate transmission treatment.}
    \label{fig:six_images}
\end{figure*}

In this section, we calculate the CD and SHG-CD responses of ensembles of three different molecules: (R)-BINOL, two enantiomers of CHBrClF, and BODIPY. (R)-BINOL and CHBrClF are chiral molecules, with CHBrClF being among the smallest known stable chiral molecules. In contrast, BODIPY is achiral but non-centrosymmetric, allowing for SHG. Schematic representations of all three molecules are shown as insets in Fig.~\ref{fig:six_images}. (R)-BINOL and BODIPY are assumed to be dissolved in chloroform, whereas CHBrClF is considered in the gas phase.

Using Eqs.~\eqref{eq:CD_definition} and \eqref{eq:SHG_CD_definition}, we calculate the CD and SHG-CD signals for solutions of the three molecules under consideration over the relevant wavelength ranges. The incident field is circularly polarized and propagates along the $z$-axis. To enable a direct comparison between the linear and nonlinear chiroptical responses, we compare the CD signal evaluated at wavelength $\lambda/2$ with the SHG-CD signal generated at the corresponding fundamental wavelength $\lambda$. The resulting spectra are shown in Fig.~\ref{fig:six_images}, with the CD responses presented in panels (a), (c), and (e), and the corresponding SHG-CD responses in panels (b), (d), and (f). In the CD panels, the thin white line at $\theta_d=0$ marks the exclusion of the exact forward-scattering direction from the calculation. As discussed above, CD calculation in this direction requires a separate treatment.


From Figs.~\ref{fig:six_images} (a)--(d), one can see that, for both chiral molecules, (R)-BINOL and (R)-CHBrClF, the SHG-CD signal is approximately two orders of magnitude larger than the corresponding CD signal. For the achiral BODIPY molecule, both quantities are expected to vanish. Indeed, the CD signal shown in Fig.~\ref{fig:six_images} (e) is zero. The SHG-CD signal in Fig.~\ref{fig:six_images} (f), however, is nonzero, although its values are approximately two to three orders of magnitude smaller than those obtained for the chiral molecules.

\begin{figure*}[htbp]
    \centering
    \includegraphics[width=0.61\linewidth]{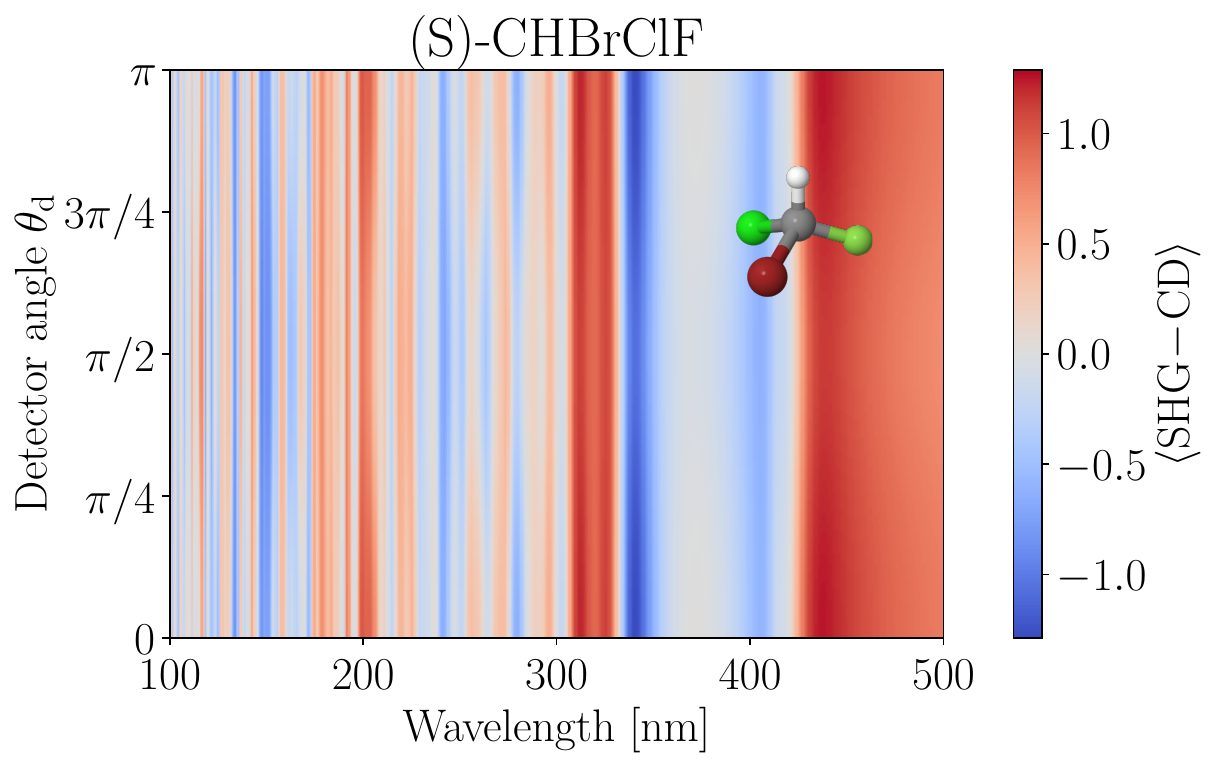}
   \caption{Angle-resolved SHG-CD map for (S)-CHBrClF showing the dependence on the fundamental wavelength and detector angle $\theta_{\mathrm{d}}$ calculated using Eq.~\eqref{eq:SHG_CD_definition}. The incident light is circularly polarized.}
    \label{fig:s_enantiomer}
\end{figure*}

To verify whether the residual SHG-CD signal obtained for BODIPY is of numerical noise origin, we additionally calculate the SHG-CD response for the opposite enantiomer of the (R)-CHBrClF molecule considered in Figs.~\ref{fig:six_images} (c) and (d). The corresponding results are presented in Fig.~\ref{fig:s_enantiomer}. As expected, the SHG-CD signal changes sign upon exchanging the two enantiomers. In contrast, BODIPY is achiral, and its mirror image is identical to the original molecule. Consequently, the SHG-CD response must remain unchanged under this transformation. Since a genuine SHG-CD signal would have to reverse sign under reflection, the small residual signal observed for BODIPY in Fig.~\ref{fig:six_images} (f) can therefore be attributed to inaccuracies in the molecular calculations.

\begin{figure*}[htbp]
    \centering

    \begin{minipage}[t]{0.525\linewidth}
        \raggedright
        \textbf{(a)}\par
        \includegraphics[width=\linewidth]{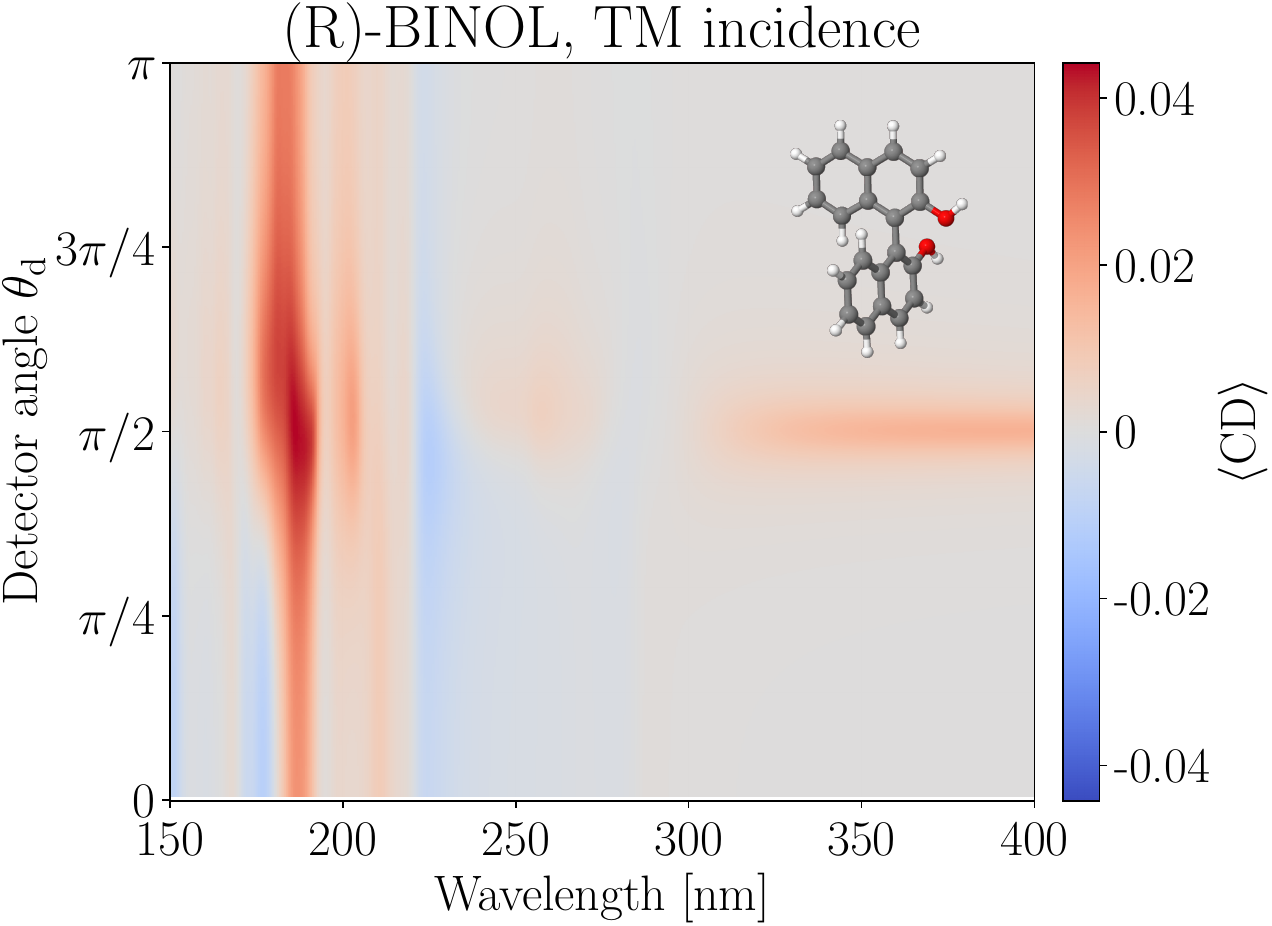}
    \end{minipage}\hfill%
    \begin{minipage}[t]{0.466\linewidth}
        \raggedright
        \textbf{(b)}\par
        \includegraphics[width=\linewidth]{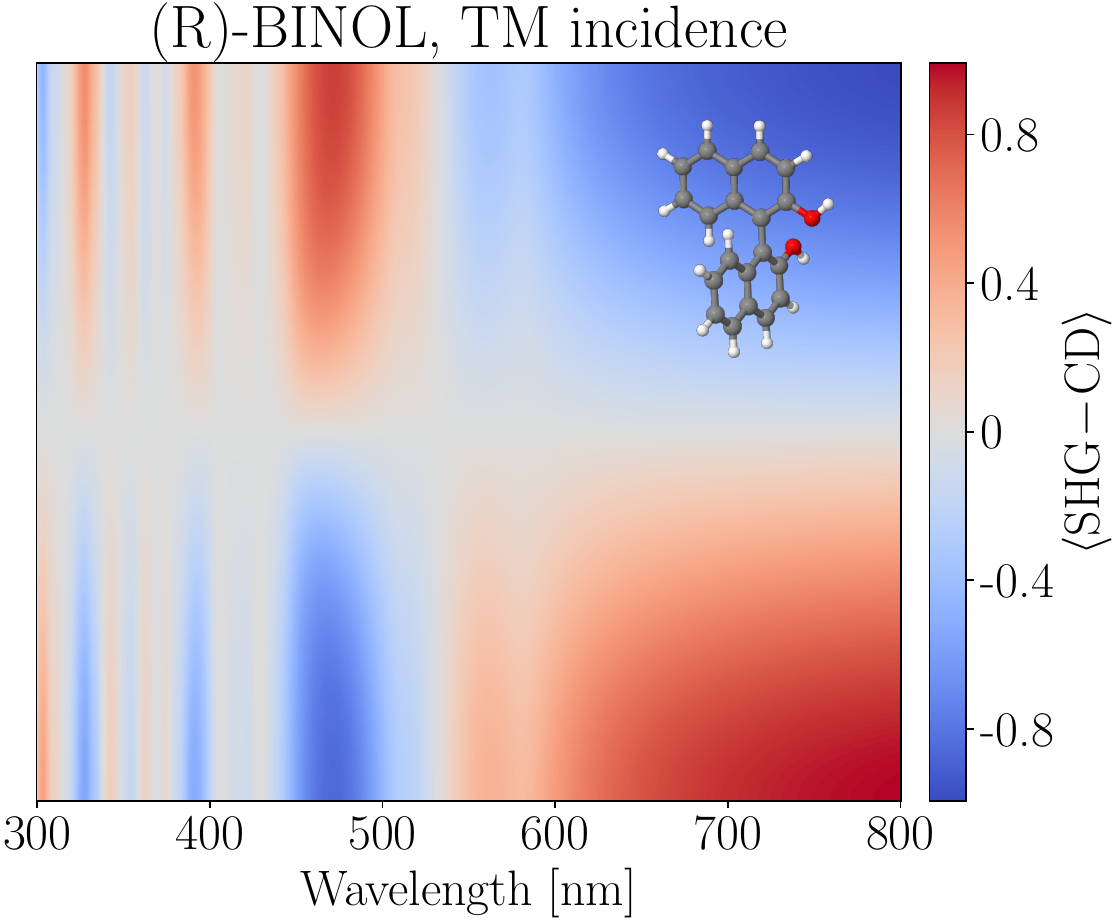}
    \end{minipage}

    \caption{Angle-resolved CD$^{\text{TM}}$ and SHG-CD$^{\text{TM}}$ maps for (R)-BINOL showing the dependence on the fundamental wavelength and detector angle $\theta_{\mathrm{d}}$, calculated using Eqs.~\eqref{CD_TM} and \eqref{SHG_CD_TM}. The incident light is linearly polarized with TM polarization, while the scattered light is resolved into left- and right-circularly polarized components. The thin white band at $\theta_{\mathrm{d}}=0$ in the linear CD$^{\text{TM}}$ map marks the excluded forward direction.}
    \label{fig:lin_inc}
\end{figure*}

From Figures ~\ref{fig:six_images} (a)--(f), one can see that for circularly polarized incident light, the CD and SHG-CD spectra depend only weakly on the detection angle for most wavelengths. In contrast, the CD$^{\text{TM}}$ and SHG-CD$^{\text{TM}}$ calculated using Eqs.~\eqref{CD_TM} and \eqref{SHG_CD_TM} and shown in Fig.~\ref{fig:lin_inc}, exhibit clear angular dependence. The most prominent feature is a reversal of the signal sign between the angles $\alpha$ and $\pi-\alpha$, which must be considered when assigning molecular handedness.

Note that magnetic-dipole contributions are essential for obtaining a nonzero SHG-CD signal. If only the electric-dipole part of the hyperpolarizability, and consequently of the hyper-T-matrix, is retained, the chiral SHG response vanishes \cite{Andrews1979Jan, Olohan2024Jul, Bonvicini2023May}.
\section{Photon count rate and two-photon absorption}
Having established that SHG-CD can exhibit larger values than CD, therefore offering an enhanced sensitivity, we now consider the practical detectability of the signal. For this purpose, we derive the photon count rate for an ideal detector in both the linear and nonlinear regimes. We first consider a continuous-wave laser and define the photon count rate for a molecular solution as follows:
\begin{equation}
\label{lin_rate}
\frac{\mathrm{d}N_{\mathrm{sol},\lambda}\left(\omega, \theta_{\mathrm d}\right)}
{\mathrm{d}t}
=
c_{\mathrm{mol}}N_{\mathrm A}L
\frac{P_0}{\hbar\omega_{\mathrm{SH}}}
\left\langle
\frac{\mathrm{d}\sigma_{\lambda}}
{\mathrm{d}\Omega}
(\omega,\hat{\mathbf k}_{\mathrm d})
\right\rangle_R
\Delta\Omega \,.
\end{equation}
Here, $ \displaystyle \frac{\mathrm{d}N_{\mathrm{sol},\lambda}\left(\omega, \theta_{\mathrm d}\right)}
{\mathrm{d}t}$ is the number of photons per second scattered from the whole illuminated solution volume and collected into the detection solid angle \(\Delta\Omega\) for the helicity of the incident light $\lambda$, and \(L\) is the illuminated length of the cuvette. The quantity $c_{\mathrm{mol}}$ is the molar concentration, and \(N_{\mathrm A}\) is the Avogadro constant. The incident intensity is \(I_0=P_0/A_{\mathrm{beam}}\), where \(P_0\) is the incident laser power, $\hbar\omega$ is the energy of one photon, and \(A_{\mathrm{beam}}\) is the beam cross-sectional area. The quantity $\displaystyle \left\langle
\frac{\mathrm{d}\sigma_{\lambda}}
{\mathrm{d}\Omega}
(\omega,\hat{\mathbf k}_{\mathrm d})\right\rangle_R$ is the rotationally averaged differential scattering cross section defined as
\begin{equation}
\label{avg_diff_cross_section}
\left\langle
\frac{\mathrm{d}\sigma_{\lambda}}{\mathrm{d}\Omega}
(\omega,\hat{\mathbf k}_{\mathrm d})
\right\rangle_R
=
\frac{1}{16\pi^2 k^2 |E_0|^2}
\frac{1}{8\pi^2}
\sum_{\lambda_{\mathrm d}=\pm 1}
\int_{\mathrm{SO}(3)}
\left|
\left\langle
\hat{\mathbf k}_{\mathrm d},\omega,\lambda_{\mathrm d}
\middle|
\mathbf p_{\lambda}(\omega,R)
\right\rangle
\right|^2
\,\mathrm dR \,.
\end{equation}

For a single molecule whose orientation is defined by 3 Euler angles $R=(\phi,\vartheta,\gamma)$, the differential scattering cross section is defined as

\begin{equation}
\label{diff_cross_section_single}
\frac{\mathrm{d}\sigma_{\lambda}}
{\mathrm{d}\Omega}
\left(\omega,\hat{\mathbf k}_{\mathrm d},R\right)
:=
\frac{1}{16\pi^2 k^2}
\sum_{\lambda_{\mathrm d}=\pm1}
\left|
\left\langle
\hat{\mathbf k}_{\mathrm d},\omega,\lambda_{\mathrm d}
\middle|
\mathbf p^{\mathrm{norm}}_{\lambda}(\omega,R)
\right\rangle
\right|^2 \,,
\end{equation}
where we introduced $\mathbf  p^{\mathrm{norm}}_{\lambda}(\omega,R) = \mathbf  p_{\lambda}(\omega,R)/E_0$. $\mathbf p^{\mathrm{norm}}_{\lambda}(\omega,R)$ is a dimensionless counterpart of $\mathbf p_{\lambda}(\omega,R)$. Hence, $\left[\displaystyle \frac{\mathrm{d}\sigma_{\lambda}}
{\mathrm{d}\Omega}
\left(\omega,\hat{\mathbf k}_{\mathrm d},R\right) \right] = \mathrm{m}^2$.

In the SHG case, the differential scattering cross section is 
\begin{equation}
\label{SHG_diff_cross_section}
\frac{\mathrm{d}\sigma_{\lambda}^{\mathrm{SHG}}}
{\mathrm{d}\Omega}
\left(\omega_{\mathrm{SH}},\hat{\mathbf k}_{\mathrm d},R\right)
:=
\frac{|E_0|^2}{16\pi^2 k_{\omega_{\mathrm{SH}}}^{\,2}}
\sum_{\lambda_{\mathrm d}=\pm1}
\left|
\left\langle
\hat{\mathbf k}_{\mathrm d},\omega_{\mathrm{SH}},\lambda_{\mathrm d}
\middle|
\mathbf p^{\mathrm{norm}}_{\lambda}(\omega_{\mathrm{SH}},R)
\right\rangle
\right|^2 \,.
\end{equation}
Here, $k_{\omega_{\mathrm{SH}}} = 2k$, $\mathbf  p^{\mathrm{norm}}_{\lambda}(\omega_{\mathrm{SH}},R) = \mathbf  p_{\lambda}(\omega_{\mathrm{SH}},R)/E_0^2$. From Eq.~\eqref{p_SHG}, one can conclude that $\left[\mathbf  p^{\mathrm{norm}}_{\lambda}(\omega_{\mathrm{SH}},R)\right] =~  \displaystyle \mathrm{\frac{m}{V}}$ since $[\mathbf T^{\mathrm{Hyper}}(-\omega_{\mathrm{SH}})] = \displaystyle \mathrm{\frac{m}{V}} $. With the adopted definition of the nonlinear differential scattering cross section $\left[\displaystyle \frac{\mathrm{d}\sigma_{\lambda}^{\mathrm{SHG}}}
{\mathrm{d}\Omega}
\left(\omega_{\mathrm{SH}},\hat{\mathbf k}_{\mathrm d},R\right) \right] = \mathrm{m}^2$, as in the linear case. To make the quadratic dependence of the SHG photon count rate on the incident power explicit, we introduce the quantity,

\begin{equation}
\label{SHG_scattering_coefficient}
\frac{\mathrm d\eta_{\lambda}^{\mathrm{SHG}}}
{\mathrm d\Omega}
\left(2\omega_{\mathrm{SH}},\hat{\mathbf k}_{\mathrm d},R\right)
:=
\frac{\mathrm{d}\sigma_{\lambda}^{\mathrm{SHG}}}
{\mathrm{d}\Omega}
\left(\omega_{\mathrm{SH}},\hat{\mathbf k}_{\mathrm d},R\right)/E_0^2\,.
\end{equation}
Then
\begin{equation}
\label{N_cross_section_SHG}
\frac{\mathrm dN_{\mathrm{sol},\lambda}^{\mathrm{SHG}}\left(\omega_{\mathrm{SH}}, \theta_{\mathrm d}\right)}
{\mathrm dt}
=
c_{\mathrm{mol}}N_{\mathrm A}L
\frac{2P_0^2}
{c\varepsilon_0A_{\mathrm{beam}}\hbar\omega_{\mathrm{SH}}}
\left\langle\frac{\mathrm d\eta_{\lambda}^{\mathrm{SHG}}}
{\mathrm d\Omega}
\left(\omega_{\mathrm{SH}},\hat{\mathbf k}_{\mathrm d},R\right)\right\rangle_R
\Delta\Omega \,.
\end{equation}
As shown in the Supplementary Information, the low values of $\displaystyle \left\langle\frac{\mathrm{d}\sigma_{\lambda}^{\mathrm{SHG}}}
{\mathrm{d}\Omega}
\left(\omega_{\mathrm{SH}},\hat{\mathbf k}_{\mathrm d}\right)\right\rangle_R$ for the SHG case result in a very low photon count rate. To increase the photon count rate, we consider pulsed excitation, which is commonly used in experiments on second-harmonic scattering from molecular solutions \cite{Kaatz1996Apr, Marble2020Mar, Verreault2020Jan}, and assume a Gaussian pulse profile. The expression for the SHG photon count rate with the incident Gaussian pulse is

\begin{equation}
\label{N_cross_section_SHG_pulse}
\left\langle\frac{\mathrm dN_{\mathrm{sol},\lambda}^{\mathrm{SHG}}\left(\omega_{\mathrm{SH}}, \theta_{\mathrm d}\right)}
{\mathrm dt}\right\rangle_{\mathrm{exp.\ time}}
=
c_{\mathrm{mol}}N_{\mathrm A}L
\frac{2P_{\mathrm{av}}^2}
{c\varepsilon_0A_{\mathrm{beam}}\hbar\omega_{\mathrm{SH}}}
\left\langle\frac{\mathrm d\eta_{\lambda}^{\mathrm{SHG}}}
{\mathrm d\Omega}
\left(\omega_{\mathrm{SH}},\hat{\mathbf k}_{\mathrm d}\right)\right\rangle_R
\Delta\Omega\frac{1}{f_{\mathrm{rep}}\tau}
\sqrt{\frac{2\ln 2}{\pi}}  \,,
\end{equation}
where $\displaystyle\left\langle\frac{\mathrm dN_{\mathrm{sol},\lambda}^{\mathrm{SHG}}\left(\omega_{\mathrm{SH}}, \theta_{\mathrm d}\right)}
{\mathrm dt}\right\rangle_{\mathrm{exp.\ time}}$ is the photon count rate averaged over the experimental time. $f_{\mathrm{rep}}$ is the repetition rate, $\tau$ is the full width at half maximum or the duration of one pulse.

Before estimating the final photon count, we also account for two-photon absorption in an approximated way. TPA is a nonlinear optical process in which a molecule or material simultaneously absorbs two photons whose combined energy matches the energy of an allowed transition \cite{Rumi2010TwoPhoton}. It can weaken the SHG process because during TPA some photons get absorbed, therefore depleting the incident pump. The magnitude of this effect depends on the two-photon absorption strength, the molecular concentration, the propagation length, and the excitation conditions. The approximation that we use is to modify the rotationally-averaged SHG result using the average TPA over all molecular orientations, instead of computing orientation-dependent TPA values to modify the SHG of each molecular orientation before the rotational average.

As shown in the Supplementary Information, the effect of the TPA on the SHG photon count rate can be described by the following expression
\begin{equation}\label{N_SHG_TPA}
\frac{\mathrm dN_{\mathrm{sol},\lambda}^{\mathrm{SHG, TPA}}\left(\omega_{\mathrm{SH}}, \theta_{\mathrm d}\right)}
{\mathrm dt}
=
\frac{\mathrm dN_{\mathrm{sol},\lambda}^{\mathrm{SHG}}\left(\omega_{\mathrm{SH}}, \theta_{\mathrm d}\right)}
{\mathrm dt}
\left(1+c_{\mathrm{mol}}N_{\mathrm A}\delta\Phi_{\mathrm{inc}}L\right)^{-1}\,,
\end{equation}
where $\delta$ is a TPA cross section, and $\Phi_{\mathrm{inc}} = \displaystyle \frac{P_0}{A_{\mathrm{beam}}\hbar\omega}$ is the incident photon flux. For pulsed excitation, we make a simple approximation that maximizes the estimated influence of TPA by taking $P_0 = P_{\mathrm{peak}}$, where $P_\mathrm{peak} = \displaystyle P_{\mathrm{av}}\frac{1}{f_{\mathrm{rep}}\tau}\sqrt{\frac{4\ln 2}{\pi}}$ is the peak power of the laser. This approximation, therefore, provides an upper estimate of the TPA-induced reduction of the SHG signal. We neglect the differential two-photon characterized by $\delta_{\mathrm{TPCD}}$, because its magnitude is much smaller than that of the corresponding TPA cross section, and the change to the SHG-CD is negligible. The damped two-photon absorption cross-sections for circularly polarized light were calculated using the damped SOS procedure for two-photon transition tensor elements $S_{fi}^{ab}(\omega)$ between the initial state $i$ and final state $f$\cite{10.1039/c7sc00968b,10.1039/c6cp00207b,10.1039/c6nr07989j} (see Supplementary Information).

To make a final estimation of the photon count rate, we should assign values to the constants appearing in Eqs.~\eqref{lin_rate}, \eqref{N_cross_section_SHG_pulse}, \eqref{N_SHG_TPA}. We use realistic parameter values based on those reported in experimental studies. We note that the final results are sensitive to the specific values chosen. The following values of the parameters are used:
$ c=\SI{0.1}{\mole\per\litre}$ (specifically for (R)-BINOL \cite{Hermann2022Jul}), $ A_{\mathrm{beam}}=\SI{1}{\milli\metre\squared}=\SI{1e-6}{\metre\squared}, L=\SI{1}{\centi\metre}=\SI{1e-2}{\metre}, P_0 (P_{\mathrm{av}})=\SI{10}{\milli\watt}$ \cite{Roppel2024Mar}, $
\Delta\Omega=\SI{1e-2}{\steradian}$ \cite{Kohno2016Aug}.

\begin{figure*}[htbp]
    \centering

    \begin{minipage}[t]{0.5\linewidth}
        \raggedright
        \textbf{(a)}\par
        \includegraphics[width=\linewidth]{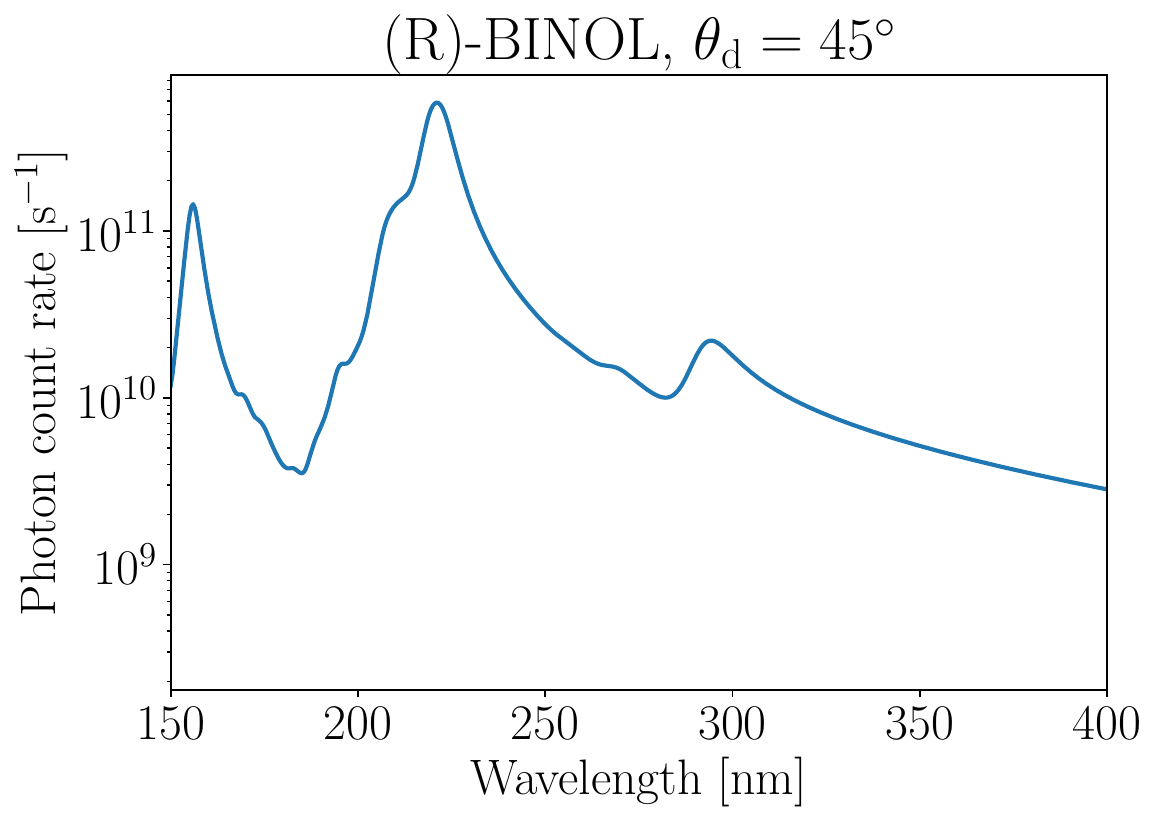}
    \end{minipage}\hfill%
    \begin{minipage}[t]{0.48\linewidth}
        \raggedright
        \textbf{(b)}\par
        \includegraphics[width=\linewidth]{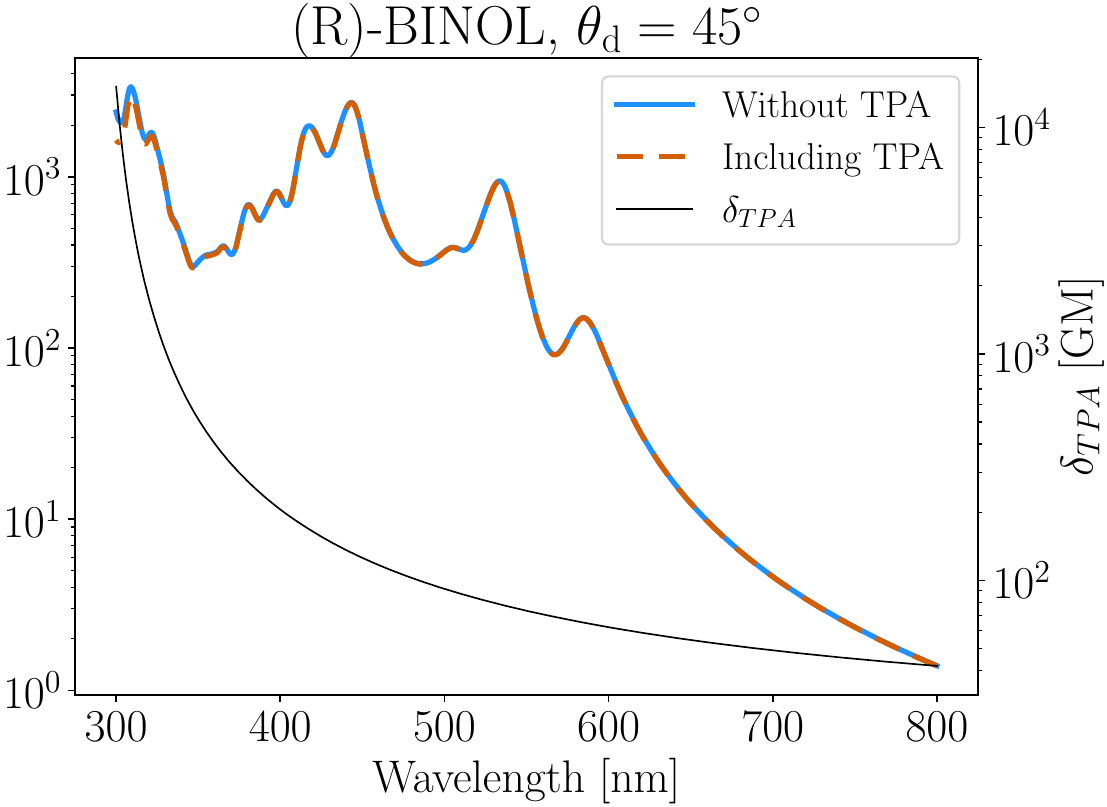}
    \end{minipage}

    \caption{Photon count rate for (R)-BINOL in the (a) linear optical, (b) SHG regime as a function of wavelength at a detector angle $\theta_{\mathrm{d}} = 45^\circ$ calculated using (a) Eq.~\eqref{lin_rate}, (b) Eq.~\eqref{N_SHG_TPA}. The incident light is left-circularly polarized. In panel (b), the right \(y\)-axis shows the TPA cross section $\delta$.}
    \label{fig:lin_counts}
\end{figure*}

For both linear and SHG cases, we consider one angle of $\theta_d = 45^{\circ}$ chosen randomly because, as discussed before, there is no significant angular dependence. We estimate the number of photons per second for (R)-BINOL as an example. The results are presented in Fig.~\ref{fig:lin_counts}. In the linear optical regime [Fig.~\ref{fig:lin_counts} (a)], the photon counts are quite large, even though photons from the incident beam do not contribute out of the forward direction. In the SHG regime [Fig.~\ref{fig:lin_counts} (b)], the photon rate is also reasonably high, allowing detection. Moreover, the TPA does not significantly affect the counts. However, it is important to remember that we assumed an ideal detector in our derivation. The SH photon counts for (R)-CHBrClF and BODIPY are presented in the Supplementary Information. The TPA cross section $\delta$ is plotted in Göppert–Mayer (GM) units, where $1\ [\mathrm{GM}]=10^{-50}\mathrm{cm}^{4}\ \mathrm{s}\ \mathrm{photon}^{-1}$.

Detailed derivations of the expressions presented in this section are provided in the Supplementary Information.

\section{Conclusion}
In this work, we have used a novel computational approach for the quantitative prediction and comparison of off-axis circular dichroism (CD) in the linear regime and second-harmonic generation circular dichroism (SHG-CD) in isotropic solutions of chiral molecules. We have calculated the linear and second-harmonic dipolar responses of a single molecule using the T-matrix and hyper-T-matrix formalisms, respectively, and averaged the responses over molecular orientations to mimic the isotropic solutions. The molecular T-matrix and hyper-T-matrix are obtained, respectively, from the linear polarizability computed with TD-DFT, and from the nonlinear hyper-polarizability computed with TD-DFT and sum-over-states.

We have presented results for chiral (R)-BINOL, (R/S)-CHBrClF, and achiral BODIPY. For the chiral molecules, the calculated SHG-CD was two orders of magnitude larger than the linear CD. The SHG-CD also reversed the sign between the (R) and (S) enantiomers of CHBrClF. For achiral BODIPY, the linear CD vanished, and computational inaccuracies resulted in a residual SHG-CD approximately three orders of magnitude smaller than the values obtained for the chiral molecules. 

The estimated photon counts suggest that both the linear and SHG signals of the considered solutions of molecules are detectable under the assumed conditions. In conclusion, our results suggest that the larger SHG-CD magnitude offers an advantage over linear CD measurements for sensing chiral molecules.

\section*{Acknowledgements}
M.P., M.K., and C.R. acknowledge support through the Deutsche Forschungsgemeinschaft (DFG, German Research Foundation) under Germany’s Excellence Strategy via the Excellence Cluster 3D Matter Made to Order (EXC-2082/2, Grant No. 390761711) and from the Carl Zeiss Foundation via CZF-Focus@HEiKA. M.K. and C.R. acknowledge funding by the Volkswagen Foundation. I.F.C. and C.R. acknowledge support by the Helmholtz Association via the Helmholtz program “Materials Systems Engineering” (MSE). C.R. acknowledges support by the KIT through the “Virtual Materials Design” (VIRTMAT). M.K. and C.R. acknowledge support by the state of Baden–Württemberg through bwHPC and the German Research Foundation (DFG) through grant no. INST 40/575-1 FUGG (JUSTUS 2 cluster) and the HoreKa supercomputer funded by the Ministry of Science, Research and the Arts Baden–Württemberg and by the Federal Ministry of Education and Research. M.K. and C.R. also gratefully acknowledge the computing time made available to them on the high-performance computer HoreKa 2 at the National High-Performance Computing Center NHR@KIT. This center is jointly supported by the Federal Ministry of Research, Technology and Space and the state governments participating in the National High-Performance Computing (NHR) joint funding program (\url{https://go-nhr.de/our-partners}). The authors thank Nikita Ustimenko for fruitful discussions. I.F.-C. warmly thanks the University of Brescia for their hospitality in April 2026, and Costantino de Angelis and Paolo Francescini for useful discussions relevant to the subject of this paper. 
The authors used ChatGPT (GPT-6.1 Sol, OpenAI) to assist with adapting the numerical procedure for averaging over molecular orientations and to check the derivation of the photon-count expression. The averaging procedure and derivation are described in the Supporting Information. ChatGPT was also used for literature searches, language editing, plotting scripts and generation of the schematic in Fig.~1. The authors also used Claude (Claude Opus 5.5; Anthropic) to improve the language of the manuscript. All results were independently verified by the authors.

\section{Data availability}
The Python code used to perform the numerical calculations and generate the figures, along with the necessary datasets, will be made available on Zenodo~\cite{poleva_2026_21979731}. Our in--house developed software \textit{treams} is available from the following url: \url{https://github.com/tfp-photonics/treams}. All the quantum chemistry data produced with the TURBOMOLE program is deposited in the NOMAD database under the following DOI: \url{https://doi.org/10.17172/nomad.qk0a-qsaf}.
\section*{Supporting information}
\begin{itemize}
\item SI.pdf: definition of vector spherical harmonics; T-matrix and hyper-T-matrix; orientational averaging; relation between far field and directional projections; estimation of detected photon counts; influence of two-photon absorption on the photon counts; calculation of structures, optical properties and transition dipole moments; damped sum-over-states approach for first hyperpolarizabilities and two-photon absorption; conversion factors for dynamic polarizabilities and first hyperpolarizabilities
\end{itemize}

\bibliography{main}

\end{document}


\maketitle
\tableofcontents
\newpage

\section*{Overview}

Section~1 defines the vector spherical harmonics, the T-matrix
and hyper-T-matrix, and the transformation between Cartesian
and spherical bases. Section~2 describes the orientational
averaging procedure used in the main text and explains its
validity. Section~3 relates the far field to the directional
projections used in the main text.

Section~4 derives expressions for the detected photon counts
in the linear and SHG regimes under continuous-wave and pulsed
excitation, and presents results for BODIPY and CHBrClF.
Section~5 incorporates two-photon absorption into the
photon-count expressions.

Section~6 provides details of the quantum-chemical calculations and demonstrates good agreement between the sum-over-states approach and quadratic response theory for the electric- electric--electric hyperpolarizability. All 27 components of each of the eight dipolar hyperpolarizability tensors are presented for both enantiomers of CHBrClF, (R)-BINOL, and BODIPY. The section also describes the calculation of two-photon absorption cross sections for circularly polarized light and derives conversion factors from atomic units to SI for dynamic polarizabilities and first hyperpolarizabilities.

\section{T-matrix and hyper-T-matrix }
The total electric field outside an isolated scatterer can be expressed in the basis of vector spherical harmonics as 
\begin{equation}\label{field}
\begin{array}{r}
\mathbf{E}(\mathbf{r})=\sum_{l=1}^{\infty} \sum_{m=-l}^l\left[a_{l m, \mathrm{~N}} \mathbf{N}_{l m}^{(1)}\left(k\mathbf{r}\right)+a_{l m, \mathrm{M}} \mathbf{M}_{l m}^{(1)}\left(k \mathbf{r}\right)+p_{l m, \mathrm{~N}} \mathbf{N}_{l m}^{(3)}\left(k\mathbf{r}\right)+p_{l m, \mathrm{M}} \mathbf{M}_{l m}^{(3)}\left(k\mathbf{r}\right)\right]
\end{array},
\end{equation}
where \cite{Beutel2021, Beutel2024Apr}

\begin{equation} \label{eq5}
\mathbf{M}_{\ell m}^{(n)}\left(k \mathbf{r}\right) =\nabla \times\left(\mathbf{r} \psi^{(n)}_{ \ell m}\left(k r\right)\right)\,,
\end{equation}
\begin{equation}\label{eq6}
\mathbf{N}^{(n)}_{\ell m }\left(k \mathbf{r}\right)=\frac{\nabla \times \mathbf{M}^{(n)}_{\ell m}\left(k \mathbf{r}\right)}{k}\,,
\end{equation}
and
\begin{equation}\label{eq7}
\psi^{(n)}_{\ell m}\left(kr\right)=N_{lm}P_{\ell}^{m}(\cos \theta) z_{\ell}^{(n)}(k r) \mathrm{e}^{\mathrm{i} m \varphi}\,. \\\end{equation}
Here, $N_{lm}$ are the normalization constants
\cite{Beutel2024Apr}
\begin{equation}
N_{\ell m} = \sqrt{\frac{(2\ell + 1)(\ell - m)!}{4\pi \ell (\ell + 1)(\ell + m)!}}\,.
\end{equation}

The indices are defined such that $l\in\mathbb{N}$ and $m\in\mathbb{Z}$, with the restriction $|m|\leq l$. The angular dependence is described by the associated Legendre polynomials $P_l^m(\cos\theta)$, while the radial behavior is contained in the functions $z_l^{(n)}(kr)$. For $n=1$, these functions are spherical Bessel functions, which are regular at the origin and remain finite throughout space. In contrast, choosing $n=3$ yields spherical Hankel functions of the first kind. These represent outgoing spherical waves and therefore satisfy the radiation condition, while becoming singular as $kr\to 0$.

For numerical implementations, the formally infinite multipole expansion in Eq.~\eqref{field} is restricted to a finite number of terms by limiting $l \leq l_{\mathrm{max}}$.

The T-matrix of a single scatterer connects the scattered field coefficient vector $\mathbf p$ with the coefficient vector of the incident field $\mathbf{a}$ in Eq.~\eqref{field} \cite{waterman1965matrix},
\begin{equation}
    \mathbf p = T\mathbf a\,.
\end{equation}

The expression connecting polarizabilities
obtained from quantum chemistry and the optical transition matrices is as follows (\cite{Fernandez-Corbaton2020May}, Eq. (6))
\begin{align}
\left(\begin{array}{ll}
\mathbf{T}_{\mathrm{NN}}\left(\omega\right) & \mathbf{T}_{\mathrm{NM}}\left(\omega\right) \\
\mathbf{T}_{\mathrm{MN}}\left(\omega\right) & \mathbf{T}_{\mathrm{MM}}\left(\omega\right)
\end{array}\right)
&=
\frac{\mathrm{i} c_{\mathrm{h}} Z_{\mathrm{h}} k_{\mathrm{h}}^{3}}{6 \pi}
\left(\begin{array}{cc}
\mathbf{A}(\alpha_{\mathrm{ee}}\left(\omega\right)) \mathbf{A}^{-1} & \mathbf{A}(-\mathrm{i} \alpha_{\mathrm{em}}\left(\omega\right)/ Z_{\mathrm{h}}) \mathbf{A}^{-1} \\
\mathbf{A}(\mathrm{i} \alpha_{\mathrm{me}}\left(\omega\right)/ c_{\mathrm{h}}) \mathbf{A}^{-1} & \mathbf{A}(\alpha_{\mathrm{mm}}\left(\omega\right)/(c_{\mathrm{h}} Z_{\mathrm{h}})) \mathbf{A}^{-1}
\end{array}\right)\ ,
\end{align}

where $\alpha_{ij}\left(\omega\right)$ are the $3 \times 3$ dipolar polarizability tensors with electric and magnetic terms, $\textbf{T}_{mn} \left(\omega\right)$ are $3 \times 3$ components of the dipolar T-matrix. $c_{\mathrm{h}}\left(\omega\right)$
is the speed of light in the surrounding medium, $Z_{\mathrm{h}}\left(\omega\right)$ its wave impedance, $k_{\mathrm{h}}\left(\omega\right) $ its wave number, and $\omega$ is the frequency of the incident light. Here, the matrix \textbf{A} transforms the vector from Cartesian to spherical coordinates, and is defined as \cite{Fernandez-Corbaton2020May}
\begin{equation}\label{amatrix}
 {\mathbf{A} =   \left[\begin{array}{ccc}
\frac{1}{\sqrt{2}} & \frac{i}{\sqrt{2}} & 0 \\
0 & 0 & 1 \\
\frac{-1}{\sqrt{2}} & \frac{i}{\sqrt{2}} & 0
\end{array}\right].}
\end{equation}

 A hyper-T-matrix connects the expansion coefficients of 2 incident coefficient vectors $\mathbf{a}_{1}^{\omega}$ and $\mathbf{a}_{2}^{\omega}$ at the fundamental frequency $\omega$ with the scattered field at the frequency $\omega_{\mathrm{SH}} = 2\omega$ $\mathbf{p}({\omega_{\mathrm{SH}}})$ describing the process of second harmonic generation (SHG),
\begin{equation}\label{eq_THyper}
\mathbf{p}({\omega_{\mathrm{SH}}})
=
\mathbf{T}^{\mathrm{Hyper}}\left(-\omega_{\mathrm{SH}};\omega,\omega\right)
\left(
\mathbf{a}_{1}^{\omega}\otimes\mathbf{a}_{2}^{\omega}
\right).
\end{equation}

\section{Approximation of the rotationally averaged integral}
In this section, we discuss the numerical approximation of the integrals in Eqs.~(6) and (7) in the main text, with particular emphasis on the choice of sampling points used to evaluate these integrals, and on why this set of points is sufficient to accurately evaluate the integrals.

\subsection{Angles $\gamma$ and $\phi$}
A Wigner matrix element is
\begin{equation}
\label{eq:wigner-element}
  \Dmat^l_{mm'}(\phi,\theta,\gamma)
  =
  e^{-im\phi}d^l_{mm'}(\theta)e^{-im'\gamma}\,.
\end{equation}
The rotated linear $T$-matrix is
\begin{equation}
\label{eq:linear-rotation}
  T^R_{ab}
  =
  \sum_{\alpha,\beta}
  \Dmat^1_{a\alpha}(R)
  T_{\alpha\beta}
  \Dmat^{1*}_{b\beta}(R)\,.
\end{equation}
Here $a,b$ are laboratory-frame angular-momentum projection indices, and $\alpha,\beta$ are molecular-frame angular-momentum projection indices. Rotation of the T-matrix in Eq.~\eqref{eq:linear-rotation} corresponds to Eq.~(3) in the main text. Since the $T$-matrix is dipolar ($l_{\max}=1$),
\begin{equation*}
  a,b,\alpha,\beta\in\{-1,0,1\}\,.
\end{equation*}

The following argument applies to both the $\gamma$ and $\phi$ angles, which we refer to as periodic angles from now on. As an example, we consider the $\gamma$ dependence. Using Eq.~\eqref{eq:wigner-element}, the $\gamma$-dependent part of one term in Eq.~\eqref{eq:linear-rotation} is
\begin{equation*}
  e^{-i\alpha\gamma}e^{+i\beta\gamma}
  =
  e^{i(\beta-\alpha)\gamma}\,.
\end{equation*}
Therefore, the linear scattering amplitude contains harmonics
\begin{equation}
\label{eq:amplitude-gamma}
\left\langle
\hat{\mathbf k}_{\mathrm d},\omega,\lambda_{\mathrm d}
\middle|
\mathbf p_{\lambda}\left(\omega,R\right)
\right\rangle
  =
  \sum_{n=-2}^{2}a_n e^{in\gamma}\,.
\end{equation}
Here, $n=\beta-\alpha$, and each coefficient $a_n$ collects all contributions with this index difference, $-2\leq n\leq2$. All information about the $T$-matrix, incident field, and detector has been absorbed into the coefficients $a_{n}$. 

Then the squared quantity becomes,
\begin{align}
  \label{eq:intensity-square}
  \\
  \mathcal{S}^{\mathrm{lin}}_{\lambda}
\left(\omega,\theta_{\mathrm d}, R\right) &=
  \sum_{n=-2}^{2}
  \sum_{n'=-2}^{2}
  a_n a^*_{n'}e^{i(n-n')\gamma}\,,
  \label{eq:intensity-expanded}
\end{align}
where $\mathcal{S}^{\mathrm{lin}}_{\lambda}
\left(\omega,\theta_{\mathrm d}, R\right) =  \left|\left\langle
\hat{\mathbf k}_{\mathrm d},\omega,\lambda_{\mathrm d}
\middle|
\mathbf p_{\lambda}\left(\omega,R\right)
\right\rangle
\right|^2 $. Hence,
\begin{equation}
\label{eq:intensity-harmonics}
 \mathcal{S}^{\mathrm{lin}}_{\lambda}
\left(\omega,\theta_{\mathrm d}, R\right) 
  =
  \sum_{s=-4}^{4}c_s e^{is\gamma}\,.
\end{equation}

If we take now $N_\gamma$ equally spaced points, the discrete average over $\gamma$ is
\begin{equation}
\label{eq:gamma-average}
   \mathcal{S}^{\mathrm{lin}}_{\lambda}
\left(\omega,\theta_{\mathrm d}, \phi, \theta\right) 
  =
  \frac{1}{N_\gamma}
  \sum_{k=0}^{N_\gamma-1}\mathcal{S}^{\mathrm{lin}}_{\lambda}
\left(\omega,\theta_{\mathrm d}, R\right) 
  =
  \sum_{s=-4}^{4}c_s
  \left(
    \frac{1}{N_\gamma}
    \sum_{k=0}^{N_\gamma-1}e^{is\frac{2\pi k}{N_\gamma}}
  \right)\,.
\end{equation}

For equally spaced points, the roots-of-unity identity gives
\begin{equation}
\label{eq:roots-unity}
  \frac{1}{N_\gamma}
  \sum_{k=0}^{N_\gamma-1}e^{is\gamma_k}
  =
  \begin{cases}
    1, & s\equiv0\pmod{N_\gamma}\,,\\
    0, & \text{otherwise}\,.
  \end{cases}
\end{equation}
Since all nonzero harmonics in Eq.~\eqref{eq:gamma-average} must vanish under the average, Eq.~\eqref{eq:roots-unity} shows that $N_\gamma=5$ is the smallest sufficient choice.

The required number of points increases with the maximum angular momentum $l_{\max}$. For a linear $T$-matrix whose input and output multipoles are both truncated at $l_{\max}$, the minimum number of equally spaced points for either periodic Euler angle is
\begin{equation*}
  N_\gamma=N_\phi=4l_{\max}+1\,.
\end{equation*}
Analogously, for a hyper-$T$-matrix whose three multipolar indices are truncated at the same $l_{\max}$, one needs at least
\begin{equation*}
  N_\gamma=N_\phi=6l_{\max}+1
\end{equation*}
equally spaced points for the $\gamma$ and $\phi$ Euler angles.

An important conclusion is that averaging over the periodic Euler angles retains only the zero Fourier harmonics of the scattered field norm. 

\subsection{Polar angle $\theta$. Gauss--Legendre substitution}

Using the product theorem for the Wigner matrices \cite{Varshalovich1988Oct}, the product appearing in Eq.~\eqref{eq:linear-rotation} can be written as
\begin{equation}
\label{eq:product-theorem}
  \Dmat^1_{a\alpha}(R)\Dmat^{1*}_{b\beta}(R)
  =
  \sum_{j=0}^{2}
  \sum_{m=-j}^{j}
  \sum_{n=-j}^{j}
  F^{jmn}_{a\alpha,b\beta}\Dmat^j_{mn}(R)\,,
\end{equation}
where $F^{jmn}_{a\alpha,b\beta}$ denotes the corresponding coupling coefficient. Conservation of the angular-momentum projections imposes
\begin{equation}
\label{eq:projection-rules}
  m=a-b\,,
  \qquad
  n=\alpha-\beta\,.
\end{equation}
Therefore, the most general orientation dependence of the linear amplitude can be written as
\begin{equation}
\label{eq:amplitude-wigner-expansion}
  \left\langle
\hat{\mathbf k}_{\mathrm d},\omega,\lambda_{\mathrm d}
\middle|
\mathbf p_{\lambda}\left(\omega,R\right)
\right\rangle
  =
  \sum_{j=0}^{2}
  \sum_{m=-j}^{j}
  \sum_{n=-j}^{j}
  A^j_{mn}\Dmat^j_{mn}(R)\,,
\end{equation}
where all information about the $T$-matrix, incident field, and detector has been absorbed into the coefficients $A^j_{mn}$.

After applying the product theorem again, the scattering signal has an expansion of the form
\begin{equation}
\label{eq:intensity-wigner-expansion}
   \mathcal{S}^{\mathrm{lin}}_{\lambda}
\left(\omega,\theta_{\mathrm d}, R\right)
  =
  \sum_{K=0}^{4}
  \sum_{P=-K}^{K}
  \sum_{Q=-K}^{K}
  C^K_{PQ}\Dmat^K_{PQ}(R)\,.
\end{equation}

Averaging over $\phi$ and $\gamma$ and using the result of the previous section, we obtain
\begin{equation}
\label{eq:legendre-expansion}
   \mathcal{S}^{\mathrm{lin}}_{\lambda}
\left(\omega,\theta_{\mathrm d}, \theta\right)
  =
  \sum_{K=0}^{4}C^K_{00}d^K_{00}(\theta)
  =
  \sum_{K=0}^{4}c_KP_K(\cos\theta)\,.
\end{equation}
Since $P_K(x)$ is a polynomial of degree $K$, $  \mathcal{S}^{\mathrm{lin}}_{\lambda}
\left(\omega,\theta_{\mathrm d}, \arccos{x}\right)$ is a polynomial of degree at most four in $x=\cos\theta$.

The polar part of the normalized orientational average is
\begin{equation}
\label{eq:polar-average}
   \mathcal{S}^{\mathrm{lin}}_{\lambda}
\left(\omega,\theta_{\mathrm d}\right)
  =
  \frac{1}{2}
  \int_0^\pi \mathcal{S}^{\mathrm{lin}}_{\lambda}
\left(\omega,\theta_{\mathrm d}, \theta\right)\sin\theta\,\dd\theta\,.
\end{equation}
The factor $1/2$ is required because
\begin{equation*}
  \int_0^\pi\sin\theta\,\dd\theta=2\,,
\end{equation*}
so Eq.~\eqref{eq:polar-average} maps the constant function $ \mathcal{S}^{\mathrm{lin}}_{\lambda}
\left(\omega,\theta_{\mathrm d}, \theta\right)=1$ to one.

Introduce
\begin{equation}
\label{eq:cos-substitution}
  x=\cos\theta\,,
  \qquad
  \dd x=-\sin\theta\,\dd\theta\,.
\end{equation}
Then
\begin{equation}
\label{eq:x-average}
\begin{aligned}
  \mathcal{S}^{\mathrm{lin}}_{\lambda}
\left(\omega,\theta_{\mathrm d}\right)
  &=
  \frac{1}{2}
  \int_0^\pi
  \mathcal{S}^{\mathrm{lin}}_{\lambda}
\left(\omega,\theta_{\mathrm d}, \theta\right)\sin\theta\,\dd\theta
  \\
  &=
  \frac{1}{2}
  \int_1^{-1}
  \mathcal{S}^{\mathrm{lin}}_{\lambda}
\left(\omega,\theta_{\mathrm d}, \arccos{x} \right)(-\dd x)
  \\
  &=
  \frac{1}{2}
  \int_{-1}^{1}
  \mathcal{S}^{\mathrm{lin}}_{\lambda}
\left(\omega,\theta_{\mathrm d}, \arccos{x} \right)\,\dd x\,.
\end{aligned}
\end{equation}

This integral can be evaluated using Gauss--Legendre quadrature:
\begin{equation}
\label{eq:gauss-legendre-average}
 \mathcal{S}^{\mathrm{lin}}_{\lambda}
\left(\omega,\theta_{\mathrm d} \right)
  \approx
  \frac{1}{2}
  \sum_{n=1}^{N_\theta}
  w_n \mathcal{S}^{\mathrm{lin}}_{\lambda}
\left(\omega,\theta_{\mathrm d}, \arccos{x_n} \right)\,.
\end{equation}
An $N_\theta$-point Gauss--Legendre quadrature rule integrates exactly every polynomial of degree at most $2N_\theta-1$ \cite{GolubWelsch1969,DavisRabinowitz1984}. Since $ \mathcal{S}^{\mathrm{lin}}_{\lambda}
\left(\omega,\theta_{\mathrm d}, \arccos{x} \right)$ is a polynomial of degree at most four, $N_\theta=3$ is sufficient because
\begin{equation*}
  4\leq2N_\theta-1=2(3)-1=5\,.
\end{equation*}
The corresponding three nodes in $x=\cos\theta$ are
\begin{equation}
\label{eq:three-nodes}
  x_1=-\sqrt{\frac{3}{5}}\,,
  \qquad
  x_2=0\,,
  \qquad
  x_3=+\sqrt{\frac{3}{5}}\,.
\end{equation}
The standard Gauss--Legendre weights for $\int_{-1}^{1}\dd x$ are
\begin{equation*}
  \frac{5}{9}\,,
  \qquad
  \frac{8}{9}\,,
  \qquad
  \frac{5}{9}\,.
\end{equation*}
Because Eq.~\eqref{eq:x-average} contains the additional normalization factor $1/2$, the effective weights for the normalized polar average are
\begin{equation*}
  \frac{5}{18}\,,
  \qquad
  \frac{4}{9}\,,
  \qquad
  \frac{5}{18}\,.
\end{equation*}

For the dipolar hyper-$T$-matrix, the amplitude contains three rank-one rotation factors and therefore has a maximum rotational rank of three. The corresponding scattered field norm has a maximum rank of six. After averaging over $\phi$ and $\gamma$, the remaining polar-angle dependence is consequently a polynomial of degree at most six in $x=\cos\theta$. Therefore, $N_\theta=4$ is sufficient, since a four-point Gauss--Legendre rule is exact through degree
\begin{equation*}
  2N_\theta-1=2(4)-1=7\,.
\end{equation*}

In our case, for the linear simulation, we need $75$ angles, for the nonlinear case, $196$ angles.

A related product-quadrature construction for rotational averages is discussed in Ref.~\cite{Blech2024Oct}.

\section{Directional scattering}

Let us prove that
\begin{equation}\label{dir_scat}
\left|
\mathbf E_{\mathrm{sc},\lambda}
\left(\hat{\mathbf k}_{\mathrm d},r,\nu\right)
\right|^2
=
\frac{1}{16\pi^2(kr)^2}
\sum_{\lambda_{\mathrm d}=\pm1}
\left|
\left\langle
\hat{\mathbf k}_{\mathrm d},\nu,\lambda_{\mathrm d}
\middle|
\mathbf p_{\lambda}\left(\nu\right)
\right\rangle
\right|^2 \,,
\qquad
kr\gg1\,,
\end{equation}
where
\begin{equation}
\left\langle
\hat{\mathbf k}_{\mathrm d},\nu,\lambda_{\mathrm d}
\right|
=
\sum_{\ell m}
\mathcal{C}_{\ell m\lambda_{\mathrm d}}^{*}
\bra{\ell m\lambda_{\mathrm d}}\left(\theta_{\mathrm d},\phi_{\mathrm d},\nu\right)\,,
\end{equation}

if the scattered field can be expanded as
\begin{equation}
\mathbf E_{\mathrm{sc},\lambda}
\left(\hat{\mathbf k}_{\mathrm d},r,\nu\right)
=
\sum_{\ell m}
\sum_{\lambda_{\mathrm d}=\pm1}
p_{\ell m\lambda_{\mathrm d},\lambda}(\nu)
\ket{\ell m\lambda_{\mathrm d}}^{(3)}
\left(\theta_{\mathrm d},\phi_{\mathrm d},r,\nu\right)\,,
\end{equation}
where
\begin{equation}
\ket{\ell m\lambda_{\mathrm d}}^{(3)}
=
\frac{
\mathbf N_{\ell m}^{(3)}
+
\lambda_{\mathrm d}\mathbf M_{\ell m}^{(3)}
}{\sqrt{2}}\,.
\end{equation}

Here, we keep both angular coordinates
$\theta_{\mathrm d}$ and $\phi_{\mathrm d}$ explicitly.

From Ref.~\cite{Beutel2024Apr}, Eq.~[31],
\begin{equation}
\mathcal C_{\ell m\lambda_{\mathrm d}}^{*}
\left(\theta_{\mathrm d},\phi_{\mathrm d}\right)
=
4\pi N_{\ell m}
\left[
\tau_{\ell m}\left(\theta_{\mathrm d}\right)
+
\lambda_{\mathrm d}
\pi_{\ell m}\left(\theta_{\mathrm d}\right)
\right]
e^{im\phi_{\mathrm d}}
(-i)^\ell \,.
\end{equation}

From Ref.~\cite{Beutel2024Apr}, Eqs.~[11a] and [11b],
\begin{equation}
\mathbf M_{\ell m}^{(3)}
\left(\theta_{\mathrm d},\phi_{\mathrm d},r,\nu\right)
=
N_{\ell m}
\left[
i\pi_{\ell m}\left(\theta_{\mathrm d}\right)
\hat{\boldsymbol{\theta}}_{\mathrm d}
-
\tau_{\ell m}\left(\theta_{\mathrm d}\right)
\hat{\boldsymbol{\phi}}_{\mathrm d}
\right]
e^{im\phi_{\mathrm d}}
h_\ell^{(1)}\!\left(kr\right)\,.
\end{equation}

Here $k = \nu/c$. For \(kr\to\infty\),
\begin{equation}
h_\ell^{(1)}\!\left(kr\right)
\xrightarrow{kr\to\infty}
(-i)^{\ell+1}
\frac{e^{ikr}}{kr}\,.
\end{equation}

Therefore,
\begin{equation}
\mathbf M_{\ell m}^{(3)}
\left(\theta_{\mathrm d},\phi_{\mathrm d},r,\nu\right)
\xrightarrow{kr\to\infty}
\frac{e^{ikr}}{kr}
N_{\ell m}
(-i)^{\ell+1}
\left[
i\pi_{\ell m}\left(\theta_{\mathrm d}\right)
\hat{\boldsymbol{\theta}}_{\mathrm d}
-
\tau_{\ell m}\left(\theta_{\mathrm d}\right)
\hat{\boldsymbol{\phi}}_{\mathrm d}
\right]
e^{im\phi_{\mathrm d}}\,.
\end{equation}

Similarly,
\begin{equation}
\mathbf N_{\ell m}^{(3)}
\left(\theta_{\mathrm d},\phi_{\mathrm d},r,\nu\right)
\xrightarrow{kr\to\infty}
\frac{e^{ikr}}{kr}
(-i)^\ell
\hat{\mathbf r}
\times
\mathbf X_{\ell m}\left(\theta_{\mathrm d},\phi_{\mathrm d}\right)\,.
\end{equation}

Using
\begin{equation}
\hat{\mathbf r}
\times
\mathbf X_{\ell m}
=
\begin{vmatrix}
\hat{\mathbf r}
&
\hat{\boldsymbol{\theta}}_{\mathrm d}
&
\hat{\boldsymbol{\phi}}_{\mathrm d}
\\
1 & 0 & 0\\
0 & X_{\theta_{\mathrm d}} & X_{\phi_{\mathrm d}}
\end{vmatrix}
=
-
X_{\phi_{\mathrm d}}
\hat{\boldsymbol{\theta}}_{\mathrm d}
+
X_{\theta_{\mathrm d}}
\hat{\boldsymbol{\phi}}_{\mathrm d}\,,
\end{equation}
we obtain
\begin{equation}
\mathbf N_{\ell m}^{(3)}
\left(\theta_{\mathrm d},\phi_{\mathrm d},r,\nu\right)
\xrightarrow{kr\to\infty}
\frac{e^{ikr}}{kr}
(-i)^\ell
N_{\ell m}
\left[
\tau_{\ell m}\left(\theta_{\mathrm d}\right)
\hat{\boldsymbol{\theta}}_{\mathrm d}
+
i\pi_{\ell m}\left(\theta_{\mathrm d}\right)
\hat{\boldsymbol{\phi}}_{\mathrm d}
\right]
e^{im\phi_{\mathrm d}}\,.
\end{equation}

Hence,
\begin{align}\label{some_eq}
\ket{\ell m\lambda_{\mathrm d}}^{(3)}
\left(\theta_{\mathrm d},\phi_{\mathrm d},r,\nu\right)
&\xrightarrow{kr\to\infty}
\frac{e^{ikr}}{kr}
(-i)^\ell
N_{\ell m}
e^{im\phi_{\mathrm d}}
\nonumber\\
&\quad\times
\left[
\hat{\boldsymbol{\theta}}_{\mathrm d}
\frac{
\tau_{\ell m}\left(\theta_{\mathrm d}\right)
+
\lambda_{\mathrm d}\pi_{\ell m}\left(\theta_{\mathrm d}\right)
}{\sqrt{2}}
+
i\hat{\boldsymbol{\phi}}_{\mathrm d}
\frac{
\pi_{\ell m}\left(\theta_{\mathrm d}\right)
+
\lambda_{\mathrm d}\tau_{\ell m}\left(\theta_{\mathrm d}\right)
}{\sqrt{2}}
\right]\,.
\end{align}

Since
\begin{equation}
\pi_{\ell m}\left(\theta_{\mathrm d}\right)
+
\lambda_{\mathrm d}\tau_{\ell m}\left(\theta_{\mathrm d}\right)
=
\lambda_{\mathrm d}
\left[
\tau_{\ell m}\left(\theta_{\mathrm d}\right)
+
\lambda_{\mathrm d}\pi_{\ell m}\left(\theta_{\mathrm d}\right)
\right]\,,
\end{equation}
Eq.~\eqref{some_eq} becomes
\begin{align}
\ket{\ell m\lambda_{\mathrm d}}^{(3)}
\left(\theta_{\mathrm d},\phi_{\mathrm d},r,\nu\right)
&\xrightarrow{kr\to\infty}
\frac{e^{ikr}}{kr}
(-i)^\ell
N_{\ell m}
e^{im\phi_{\mathrm d}}
\left[
\tau_{\ell m}\left(\theta_{\mathrm d}\right)
+
\lambda_{\mathrm d}\pi_{\ell m}\left(\theta_{\mathrm d}\right)
\right]
\nonumber\\
&\quad\times
\frac{1}{\sqrt{2}}
\left(
\hat{\boldsymbol{\theta}}_{\mathrm d}
+
i\lambda_{\mathrm d}
\hat{\boldsymbol{\phi}}_{\mathrm d}
\right)\,.
\end{align}

Defining the unitary polarization vector
\begin{equation}
\hat{\mathbf e}_{\lambda_{\mathrm d}}
\left(\theta_{\mathrm d},\phi_{\mathrm d}\right)
=
\frac{1}{\sqrt{2}}
\left(
\hat{\boldsymbol{\theta}}_{\mathrm d}
+
i\lambda_{\mathrm d}
\hat{\boldsymbol{\phi}}_{\mathrm d}
\right)\,,
\qquad
\left|
\hat{\mathbf e}_{\lambda_{\mathrm d}}
\left(\theta_{\mathrm d},\phi_{\mathrm d}\right)
\right|^2
=1\,,
\end{equation}
we find
\begin{equation}
\ket{\ell m\lambda_{\mathrm d}}^{(3)}
\left(\theta_{\mathrm d},\phi_{\mathrm d},r,\nu\right)
\xrightarrow{kr\to\infty}
\frac{e^{ikr}}{kr}
\frac{1}{4\pi}
\mathcal C_{\ell m\lambda_{\mathrm d}}^{*}
\left(\theta_{\mathrm d},\phi_{\mathrm d},\nu\right)
\hat{\mathbf e}_{\lambda_{\mathrm d}}
\left(\theta_{\mathrm d},\phi_{\mathrm d}\right)\,.
\end{equation}

Substitution into the scattered-field expansion gives
\begin{align}
\mathbf E_{\mathrm{sc},\lambda}
\left(\hat{\mathbf k}_{\mathrm d},r,\nu\right)
&\xrightarrow{kr\to\infty}
\frac{e^{ikr}}{4\pi kr}
\sum_{\lambda_{\mathrm d}=\pm1}
\hat{\mathbf e}_{\lambda_{\mathrm d}}
\left(\theta_{\mathrm d},\phi_{\mathrm d}\right)
\nonumber\\
&\qquad\times
\sum_{\ell m}
\mathcal C_{\ell m\lambda_{\mathrm d}}^{*}
\left(\theta_{\mathrm d},\phi_{\mathrm d}\right)
p_{\ell m\lambda_{\mathrm{d}}, \lambda}\,.
\end{align}

Because the two helicity polarization vectors are orthonormal,
\begin{equation}
\hat{\mathbf e}_{\lambda_{\mathrm d}}^{*}
\cdot
\hat{\mathbf e}_{\lambda_{\mathrm d}'}
=
\delta_{\lambda_{\mathrm d}\lambda_{\mathrm d}'}\,,
\end{equation}
the norm squared is
\begin{equation}
\left|
\mathbf E_{\mathrm{sc},\lambda}
\left(\hat{\mathbf k}_{\mathrm d},r,\nu\right)
\right|^2
=
\frac{1}{16\pi^2(kr)^2}
\sum_{\lambda_{\mathrm d}=\pm1}
\left|
\sum_{\ell m}
\mathcal C_{\ell m\lambda_{\mathrm d}}^{*}
\left(\theta_{\mathrm d},\phi_{\mathrm d},\nu\right)
p_{\ell m\lambda_{\mathrm d},\lambda}\left(\nu\right)
\right|^2\,.
\end{equation}
Therefore, Eq.~\eqref{dir_scat} is correct.

\section{Number of clicks estimation}
 
As shown in the main text, the SHG CD shows higher values than the CD in the linear case. However, we still need to estimate whether it is possible to actually measure the signal in the second harmonic case. To do this, we calculate the number of photons per second that reach the detector. In the following calculations, we assume an ideal detector with a quantum efficiency of 100\%. In reality, the detector efficiency is lower, which would reduce the measured photon count rate.

We start by deriving the corresponding expression in the linear case. Since the signal is measured at a particular scattering angle, we consider the photon rate per unit solid angle. This quantity is obtained by dividing the scattered power per unit solid angle in the selected direction by the energy of one photon, $\hbar \omega$. We assume that the detector collects the light in air. For one molecule orientation defined by 3 Euler angles $R\equiv(\phi,\vartheta,\gamma)$ and the incident light with helicity $\lambda$, the expression reads:

\begin{equation}\label{rate_power}
\frac{\mathrm{d}^2N_{\lambda}\left(\omega, \theta_{\mathrm d}, R\right)}{\mathrm{d}\Omega \mathrm{d}t}
=\frac{1}{{\hbar \omega}}\frac{\mathrm{d}P_{\lambda}\left(\hat{\mathbf k}_{\mathrm d},r,\omega, R\right)}{{\mathrm{d}}\Omega} = \frac{\frac{1}{2}c\varepsilon_0\left|\mathbf E_{\mathrm{sc},\lambda}
\left(\hat{\mathbf k}_{\mathrm d},r,\omega, R\right)\right|^2r^2}{\hbar \omega}\,,
\end{equation}
where $\mathbf E_{\mathrm{sc},\lambda}
\left(\hat{\mathbf k}_{\mathrm d},r,\nu, R\right)$ is the electric field calculated for $kr \gg 1$ in the direction of the detector. $c$ and $\varepsilon_0$ denote the speed of light in vacuum and the vacuum permittivity, respectively. 

If we now substitute Eq. \eqref{dir_scat} into Eq. \eqref{rate_power},
\begin{equation}\label{N_cross_section}
\begin{gathered}
\frac{\mathrm{d}^2N_{\lambda}\left(\omega, \theta_{\mathrm d}, R\right)}{\mathrm{d}\Omega \mathrm{d}t} = \frac{1}{2}\frac{c\varepsilon_0|\mathbf{E}_0|^2}{\hbar \omega}
\frac{1}{16\pi^2(kr)^2}
\sum_{\lambda_{\mathrm d}=\pm1}
\left|
\left\langle
\hat{\mathbf k}_{\mathrm d},\omega,\lambda_{\mathrm d}
\middle|
\mathbf p^{\mathrm{norm}}_{\lambda}\left(\omega, R\right)
\right\rangle
\right|^2 
 =\\
=\frac{I_0}{\hbar \omega}\frac{\mathrm{d}\sigma_{\lambda}}
{\mathrm{d}\Omega}
\left(\omega,\hat{\mathbf k}_{\mathrm d},R\right)=\\
=\Phi_{\mathrm{inc}}
\frac{\mathrm{d}\sigma_{\lambda}}
{\mathrm{d}\Omega}
\left(\omega,\hat{\mathbf k}_{\mathrm d},R\right)\,,
\end{gathered}
\end{equation}

where $\Phi_{\mathrm{inc}}$ is the incident flux of photons. We use the notation introduced in the main text; in particular,
$ \mathbf p^{\mathrm{norm}}_{\lambda}\left(\omega, R\right)$ denotes the normalized by the incident field amplitude $E_0$ scattered-field coefficient vector for incident helicity $\lambda$. $\displaystyle \frac{\mathrm{d}\sigma_{\lambda}}
{\mathrm{d}\Omega}
\left(\omega,\hat{\mathbf k}_{\mathrm d},R\right)$ is the differential scattering cross section. $
\left\langle
\hat{\mathbf k}_{\mathrm d},\omega,\lambda_{\mathrm d}
\right|$ is a plane-wave state propagating in the
detector direction $\hat{\mathbf k}_{\mathrm d}$ specified by
the polar angle $\theta_{\mathrm d}$.

Since we are considering the solution of molecules, to get the final answer, we need to calculate the rotational average and multiply the result of Eq.~\eqref{N_cross_section} by the number of illuminated molecules in the solution. Moreover, to estimate the photon rate per second, we need to multiply Eq.~\eqref{N_cross_section} by the detection solid angle \(\Delta\Omega\). Finally,

\begin{equation}\label{lin_rate}
\begin{gathered}
\frac{\mathrm{d}N_{\text{sol}, \lambda}\left(\omega\right)}{\mathrm{d}t} =
N_{\mathrm{molecules}}
\frac{I_0}{\hbar\omega}
\left\langle
\frac{\mathrm{d}\sigma_{\lambda}}
{\mathrm{d}\Omega}
(\omega,\hat{\mathbf k}_{\mathrm d})\right\rangle_R
\Delta\Omega
=\\
=\left(
{c_{\mathrm{mol}}N_{\mathrm A}}
A_{\mathrm{beam}}L
\right)
\frac{P_0}{A_{\mathrm{beam}}\hbar\omega}
\left\langle
\frac{\mathrm{d}\sigma_{\lambda}}
{\mathrm{d}\Omega}
(\omega,\hat{\mathbf k}_{\mathrm d})\right\rangle_R
\Delta\Omega
=\\
=c_{\mathrm{mol}}N_{\mathrm A} L
\frac{P_0}{\hbar\omega}
\left\langle
\frac{\mathrm{d}\sigma_{\lambda}}
{\mathrm{d}\Omega}
(\omega,\hat{\mathbf k}_{\mathrm d})\right\rangle_R
\Delta\Omega\,.
\end{gathered}
\end{equation}

Here, $ \displaystyle \frac{\mathrm{d}N_{\text{sol}, \lambda}\left(\omega\right)}{\mathrm{d}t}$ is the number of photons per second scattered from the whole illuminated solution volume and collected into the detection solid angle \(\Delta\Omega\). \(N_{\mathrm{molecules}}\) is the total number of molecules in the illuminated volume \(A_{\mathrm{beam}}L\), where \(A_{\mathrm{beam}}\) is the beam cross-sectional area and \(L\) is the illuminated length of the cuvette. The quantity $c_{\mathrm{mol}}$ is the molar concentration, and \(N_{\mathrm A}\) is Avogadro's constant. The incident intensity is \(I_0=P_0/A_{\mathrm{beam}}\), where \(P_0\) is the incident laser power.


In the case of the SHG, to construct an expression analogous to Eq.~\eqref{lin_rate}, we must account for the presence of two incident fields. Consequently, $\displaystyle \frac{\mathrm dN_{\mathrm{sol},\lambda}^{\mathrm{SHG}}\left(\omega_{\mathrm{SH}}, \theta_{\mathrm d}\right)}
{\mathrm dt}$ should be proportional to $|E_0|^4$. Already taking into account the detection solid angle and the number of molecules in the solution, Eq.~\eqref{rate_power} becomes,

\begin{equation}\label{N_cross_section_SHG}
\begin{gathered}
\frac{\mathrm dN_{\mathrm{sol},\lambda}^{\mathrm{SHG}}\left(\omega_{\mathrm{SH}}, \theta_{\mathrm d}\right)}
{\mathrm dt} = \left(
{c_{\mathrm{mol}}N_{\mathrm A}}
A_{\mathrm{beam}}L
\right)\frac{1}{2}\frac{c\varepsilon_0}{\hbar \omega_{\mathrm{SH}}}\frac{1}{16\pi^2k^2_{\omega_{\mathrm{SH}}}}
\sum_{\lambda_{\mathrm d}=\pm1}
\left\langle\left|
\left\langle
\hat{\mathbf k}_{\mathrm d},\omega_{\mathrm{SH}},\lambda_{\mathrm d}
\middle|
\mathbf p_{\lambda}(\omega_{\mathrm{SH}},R)
\right\rangle
\right|^2\right\rangle_R \Delta\Omega
 =\\
  = \left(
c_{\mathrm{mol}}N_{\mathrm A}
A_{\mathrm{beam}}L
\right)\frac{1}{2}\frac{c\varepsilon_0 |E_0|^2}{\hbar \omega_{\mathrm{SH}}}
\frac{1}{16\pi^2k^2_{\omega_{\mathrm{SH}}}}\left(|E_0|^2\sum_{\lambda_{\mathrm d}=\pm1}
\left\langle\left|
\left\langle
\hat{\mathbf k}_{\mathrm d},\omega_{\mathrm{SH}},\lambda_{\mathrm d}
\middle|
\mathbf p^{\mathrm{norm}}_{\lambda}(\omega_{\mathrm{SH}},R)
\right\rangle
\right|^2\right\rangle_R \right)\Delta\Omega=\\
=
{c_{\mathrm{mol}}N_{\mathrm A}}
L
\frac{P_0}{\hbar \omega_{\mathrm{SH}}}\displaystyle \left\langle\frac{\mathrm{d}\sigma_{\lambda}^{\mathrm{SHG}}}
{\mathrm{d}\Omega}
\left(\omega_{\mathrm{SH}},\hat{\mathbf k}_{\mathrm d}\right)\right\rangle_R\Delta\Omega = \\
 = c_{\mathrm{mol}}N_{\mathrm A}L
\frac{P_0}
{\hbar\omega_{\mathrm{SH}}}\frac{2P_0}{c\varepsilon_0  A_{\mathrm{beam}}}
\left\langle\frac{\mathrm d\eta_{\lambda}^{\mathrm{SHG}}}
{\mathrm d\Omega}
\left(\omega_{\mathrm{SH}},\hat{\mathbf k}_{\mathrm d}\right)\right\rangle_R
\Delta\Omega\,. 
\end{gathered}
\end{equation}
Here, we again use the notation introduced in the main text. 
$\mathbf p^{\mathrm{norm}}_{\lambda}(\omega_{\mathrm{SH}},R)$ denotes the normalized by the incident field amplitude $E_0^2$ SHG scattered-field coefficient vector for incident helicity $\lambda$. $\displaystyle\left\langle\frac{\mathrm d\sigma_{\lambda}^{\mathrm{SHG}}}
{\mathrm d\Omega}
\left(\omega_{\mathrm{SH}},\hat{\mathbf k}_{\mathrm d}\right)\right\rangle_R$ is the SHG differential scattering cross section.  $\displaystyle\left\langle\frac{\mathrm d\eta_{\lambda}^{\mathrm{SHG}}}
{\mathrm d\Omega}
\left(\omega_{\mathrm{SH}},\hat{\mathbf k}_{\mathrm d}\right)\right\rangle_R$ was introduced to clearly distinguish the quantities calculated using our workflow from those determined by the incident-field conditions.

\begin{figure*}[htbp]
    \centering
\includegraphics[width=0.6\linewidth]{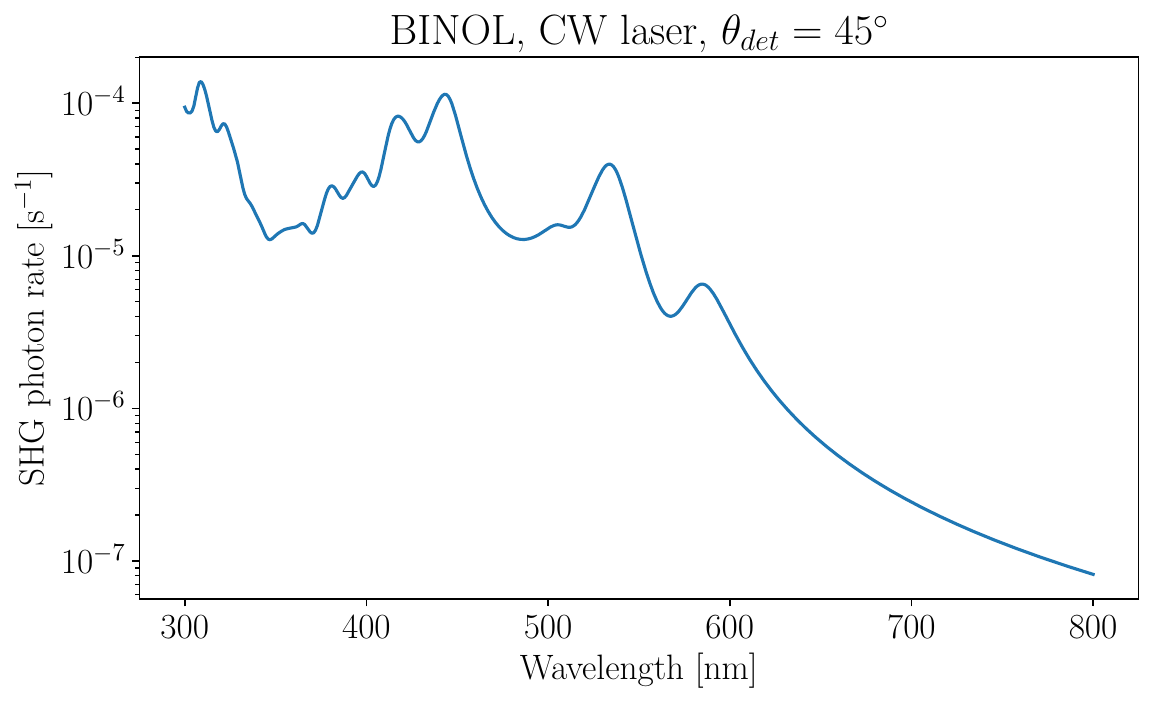}
   \caption{Photon counts for BINOL in the SHG regime as a function of wavelength at a detector angle $\theta_{\mathrm{d}} = 45^{\mathrm{\circ}}$. The incident light is left-circularly polarized.}
    \label{fig:cw_shg_rate}
\end{figure*}

Having constructed Eq.~\eqref{N_cross_section_SHG}, we can estimate the rate of SHG photons per second detected from the BINOL molecules. The following values of the parameters are used:
$ c_{\mathrm{BINOL}}=\SI{0.1}{\mole\per\litre}$ \cite{Hermann2022Jul},  $ A_{\mathrm{beam}}=\SI{1}{\milli\metre\squared}=\SI{1e-6}{\metre\squared}, L=\SI{1}{\centi\metre}=\SI{1e-2}{\metre}, P_0=\SI{10}{\milli\watt}$ (this value is taken from \cite{Roppel2024Mar}), $E_0 = \SI{2.74e3}{\volt\per\metre},
\lambda=\SI{266}{\nano\metre}$,
$\Delta\Omega=\SI{1e-2}{\steradian}$. The results are presented in Fig.~\ref{fig:cw_shg_rate}.

The estimates above assume a continuous-wave laser. To increase photon count rate, we consider pulsed excitation, which is commonly employed in experiments on second-harmonic scattering from molecular solutions \cite{Kaatz1996Apr, Marble2020Mar, Verreault2020Jan}. We consider the instantaneous photon rate at first,

\begin{equation}
\label{nonlin_rate_instantaneous}
\frac{\mathrm dN_{\mathrm{sol},\lambda}^{\mathrm{SHG}}\left(\omega_{\mathrm{SH}}, \theta_{\mathrm d}, t\right)}
{\mathrm dt}
=
 c_{\mathrm{mol}}N_{\mathrm A}L
\frac{2P(t)^2}
{c\varepsilon_0A_{\mathrm{beam}}\hbar\omega_{\mathrm{SH}}}
\left\langle\frac{\mathrm d\eta_{\lambda}^{\mathrm{SHG}}}
{\mathrm d\Omega}
\left(\omega_{\mathrm{SH}},\hat{\mathbf k}_{\mathrm d}\right)\right\rangle_R
\Delta\Omega \,.
\end{equation}

The detector measures the average rate over many pulses:

\begin{equation}
\label{nonlin_rate_average}
\begin{gathered}
\left\langle
\frac{\mathrm dN_{\mathrm{sol},\lambda}^{\mathrm{SHG}}\left(\omega_{\mathrm{SH}}, \theta_{\mathrm d}, t\right)}
{\mathrm dt}
\right\rangle_{\mathrm{exp.\ time}}
=
f_{\mathrm{rep}}
\int_{-\infty}^{\infty}
\frac{\mathrm dN_{\mathrm{sol},\lambda}^{\mathrm{SHG}}\left(\omega_{\mathrm{SH}}, \theta_{\mathrm d}, t\right)}
{\mathrm{d}t}
\,\mathrm{d}t  =\\
= 
{c_{\mathrm{mol}}N_{\mathrm A}}
L
\frac{2}{c\varepsilon_0A_{\mathrm{beam}}\hbar\omega_{\mathrm{SH}}}
\left\langle\frac{\mathrm d\eta_{\lambda}^{\mathrm{SHG}}}
{\mathrm d\Omega}
\left(\omega_{\mathrm{SH}},\hat{\mathbf k}_{\mathrm d}\right)\right\rangle_R
\Delta\Omega
\,
f_{\mathrm{rep}}
\int_{-\infty}^{\infty}
P^2(t)\,\mathrm{d}t\,,
\end{gathered}
\end{equation}

where $f_{\mathrm{rep}}$ is the repetition rate. If we consider a Gaussian pulse,

\begin{equation}
P(t)
=
P_{\mathrm{peak}}
\exp\left(
-\frac{4\ln 2}{\tau^2}t^2
\right)\,,
\end{equation}

where $\tau$ is the full width at half maximum or duration of one pulse. Then, the average power reads as
\begin{equation}
\begin{gathered}
P_{\mathrm{av}}
=
f_{\mathrm{rep}}
\int_{-\infty}^{\infty}
P(t)\,\mathrm{d}t=\\
= P_{\mathrm{peak}}f_{\mathrm{rep}}\tau\sqrt{\frac{\pi}{4\ln 2}}\,.
\end{gathered}
\end{equation}
To derive the final expression of Eq.~\eqref{nonlin_rate_average}, we need to evaluate the following quantity,
\begin{equation}
\begin{gathered}
f_{\mathrm{rep}}
\int_{-\infty}^{\infty}
P^2(t)\,\mathrm{d}t
=P_{\mathrm{peak}}^2\tau \sqrt{\frac{\pi}{8\ln2}} = \\
= P_{\mathrm{av}}^2
\frac{1}{f_{\mathrm{rep}}\tau}
\sqrt{\frac{2\ln 2}{\pi}}\,.
\end{gathered}
\end{equation}

Substituting this into Eq.~\eqref{nonlin_rate_average} we get:
\begin{equation}
\label{nonlin_rate_pulsed_gaussian}
\begin{aligned}
\left\langle\frac{\mathrm dN_{\mathrm{sol},\lambda}^{\mathrm{SHG}}\left(\omega_{\mathrm{SH}}, \theta_{\mathrm d}\right)}
{\mathrm dt}\right\rangle_{\mathrm{exp.\ time}}
=
c_{\mathrm{mol}}N_{\mathrm A}L
\frac{2P_{\mathrm{av}}^2}
{c\varepsilon_0A_{\mathrm{beam}}\hbar\omega_{\mathrm{SH}}}
\left\langle\frac{\mathrm d\eta_{\lambda}^{\mathrm{SHG}}}
{\mathrm d\Omega}
\left(\omega_{\mathrm{SH}},\hat{\mathbf k}_{\mathrm d}\right)\right\rangle_R
\Delta\Omega\frac{1}{f_{\mathrm{rep}}\tau}
\sqrt{\frac{2\ln 2}{\pi}}  \,.
\end{aligned}
\end{equation}

\section{Two photon absorption}
As discussed in the main text, TPA is a process that can compete with the SHG at certain frequencies, so it is essential to consider it. The TPA depletion of the pump is expressed via the following differential equation \cite{Rumi2010TwoPhoton},

\begin{equation}
\label{eq:tpa_propagation}
\frac{\partial \Phi_{\lambda}(z)}{\partial z}
=-c_{\mathrm{mol}}N_{\mathrm A}\,\delta\Phi_{\lambda}^2(z)\,,
\end{equation}
where $\Phi_{\lambda}$ is the photon flux, $\delta$ is the TPA cross section. By solving this differential equation, we get

\begin{equation}
\label{eq:flux_solution}
\Phi_{\lambda}(z)
=
\frac{\Phi_{\mathrm{inc}, \lambda}}
{1+c_{\mathrm{mol}}N_{\mathrm A}\,\delta\Phi_{\mathrm{inc}, \lambda}z}\,,
\end{equation}

where $\Phi_{\mathrm{inc}, \lambda}$ is the incident photon flux.

As shown in the previous section, $\displaystyle\frac{\mathrm dN_{\mathrm{sol},\lambda}^{\mathrm{SHG}}\left(\omega_{\mathrm{SH}}, \theta_{\mathrm d}\right)}
{\mathrm dt}  \propto |E_0|^4 \propto \Phi_{\mathrm{inc}, \lambda}^2$. Hence,
\begin{equation}
\frac{\mathrm dN_{\mathrm{sol},\lambda}^{\mathrm{SHG}}\left(\omega_{\mathrm{SH}}, \theta_{\mathrm d}, z\right)}
{\mathrm dt} 
\propto
\frac{\Phi_{\mathrm{inc}}^2}
{\left(1+c_{\mathrm{mol}}N_{\mathrm A}\delta\Phi_{\mathrm{inc}}z\right)^2}
\,\mathrm{d}z\,.
\end{equation}
The total SHG signal is generated throughout the cuvette, so it must be integrated over $z$:
\begin{equation}
\begin{aligned}
\int_0^L \Phi_{\lambda}^2(z)\,\mathrm{d}z
&=
\Phi_{\mathrm{inc}, \lambda}^2
\int_0^L
\frac{\mathrm{d}z}
{\left(1+c_{\mathrm{mol}}N_{\mathrm A}\delta\Phi_{\mathrm{inc}, \lambda}z\right)^2}
\\
&=
\frac{\Phi_{\mathrm{inc}, \lambda}^2L}{1+c_{\mathrm{mol}}N_{\mathrm A}\delta\Phi_{\mathrm{inc}, \lambda}L}\,.
\end{aligned}
\end{equation}

Therefore,

\begin{equation}\label{N_SHG_TPA}
\frac{\mathrm dN_{\mathrm{sol},\lambda}^{\mathrm{SHG, TPA}}\left(\omega_{\mathrm{SH}}, \theta_{\mathrm d}\right)}
{\mathrm dt} 
=
\frac{\mathrm dN_{\mathrm{sol},\lambda}^{\mathrm{SHG}}\left(\omega_{\mathrm{SH}}, \theta_{\mathrm d}\right)}
{\mathrm dt} \frac{1}{1+c_{\mathrm{mol}}N_{\mathrm A}\delta\Phi_{\mathrm{inc}, \lambda}L}\,.
\end{equation}

\begin{figure*}[htbp]
    \centering
    \begin{minipage}[t]{0.485\linewidth}
        \textbf{(a)}\par
        \includegraphics[width=\linewidth]{N_SHG_TPA_CHBrClF.pdf}
    \end{minipage}\hfill
    \begin{minipage}[t]{0.485\linewidth}
        \textbf{(b)}\par
        \includegraphics[width=\linewidth]{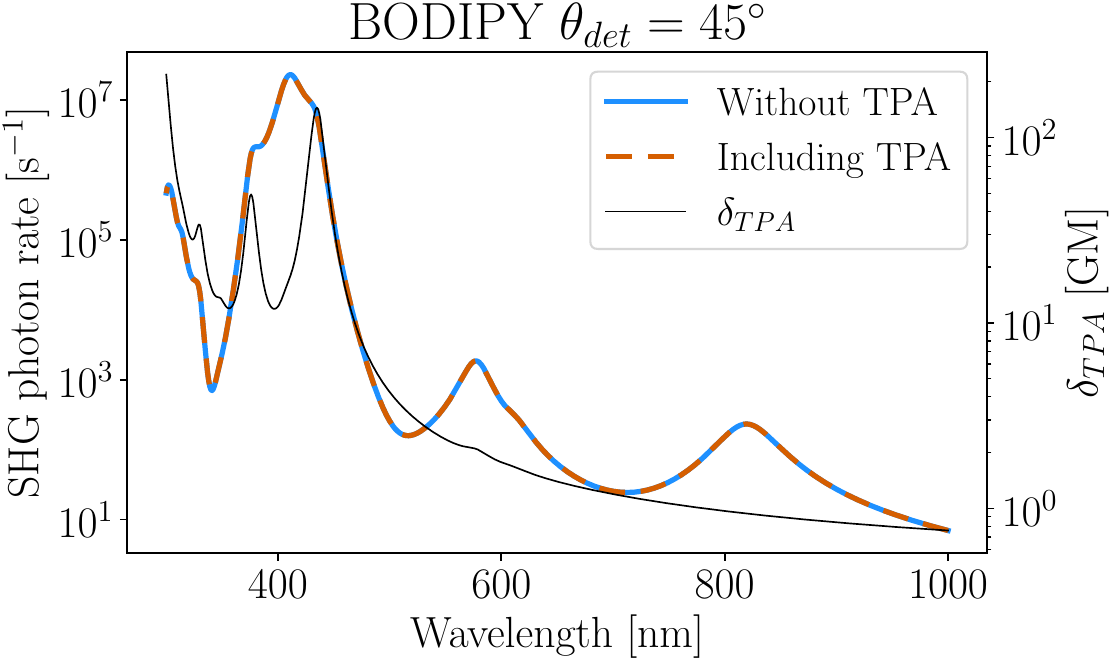}
    \end{minipage}
    \caption{SHG photon rates for (a) (R)-CHBrClF and (b) BODIPY
    as a function of excitation wavelength at a detection angle of
    $\theta_{\mathrm{d}} = 45^\circ$. The incident light is
    left-circularly polarized. In panel (b), the right $y$-axis
    shows the TPA cross section $\delta$.}
    \label{fig:SHG_counts}
\end{figure*}

The SHG photon counts for (R)-CHBrClF and BODIPY are presented in Fig.~\ref{fig:SHG_counts}.

\section{Details of the quantum chemistry calculations}
\subsection{Calculations of structures, optical properties, and transition dipole moments}

In this study, we focus on an investigation of the SHG-CD of three known molecules, namely, the smallest non-isotopic chiral molecule CHBrClF, the strongly chiral 1,1\'-Bi-2-naphthol ((R)-BINOL), and the achiral boron–dipyrromethene (BODIPY) molecule. For a solution of randomly oriented molecules, such as those in vacuum or in solvents, the SHG-CD signal based on a $\beta_{eee}$ tensor will yield zero due to the rotational averaging. In comparison to oriented molecules on the surface, the SHG-CD signal for randomly oriented molecules will arise only due to the first hyperpolarizability that contains magnetic components in the tensor ($\beta_{eem}$, $\beta_{eme}$, $\beta_{mee}$, $\beta_{emm}$, $\beta_{mem}$, $\beta_{mme}$ $\beta_{mmm}$). To determine these tensors, we use a sum-over-state approach described in the following subsection.

On the molecular level, we used quantum chemistry and density functional theory (DFT) as implemented in a development version of the TURBOMOLE electronic structure program\cite{TURBOMOLE2025, TM_TODAY_TOMORROW, 10.1063/5.0351594} to find stable structures and calculate all optical (response) properties based on a time-dependent variant of the DFT (TD-DFT).

The first molecule is considered in a vacuum, while the latter two are placed in a chloroform solvent. The solvent presence was accounted for using COSMO~\cite{klamtCOSMONewApproach1993}. The achiral BODIPY molecule serves as proof of the non-existing total SHG-CD signal stemming also from the magnetic-containing hyperpolarizability for randomly-oriented dispersed molecules in solvents. 

All three molecules were geometrically optimized using gradient minimization schemes, and minima on the potential energy surface (PES) of the ground state were confirmed with vibrational analysis. The CHBrClF molecule serves as a benchmark for the calculation of the first hyperpolarizability tensors with magnetic components using a sum-over-states approach. For the CHBrClF molecule, we used a Coulomb-attenuated long-range corrected cam-B3LYP exchange-correlation (XC) functional\cite{YANAI200451} that is commonly used to calculate the nonlinear optical properties. The assigned atomic orbital basis set was of the double-$\zeta$-quality, namely, LANL2DZ for hydrogen atom\cite{dunning1977b}, LANL2DZdp\cite{dunning1977b,check2001a} with additional dispersion and polarization for carbon, bromine, chlorine, and fluorine atoms. Additionally, to reduce computational cost, bromine and chlorine atoms had a matching effective core potential assigned (LANL2DZdp-ecp)\cite{wadt1985a}. 

This approach brings the total number of SCF-basis functions and orbitals to 68, from which 15 are occupied with 30 electrons, and the remaining number is virtual (unoccupied). Thus, there is a total number of 795 possible excitations ($15\times(68-15)$). On a computing node with 4 TB of RAM, it is possible to calculate all excited states, as well as all electric and magnetic transition dipole moments between ground and excited state, as well as between all excited states needed for the sum-over-state approach to calculate the full first polarizability tensors that also include magnetic components. The total number of unique transition dipole moments calculated and used in our SOS approach is given in the table below.

\begin{table}[]
\centering
\begin{tabular}{|c|c|}
\hline
Transition type & Number of dipoles \\ \hhline{|=|=|}
electric, gr. \textrightarrow~ex. & 795 \\
magnetic, gr. \textrightarrow~ex. & 795 \\
electric, ex. \textrightarrow~ex. & 316410 \\
magnetic, ex. \textrightarrow~ex. & 316410 \\ \hline
Total: & 634410 \\ \hline
\end{tabular}
\end{table}
 
The calculation of all these transition dipole moments was performed using a simulation of the spin-orbit coupling matrix elements (socme) that also prints out all the transition dipoles, both for electric and magnetic fields. To speed up the calculation, we used an uncoupled 1$e$-approximate Hamiltonian (\$scfinstab socme 1e) for unrelaxed SOC properties in the calculation of the transition dipole moments. The comparison of the calculated transition dipole moments of the full spin-orbit setup (\$scfinstab socme full) that includes also 2$e$ Breit-Pauli-Hamiltonian for relaxed SOC properties showed negligible differences. The transition dipole moments between ground and excited states have been used to calculate electric-electric, electric-magnetic, and magnetic-magnetic dynamic polarizability tensors used to construct T-matrices. Additionally, transition dipole moments between excited states have been utilized in a SOS procedure to calculate first hyperpolarizability tensors that include magnetic components as well as damped two-photon absorption cross-sections for the circularly polarized incident photons.

The BINOL molecule calculations used the same cam-B3LYP XC functional and LANL2DZdp AO basis set\cite{dunning1977b,check2001a} for carbon and oxygen atoms and LANL2DZ basis set\cite{dunning1977b} for hydrogen atoms. In contrast, the BODIPY molecule used the same XC functional in combination with the Karlsruhe second definition split-valence plus polarization basis set (def2-SVP)\cite{weigendBalancedBasisSets2005, eichkornAuxiliaryBasisSets1995, weigendAccurateCoulombfittingBasis2006} for all atoms. In the case of SOS calculations for BINOL and BODIPY molecules, we performed the sums on the 840 excited states in total. 

Furthermore, all calculations used additionally resolution-of-identity (RI)\cite{ri} algorithm in combination with multipole-accelerated resolution-of-identity (\$marij) approach\cite{sierkaFastEvaluationCoulomb2003}, as well as semi-numerical exchange calculation for the ground (\$senex) and excited states (\$esenex)\cite{Holzer2020senex} to speed up calculations significantly without introducing significant numerical errors to the results. Finally, gauge-independent atomic orbitals (\$mgiao) were employed to reduce the gauge dependence during calculation of the magnetic transition dipole moments.

All the data produced with the TURBOMOLE program is deposited in the NOMAD database under the following DOI: \url{https://doi.org/10.17172/nomad.qk0a-qsaf}

\subsection{Damped sum-over-state approach for the first hyperpolarizabilities}

The sum-over-state approach to calculate electric-electric-electric tensor of the first hyperpolarizability ($\beta_{eee}^{ijk}$), where $i, j, k = x, y, z$ for a sum-frequency generation (SHG) is\cite{10.1021/jp035362i}: 
\begin{dmath}\label{eq:SOS_eee}
\beta_{eee}^{ijk}\left(-\omega_{sum};\omega_{a},\omega_{b}\right) = 
\frac{-\pi}{8\hbar^2}\sum_{n,m} \left\{ 
\mu_{0m}^{i} \mu_{mn}^{k} \mu_{n0}^{j}\left[ \frac{1}{\left(\omega_{m}+\omega_{sum}+i\Gamma_{m}\right)\left(\omega_{n}+\omega_{a}+i\Gamma_{n}\right)}+ 
\frac{1}{\left(\omega_{m}-\omega_{sum}-i\Gamma_{m}\right)\left(\omega_{n}-\omega_{a}-i\Gamma_{n} \right)} \right] \\
+\mu_{0m}^{j} \mu_{mn}^{k} \mu_{n0}^{i}\left[ \frac{1}{\left(\omega_{m}-\omega_{a}-i\Gamma_{m}\right)\left(\omega_{n}-\omega_{sum}-i\Gamma_{n}\right)}+\frac{1} {\left(\omega_{m}+\omega_{a}+i\Gamma_{m}\right)\left(\omega_{n}+\omega_{sum}+i\Gamma_{n}\right)} \right] \\
+\mu_{0m}^{i} \mu_{mn}^{j} \mu_{n0}^{k}\left[ \frac{1}{\left(\omega_{m}+\omega_{sum}+i\Gamma_{m}\right)\left(\omega_{n}+\omega_{b}+i\Gamma_{n}\right)}+
\frac{1}{\left(\omega_{m}-\omega_{sum}-i\Gamma_{m}\right)\left(\omega_{n}-\omega_{b}-i\Gamma_{n}\right)} \right] \\
+\mu_{0m}^{k} \mu_{mn}^{j} \mu_{n0}^{i}\left[ \frac{1}{\left(\omega_{m}-\omega_{b}-i\Gamma_{m}\right)\left(\omega_{n}-\omega_{sum}-i\Gamma_{n}\right)}+ \frac{1}{\left(\omega_{m}+\omega_{b}+i\Gamma_{m}\right)\left(\omega_{n}+\omega_{sum}+i\Gamma_{n}\right)} \right] \\
+\mu_{0m}^{k} \mu_{mn}^{i} \mu_{n0}^{j}\left[ \frac{1}{\left(\omega_{m}-\omega_{b}-i\Gamma_{m}\right)\left(\omega_{n}+\omega_{a}+i\Gamma_{n}\right)}+
\frac{1}{\left(\omega_{m}+\omega_{b}+i\Gamma_{m}\right)\left(\omega_{n}-\omega_{a}-i\Gamma_{n}\right)} \right] \\
+\mu_{0m}^{j} \mu_{mn}^{i} \mu_{n0}^{k}\left[ \frac{1}{\left(\omega_{m}-\omega_{a}-i\Gamma_{m}\right)\left(\omega_{n}+\omega_{b}+i\Gamma_{n}\right)}+
\frac{1}{\left(\omega_{m}+\omega_{a}+i\Gamma_{m}\right)\left(\omega_{n}-\omega_{b}-i\Gamma_{n}\right)} \right] \right\}\,,
\end{dmath}

where sum goes over all excited states $n$ and $m$, $\omega_{sum}$ = $\omega_a$+$\omega_b$ in atomic units, $\Gamma_m = \Gamma_n = 0.1 eV = 0.0036749309~Hartree$ when converted to atomic units and $\hbar$ = 1 in atomic units. For the second harmonic generation (SHG), we have $\omega_a$=$\omega_b$=$\omega$, and the process can be described with the first hyperpolarizability $\beta_{eee}^{ijk} \left(-2\omega; \omega,\omega \right)$. 

We apply the same SOS equation to calculate all first hyperpolarizability tensors that contain magnetic components ($\beta_{eem}$, $\beta_{eme}$, $\beta_{mee}$, $\beta_{emm}$, $\beta_{mem}$, $\beta_{mme}$, $\beta_{mmm}$) by exchanging the electric transition dipole moment with matching magnetic transition dipole moment for the correct position of the moments in the dipole product triplets in equation~(\ref{eq:SOS_eee}). 

\begin{figure*}[htbp]
    \centering
\includegraphics[width=1.0\linewidth]{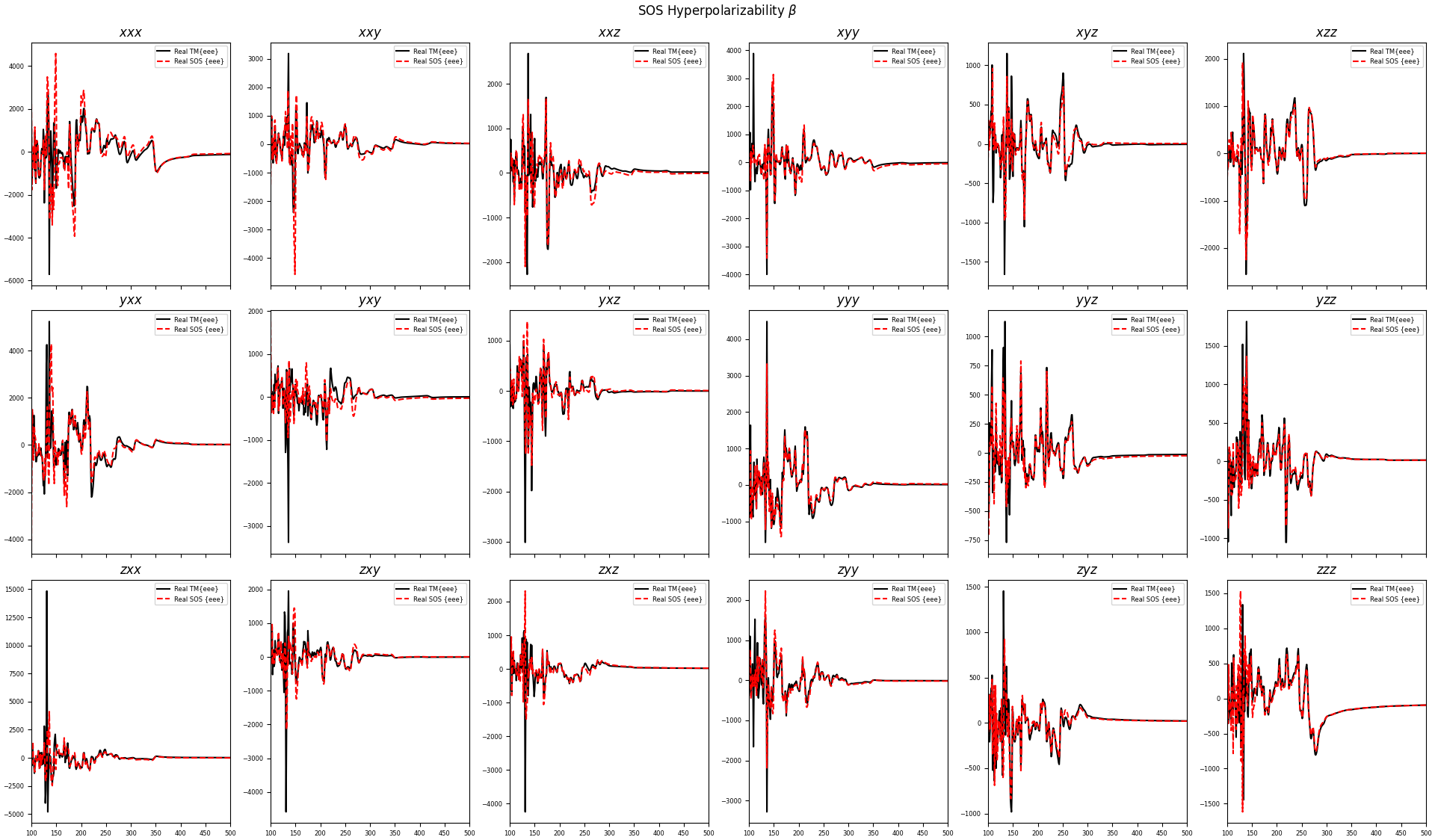}
   \caption{A comparison of calculated first hyperpolarizability tensors $Re(\beta_{eee})$ using quadratic response function and SOS approach using all transition dipole moments between ground and excited states, as well as between all excited states for the R-CHBrClF molecule.}
    \label{fig:TM_SOS_beta_eee_real}
\end{figure*}

\begin{figure*}[htbp]
    \centering
\includegraphics[width=1.0\linewidth]{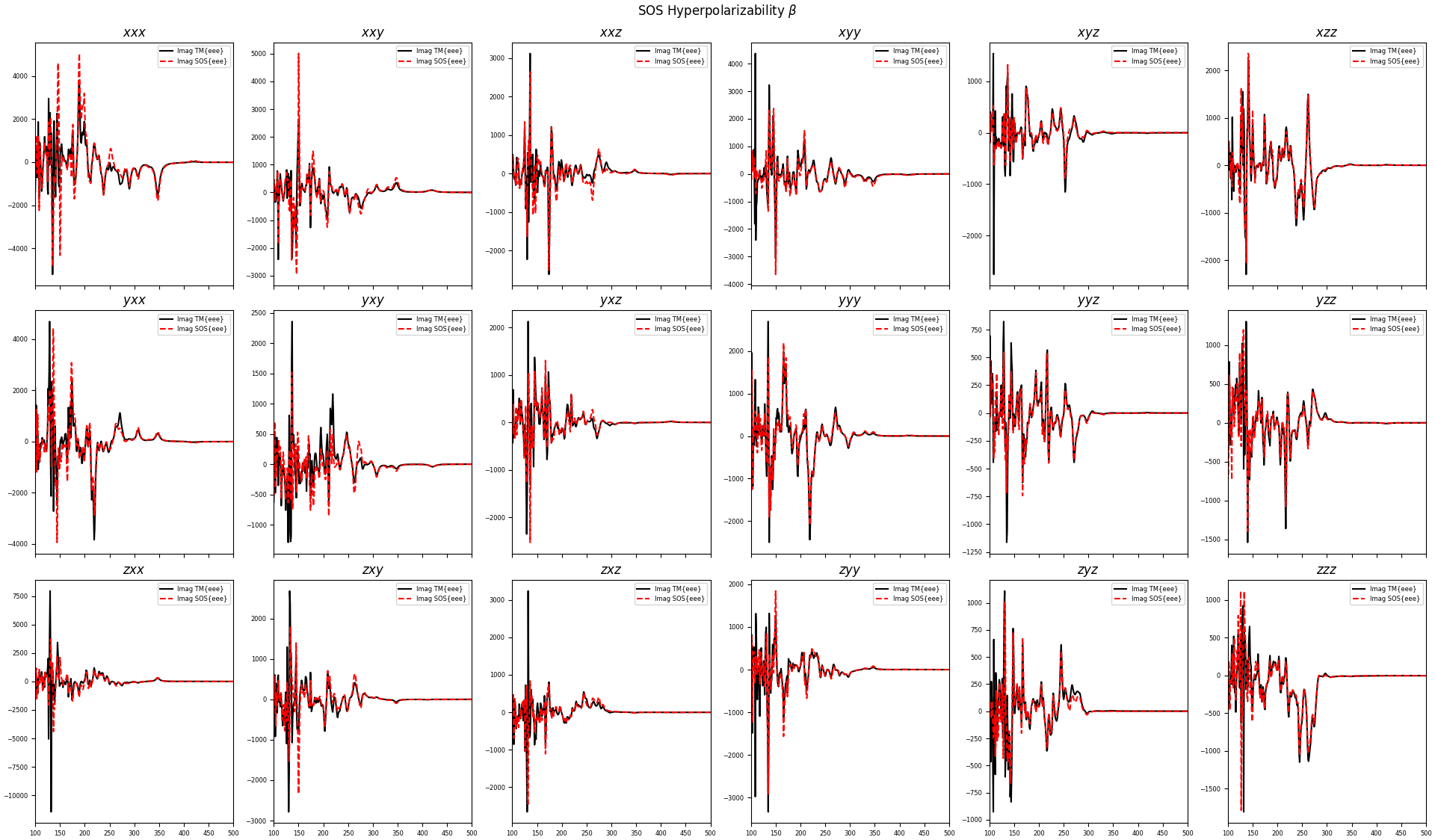}
   \caption{A comparison of calculated first hyperpolarizability tensors $Im(\beta_{eee})$ using quadratic response function and SOS approach using all transition dipole moments between ground and excited states, as well as between all excited states for the R-CHBrClF molecule.}
    \label{fig:TM_SOS_beta_eee_imag}
\end{figure*}

Finally, to demonstrate the validity of our implementation of the sum-over-state approach, we compare the obtained complex tensor values calculated with quadratic response theory and the SOS approach. As presented in Figs.~\ref{fig:TM_SOS_beta_eee_real} and~\ref{fig:TM_SOS_beta_eee_imag}, the agreement is generally good. However, at high energies (small wavelengths), there are some pronounced narrow resonances that are overestimated compared to the SOS approach. These differences can stem from the theoretical backgrounds of how the quadratic response and calculation of the transition dipole moments between high-energy excited states are implemented. Nevertheless, we are confident that our implementation of the SOS approach is correct and can be applied to calculate first hyperpolarizability tensors with magnetic components that are not possible to obtain with the quadratic response implementations at the moment. 

\begin{figure*}[htbp]
    \centering
\includegraphics[width=1.0\linewidth]{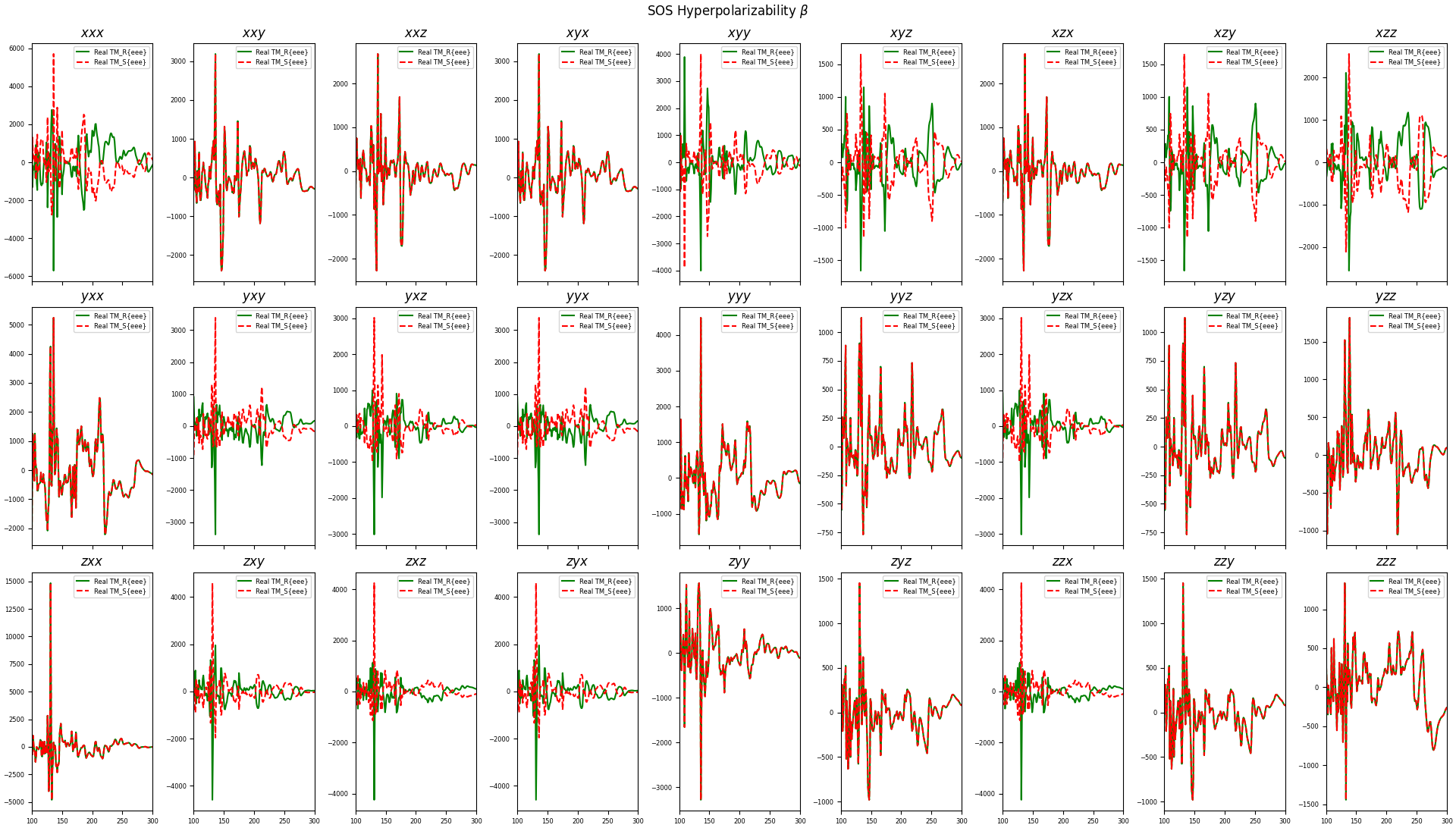}
   \caption{A comparison of calculated first hyperpolarizability tensors $Re(\beta_{eee})$ using response theory for the R-CHBrClF and R-CHBrClF molecules.}
    \label{fig:TM_SOS_beta_eee_real_R_S}
\end{figure*}

\begin{figure*}[htbp]
    \centering
\includegraphics[width=1.0\linewidth]{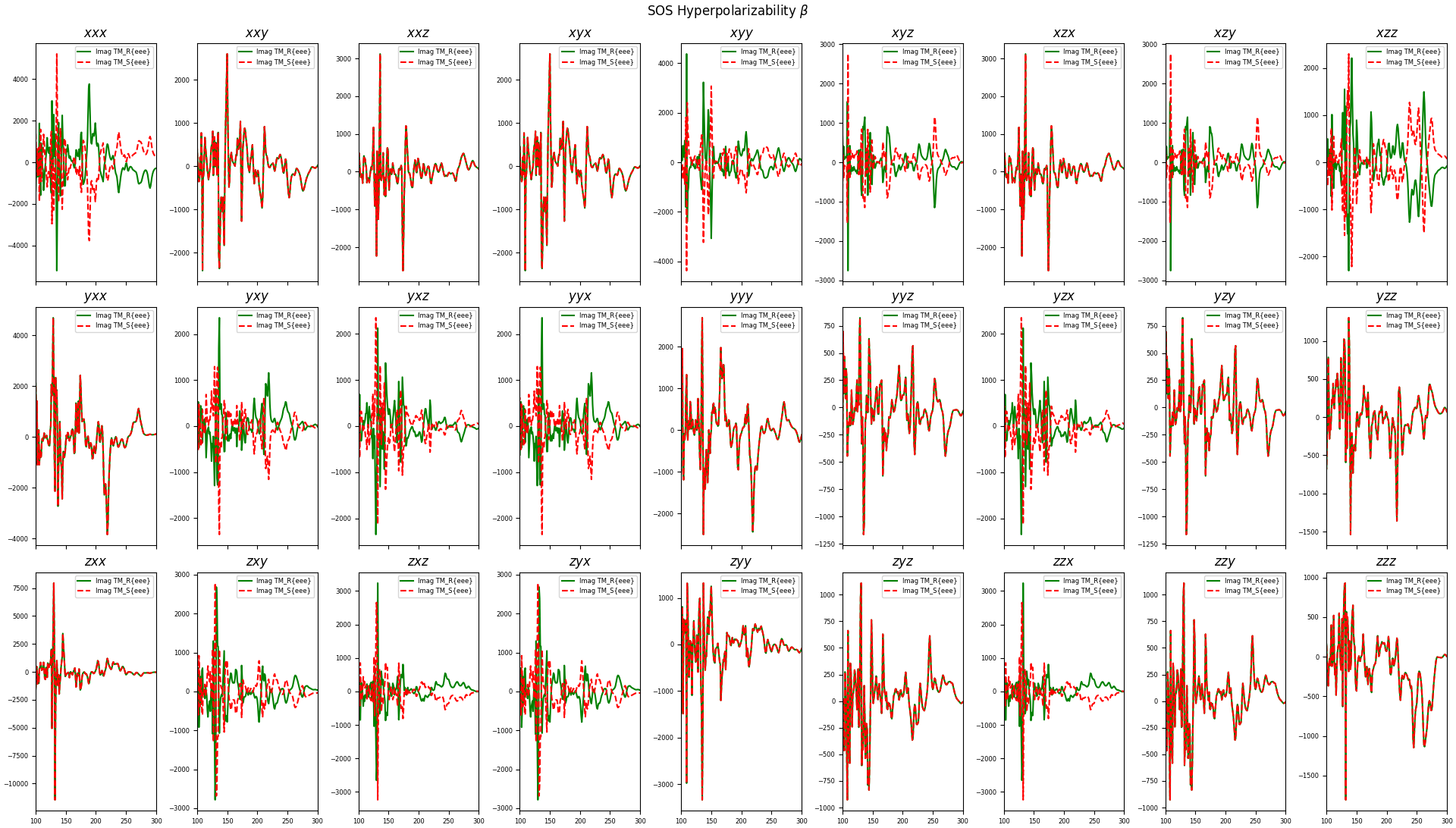}
   \caption{A comparison of calculated first hyperpolarizability tensors $Im(\beta_{eee})$ using response theory for the R-CHBrClF and R-CHBrClF molecules.}
    \label{fig:TM_SOS_beta_eee_imag_R_S}
\end{figure*}


\begin{figure*}[htbp]
    \centering
\includegraphics[width=1.0\linewidth]{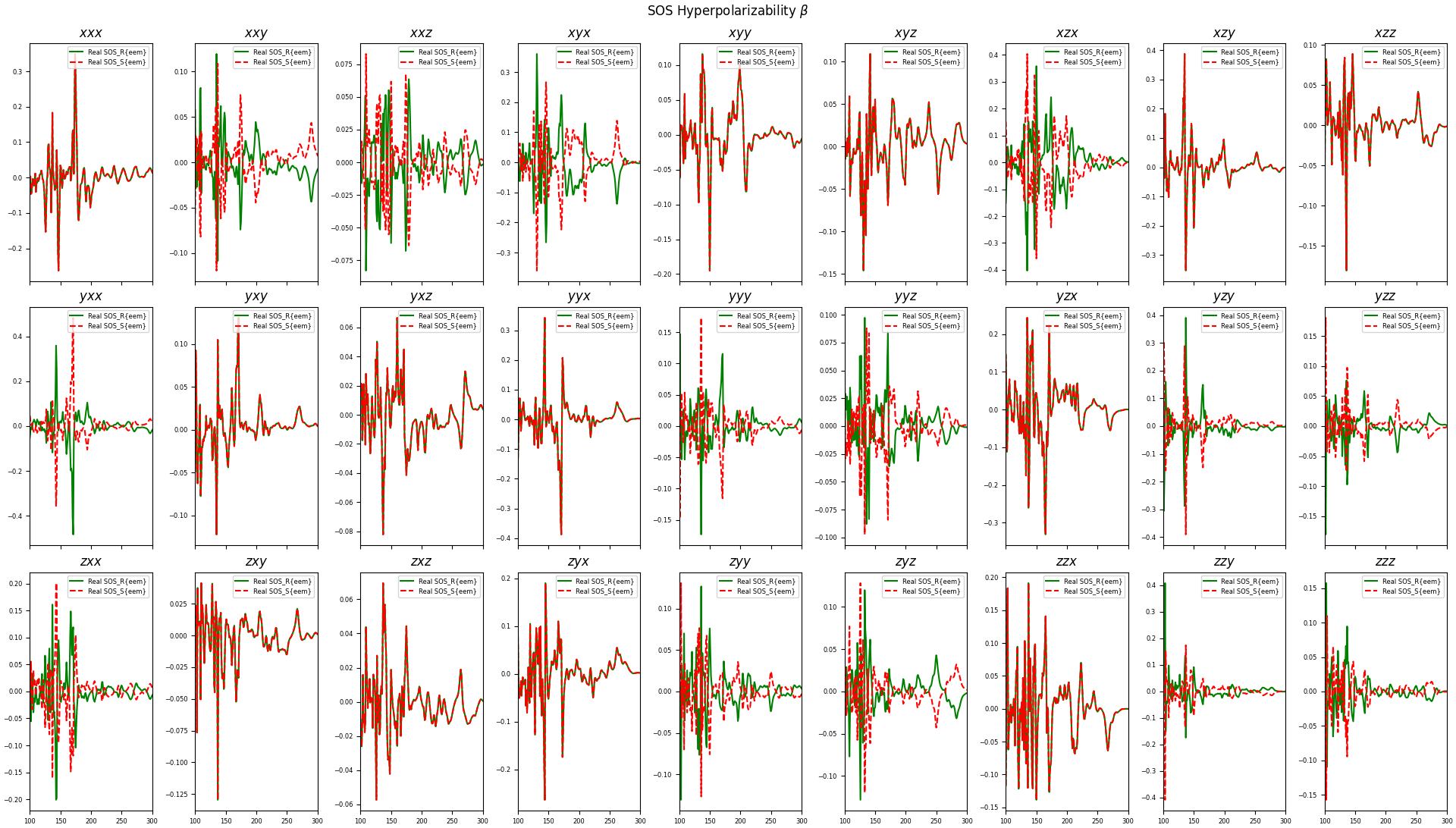}
   \caption{A comparison of calculated first hyperpolarizability tensors $Re(\beta_{eem})$ using SOS approach for the R-CHBrClF and R-CHBrClF molecules.}
    \label{fig:TM_SOS_beta_eem_real_R_S}
\end{figure*}

\begin{figure*}[htbp]
    \centering
\includegraphics[width=1.0\linewidth]{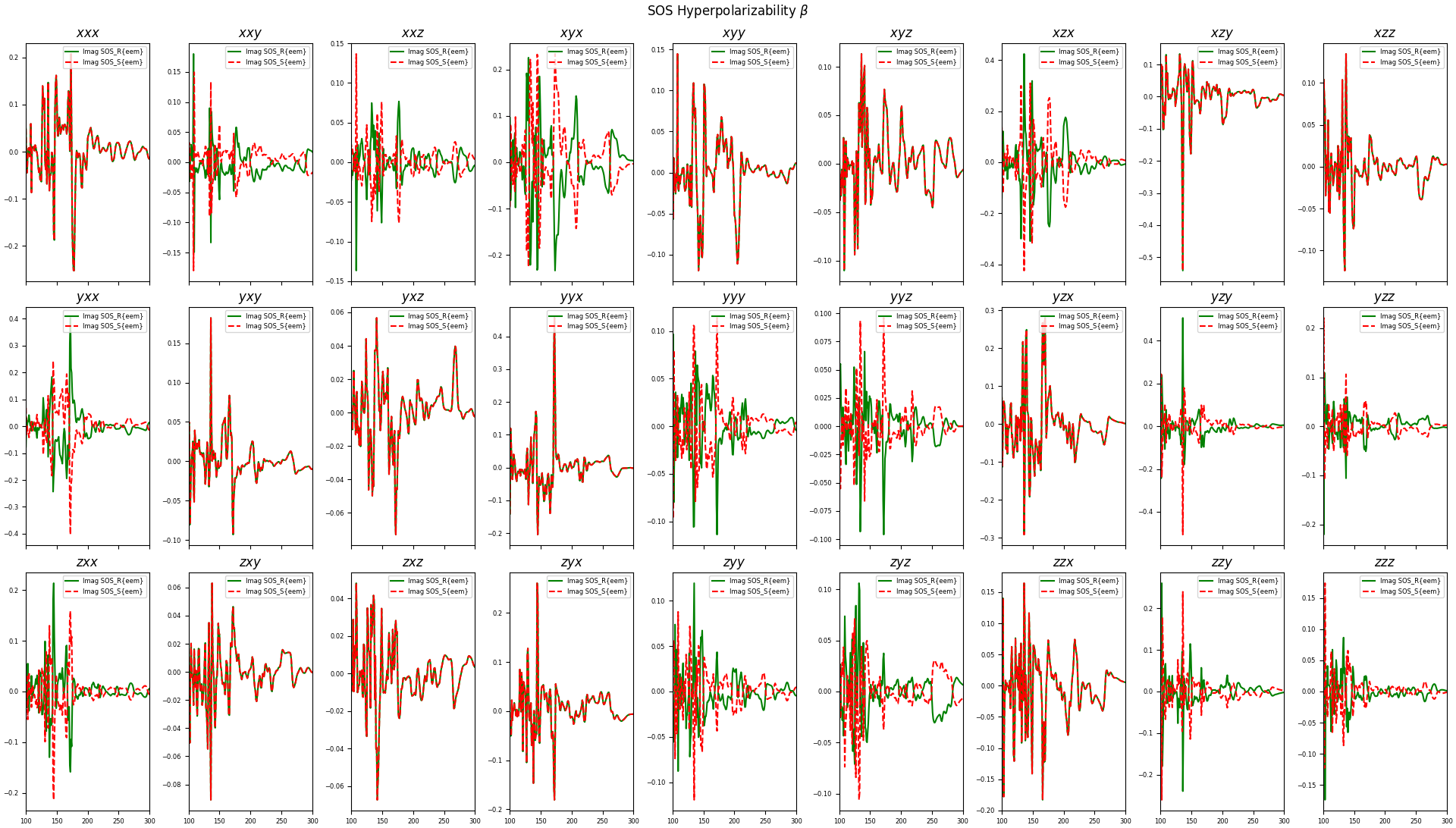}
   \caption{A comparison of calculated first hyperpolarizability tensors $Im(\beta_{eem})$ using SOS approach for the R-CHBrClF and R-CHBrClF molecules.}
    \label{fig:TM_SOS_beta_eem_imag_R_S}
\end{figure*}


\begin{figure*}[htbp]
    \centering
\includegraphics[width=1.0\linewidth]{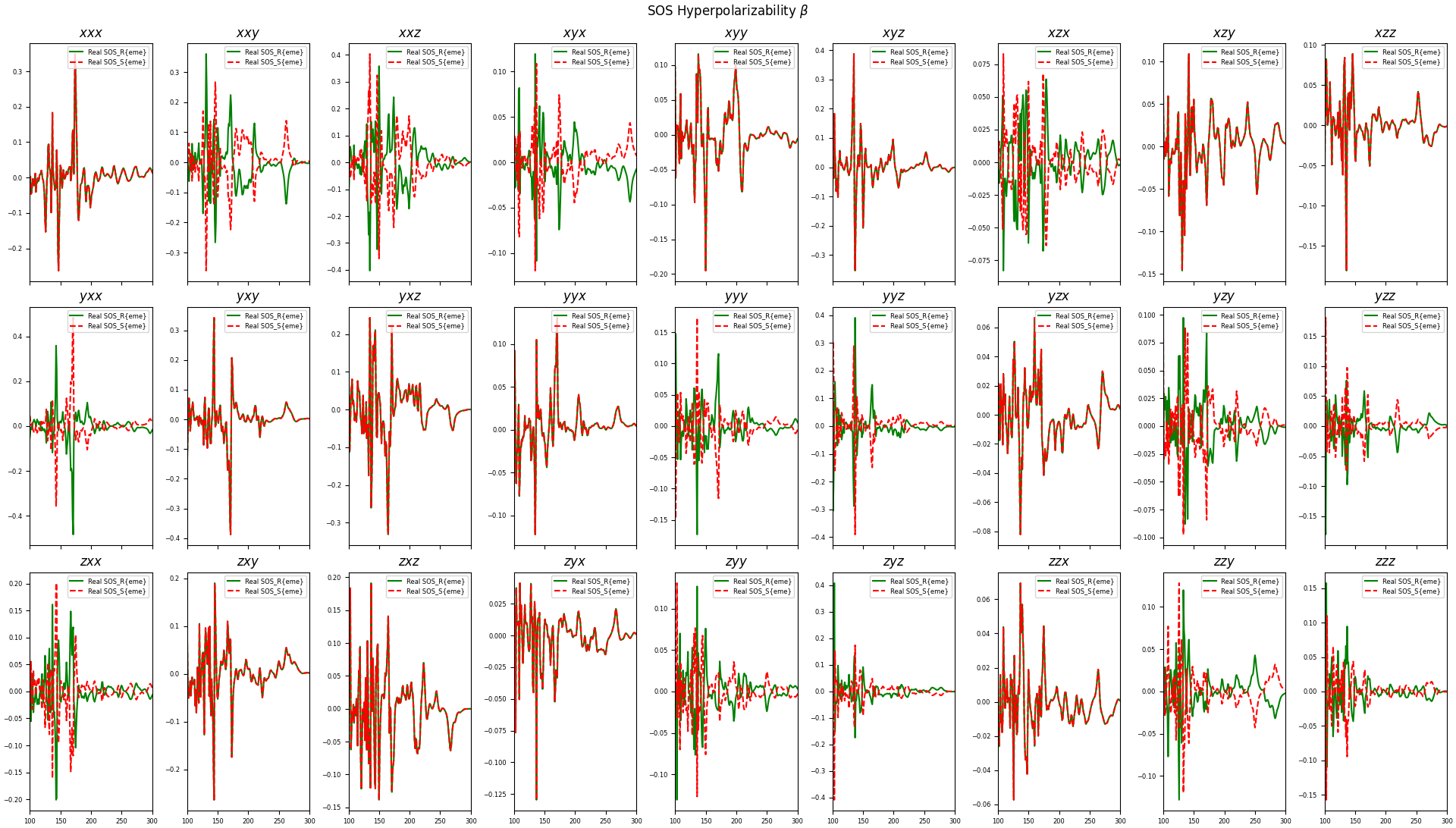}
   \caption{A comparison of calculated first hyperpolarizability tensors $Re(\beta_{eme})$ using SOS approach for the R-CHBrClF and R-CHBrClF molecules.}
    \label{fig:TM_SOS_beta_eme_real_R_S}
\end{figure*}

\begin{figure*}[htbp]
    \centering
\includegraphics[width=1.0\linewidth]{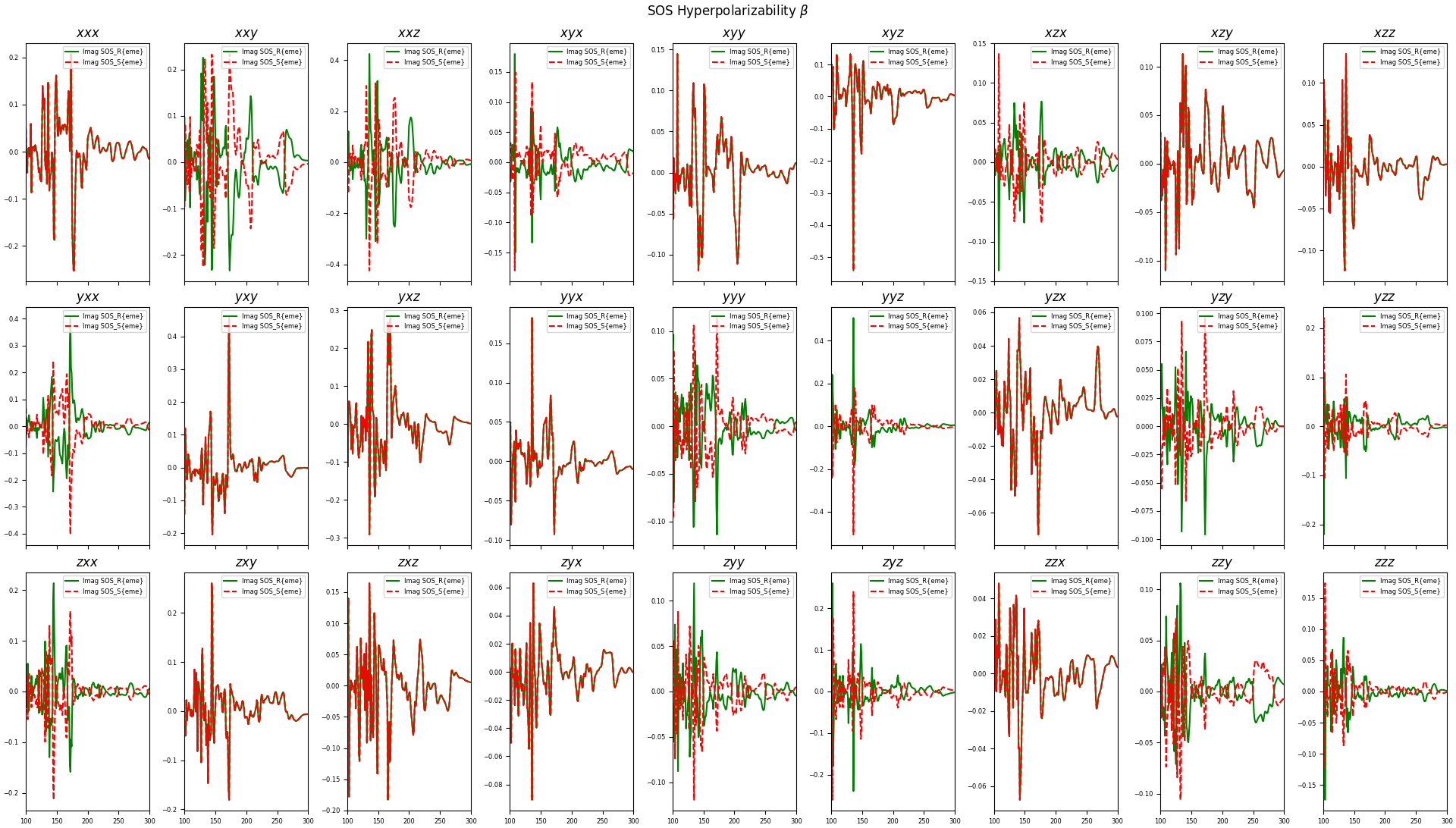}
   \caption{A comparison of calculated first hyperpolarizability tensors $Im(\beta_{eme})$ using SOS approach for the R-CHBrClF and R-CHBrClF molecules.}
    \label{fig:TM_SOS_beta_eme_imag_R_S}
\end{figure*}


\begin{figure*}[htbp]
    \centering
\includegraphics[width=1.0\linewidth]{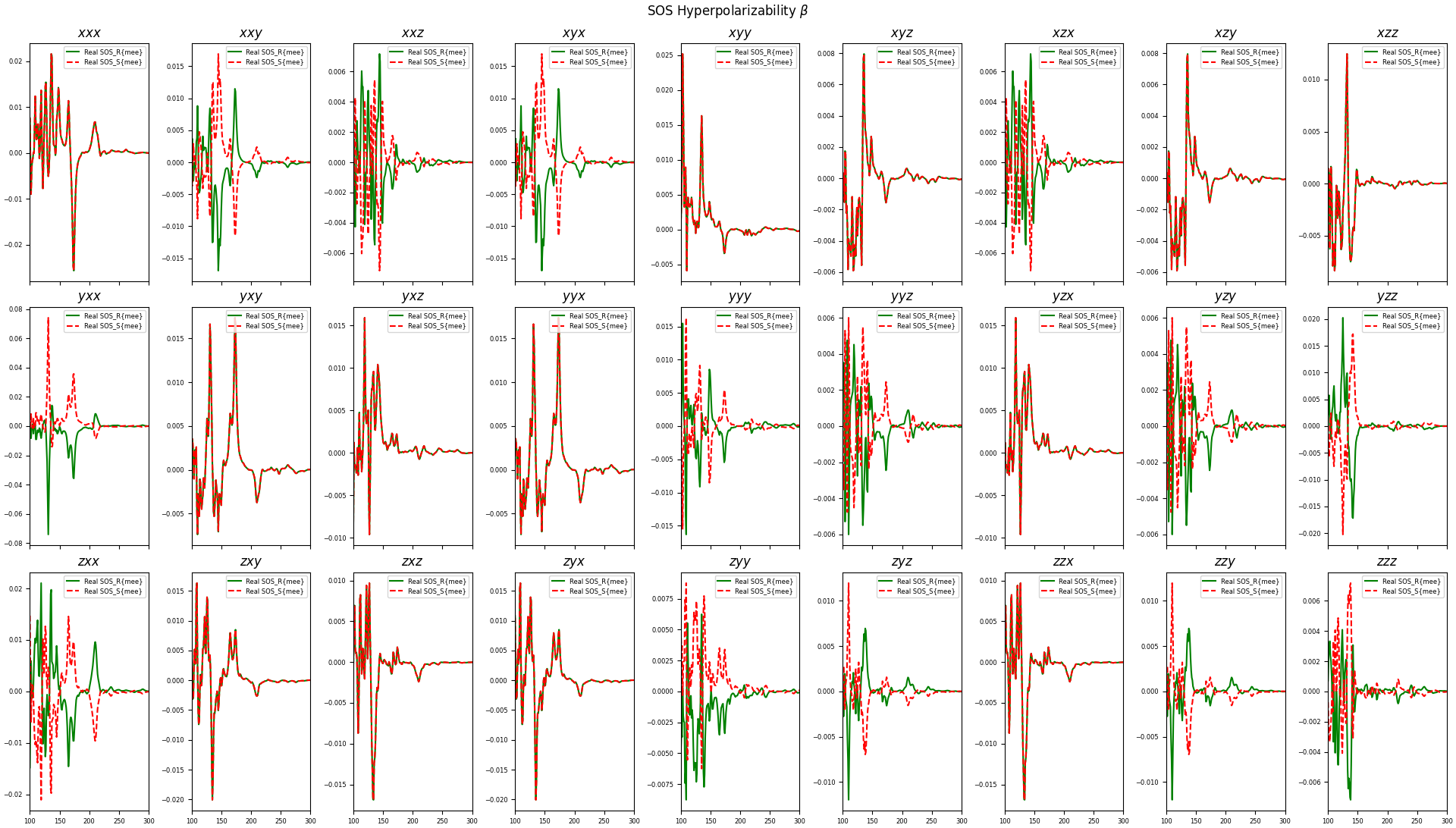}
   \caption{A comparison of calculated first hyperpolarizability tensors $Re(\beta_{mee})$ using SOS approach for the R-CHBrClF and R-CHBrClF molecules.}
    \label{fig:TM_SOS_beta_mee_real_R_S}
\end{figure*}

\begin{figure*}[htbp]
    \centering
\includegraphics[width=1.0\linewidth]{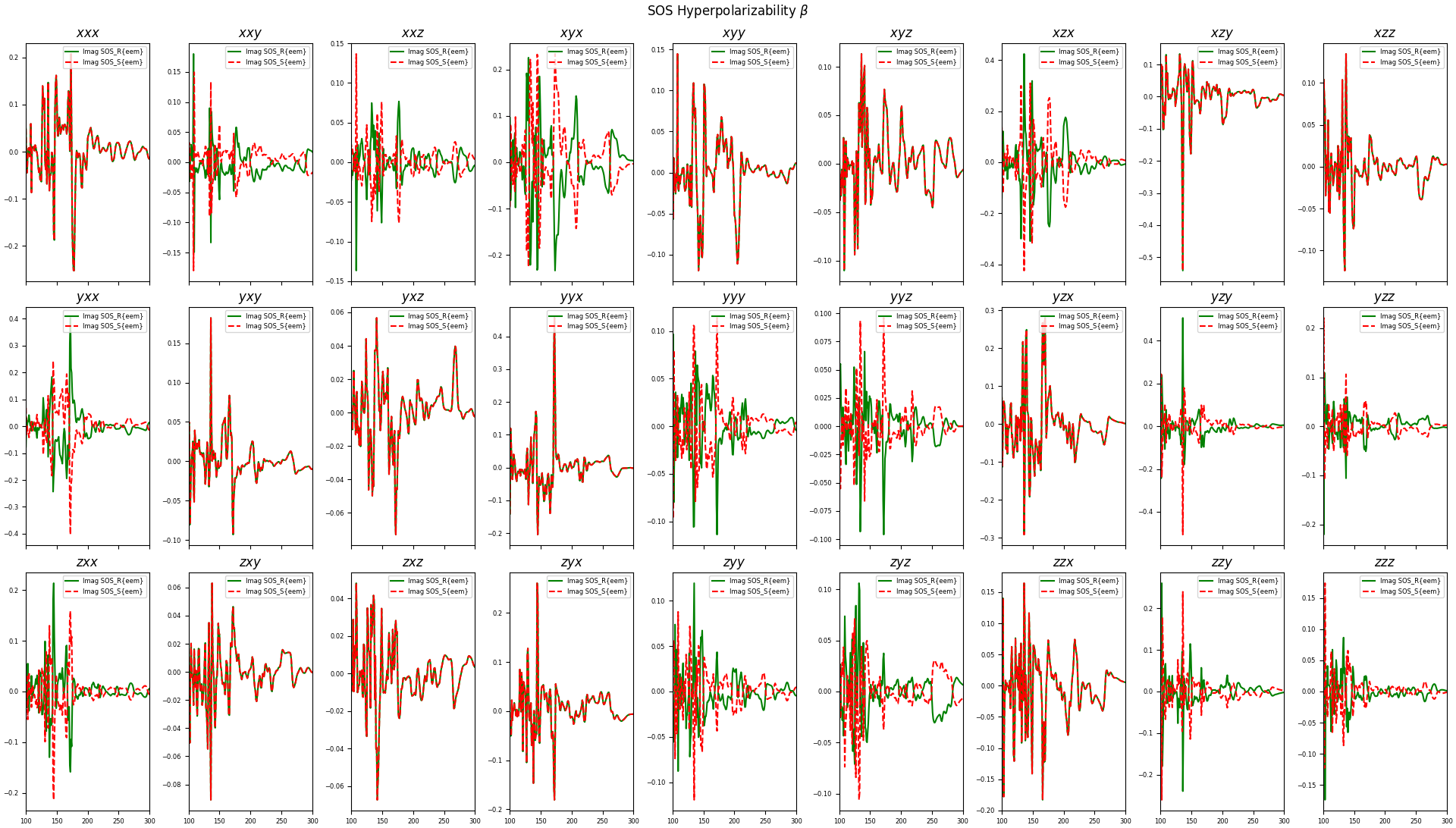}
   \caption{A comparison of calculated first hyperpolarizability tensors $Im(\beta_{mee})$ using SOS approach for the R-CHBrClF and R-CHBrClF molecules.}
    \label{fig:TM_SOS_beta_mee_imag_R_S}
\end{figure*}


\begin{figure*}[htbp]
    \centering
\includegraphics[width=1.0\linewidth]{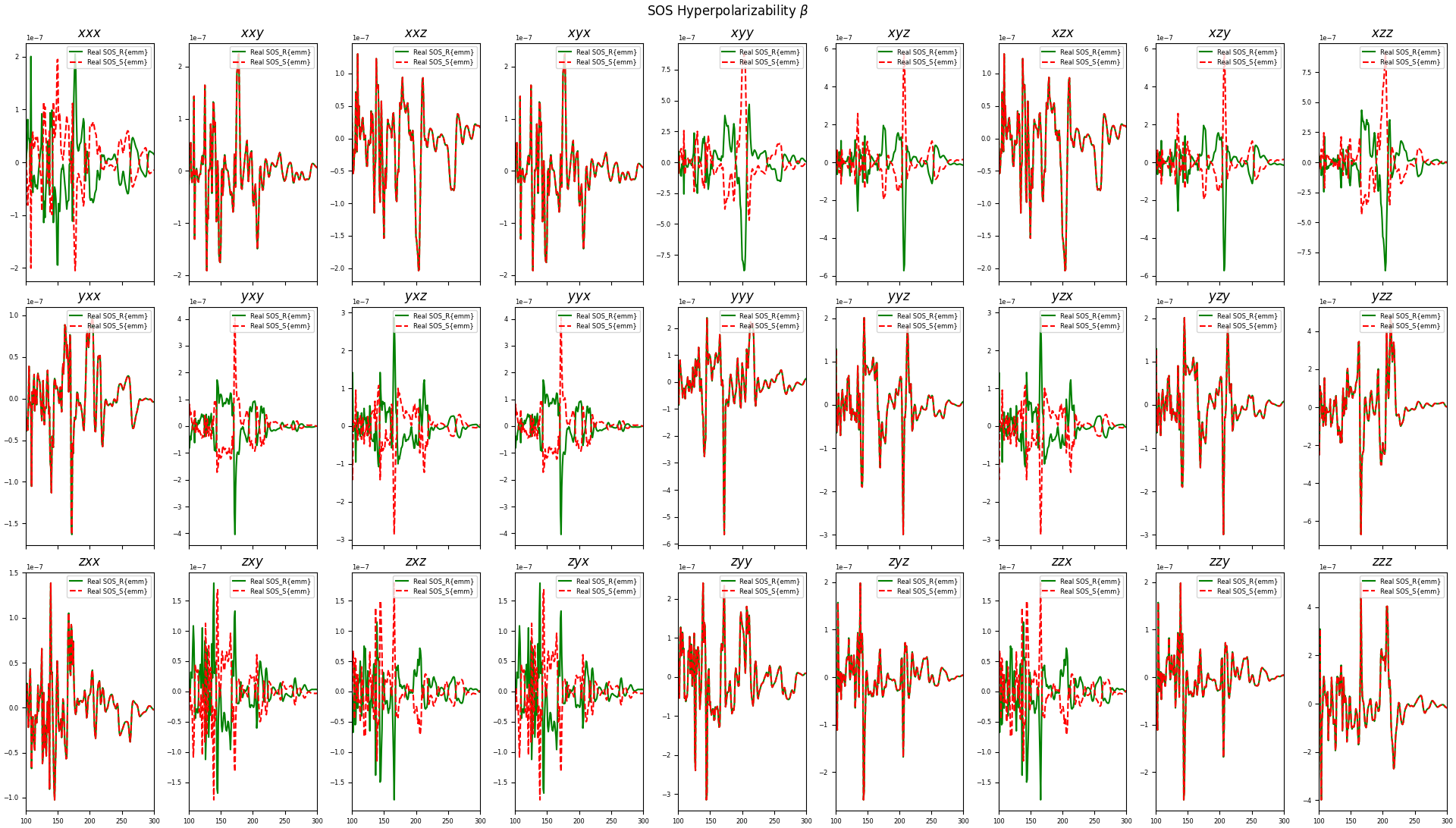}
   \caption{A comparison of calculated first hyperpolarizability tensors $Re(\beta_{emm})$ using SOS approach for the R-CHBrClF and R-CHBrClF molecules.}
    \label{fig:TM_SOS_beta_emm_real_R_S}
\end{figure*}

\begin{figure*}[htbp]
    \centering
\includegraphics[width=1.0\linewidth]{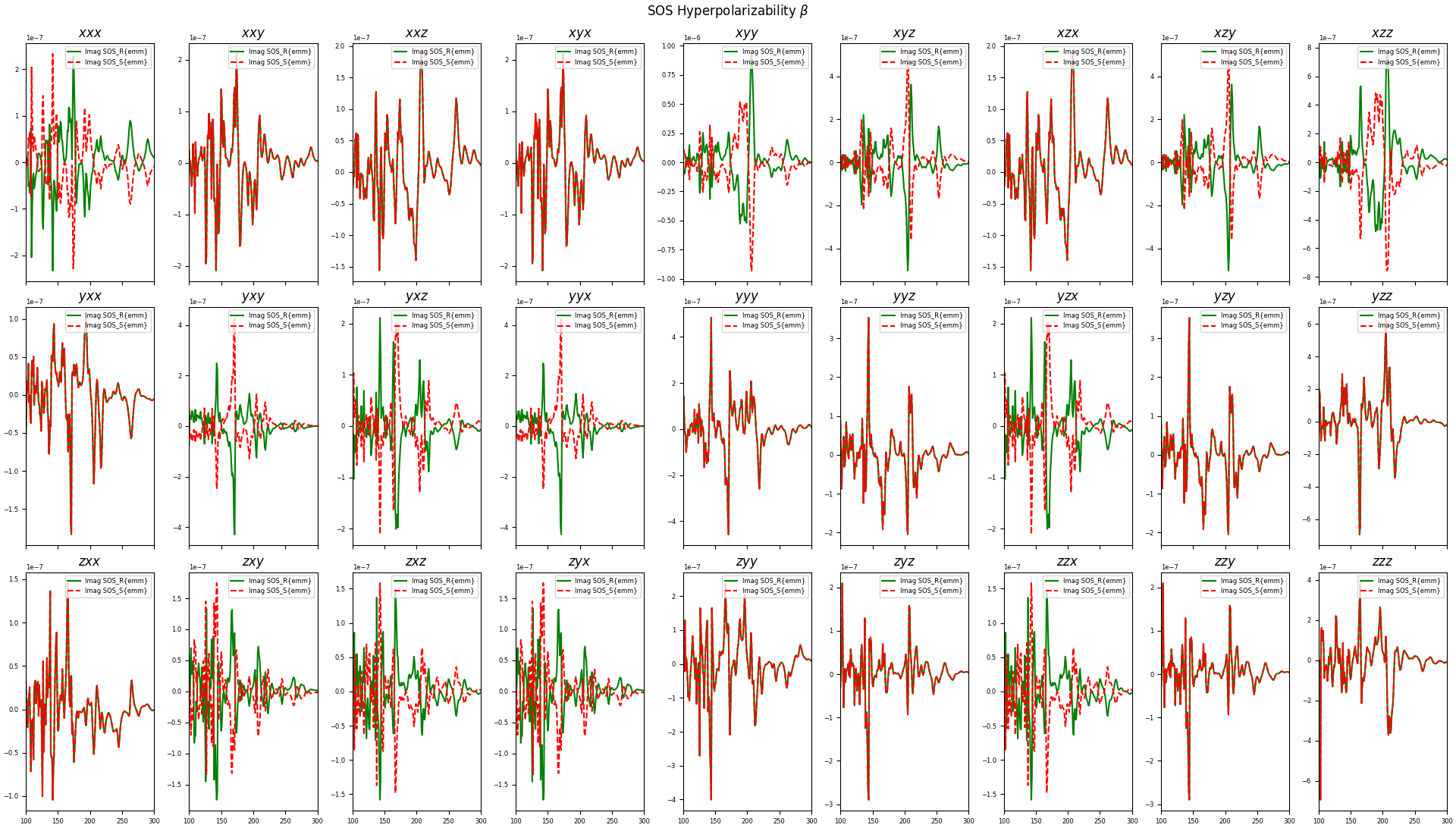}
   \caption{A comparison of calculated first hyperpolarizability tensors $Im(\beta_{emm})$ using SOS approach for the R-CHBrClF and R-CHBrClF molecules.}
    \label{fig:TM_SOS_beta_emm_imag_R_S}
\end{figure*}


\begin{figure*}[htbp]
    \centering
\includegraphics[width=1.0\linewidth]{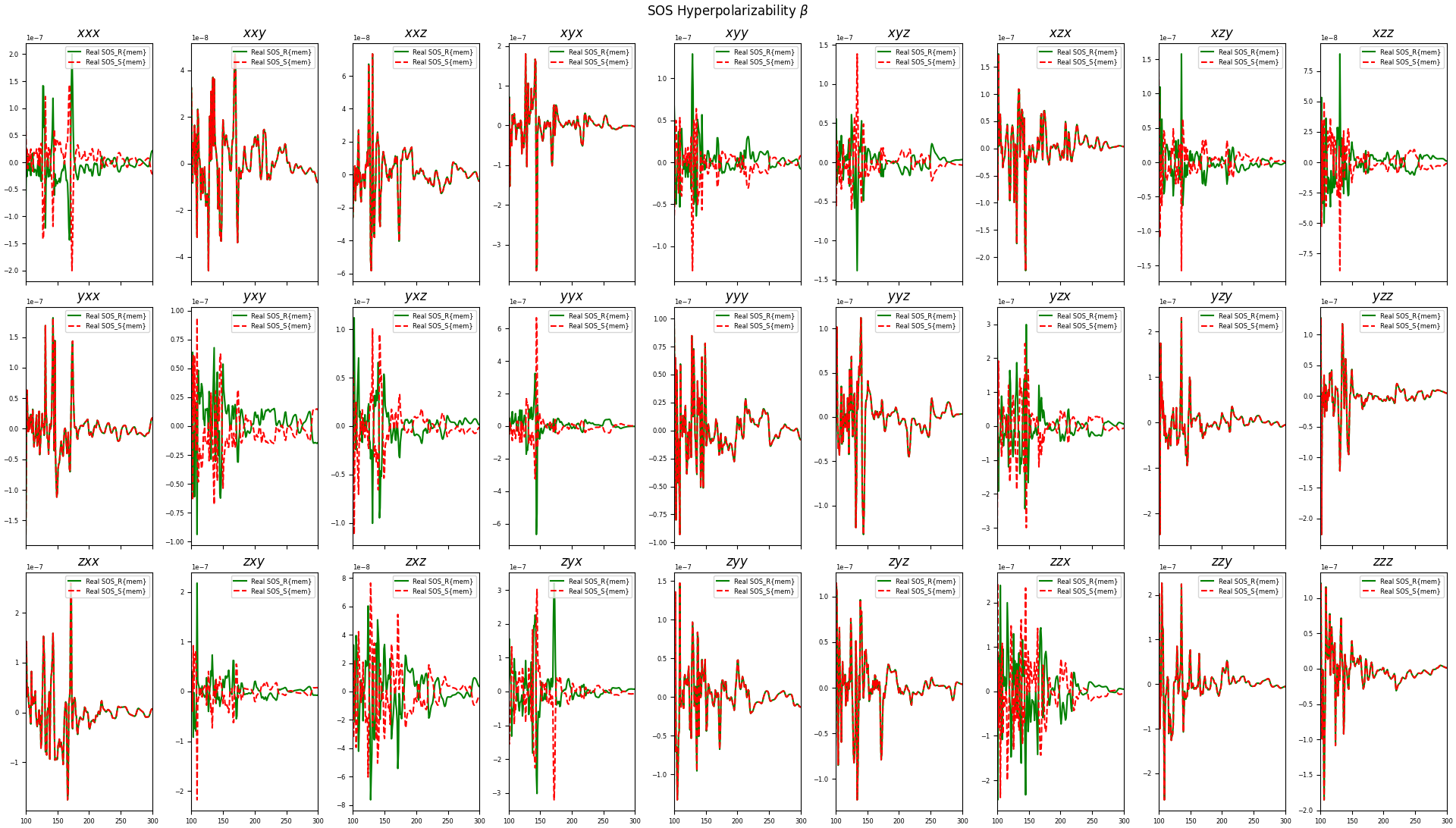}
   \caption{A comparison of calculated first hyperpolarizability tensors $Re(\beta_{mem})$ using SOS approach for the R-CHBrClF and R-CHBrClF molecules.}
    \label{fig:TM_SOS_beta_mem_real_R_S}
\end{figure*}

\begin{figure*}[htbp]
    \centering
\includegraphics[width=1.0\linewidth]{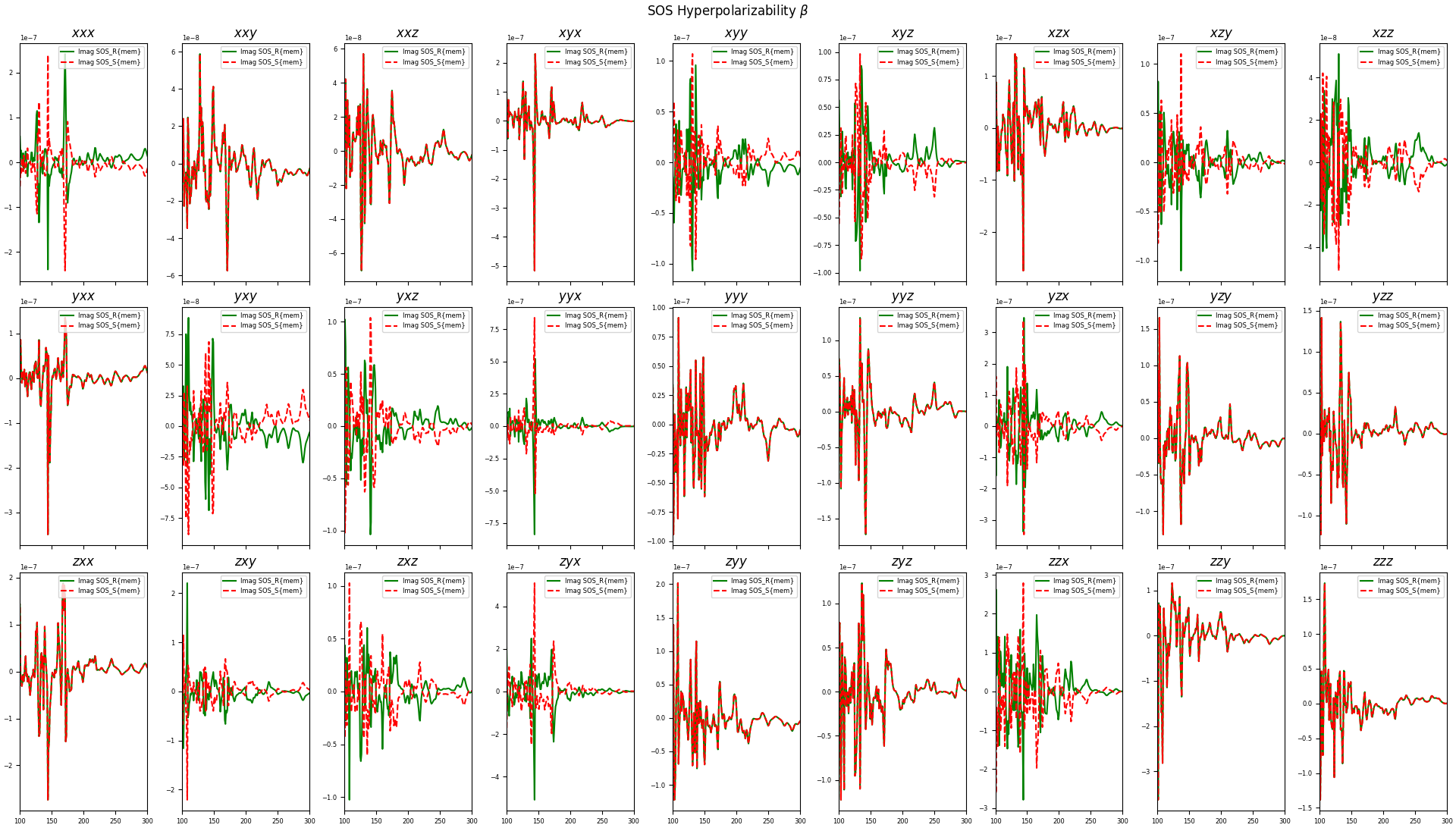}
   \caption{A comparison of calculated first hyperpolarizability tensors $Im(\beta_{mem})$ using SOS approach for the R-CHBrClF and R-CHBrClF molecules.}
    \label{fig:TM_SOS_beta_mem_imag_R_S}
\end{figure*}


\begin{figure*}[htbp]
    \centering
\includegraphics[width=1.0\linewidth]{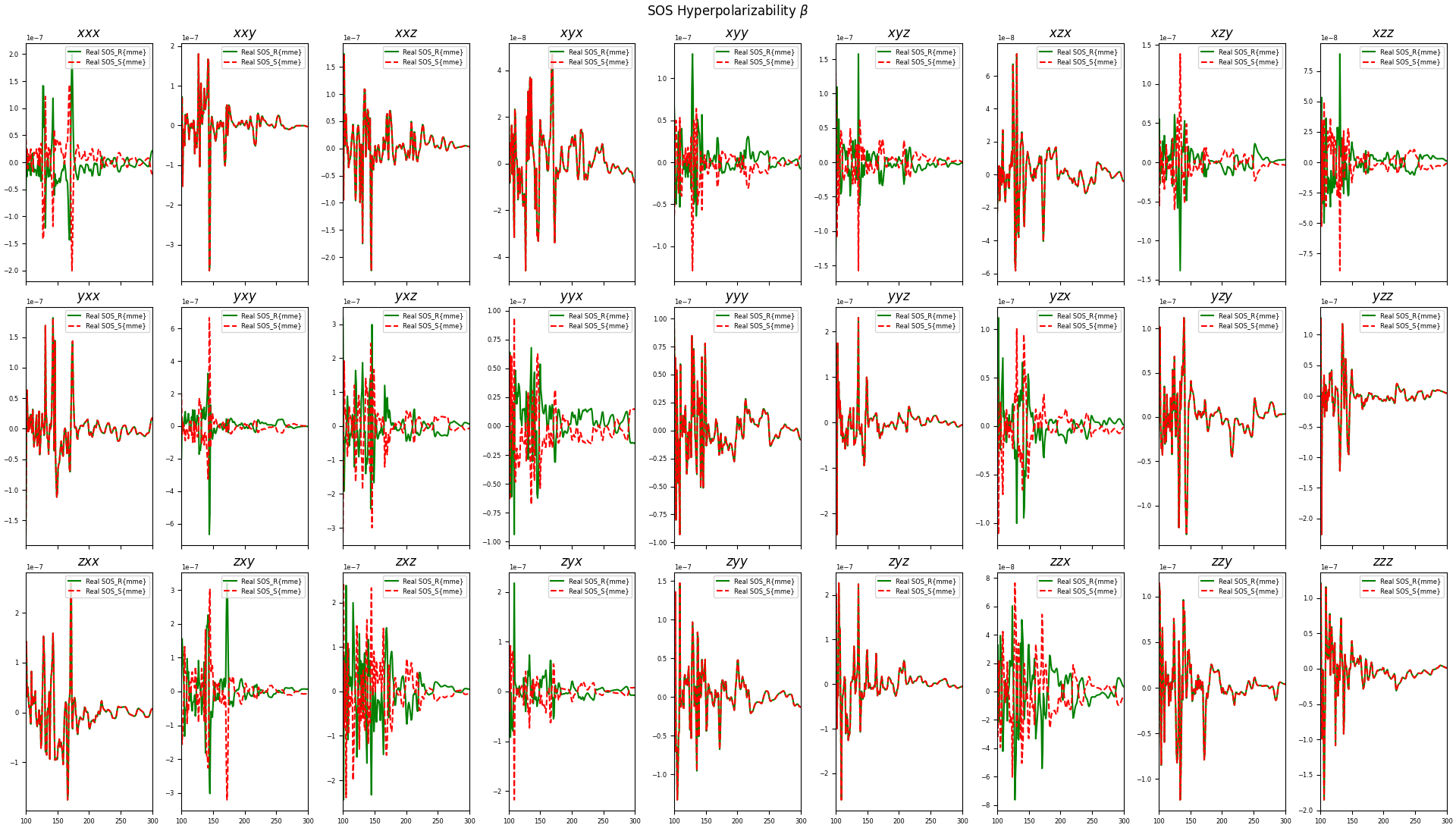}
   \caption{A comparison of calculated first hyperpolarizability tensors $Re(\beta_{mme})$ using SOS approach for the R-CHBrClF and R-CHBrClF molecules.}
    \label{fig:TM_SOS_beta_mme_real_R_S}
\end{figure*}

\begin{figure*}[htbp]
    \centering
\includegraphics[width=1.0\linewidth]{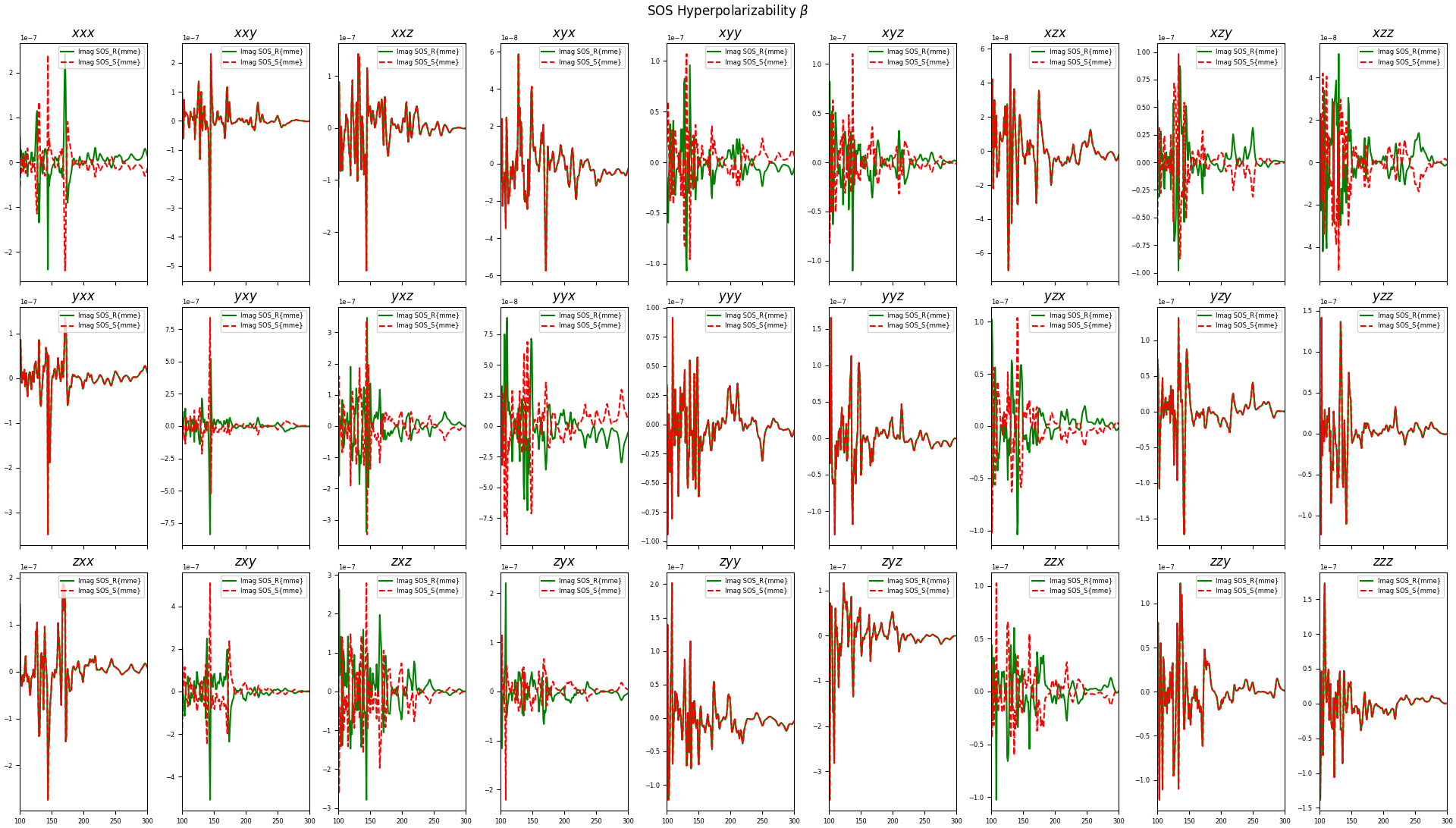}
   \caption{A comparison of calculated first hyperpolarizability tensors $Im(\beta_{mme})$ using SOS approach for the R-CHBrClF and R-CHBrClF molecules.}
    \label{fig:TM_SOS_beta_mme_imag_R_S}
\end{figure*}


\begin{figure*}[htbp]
    \centering
\includegraphics[width=1.0\linewidth]{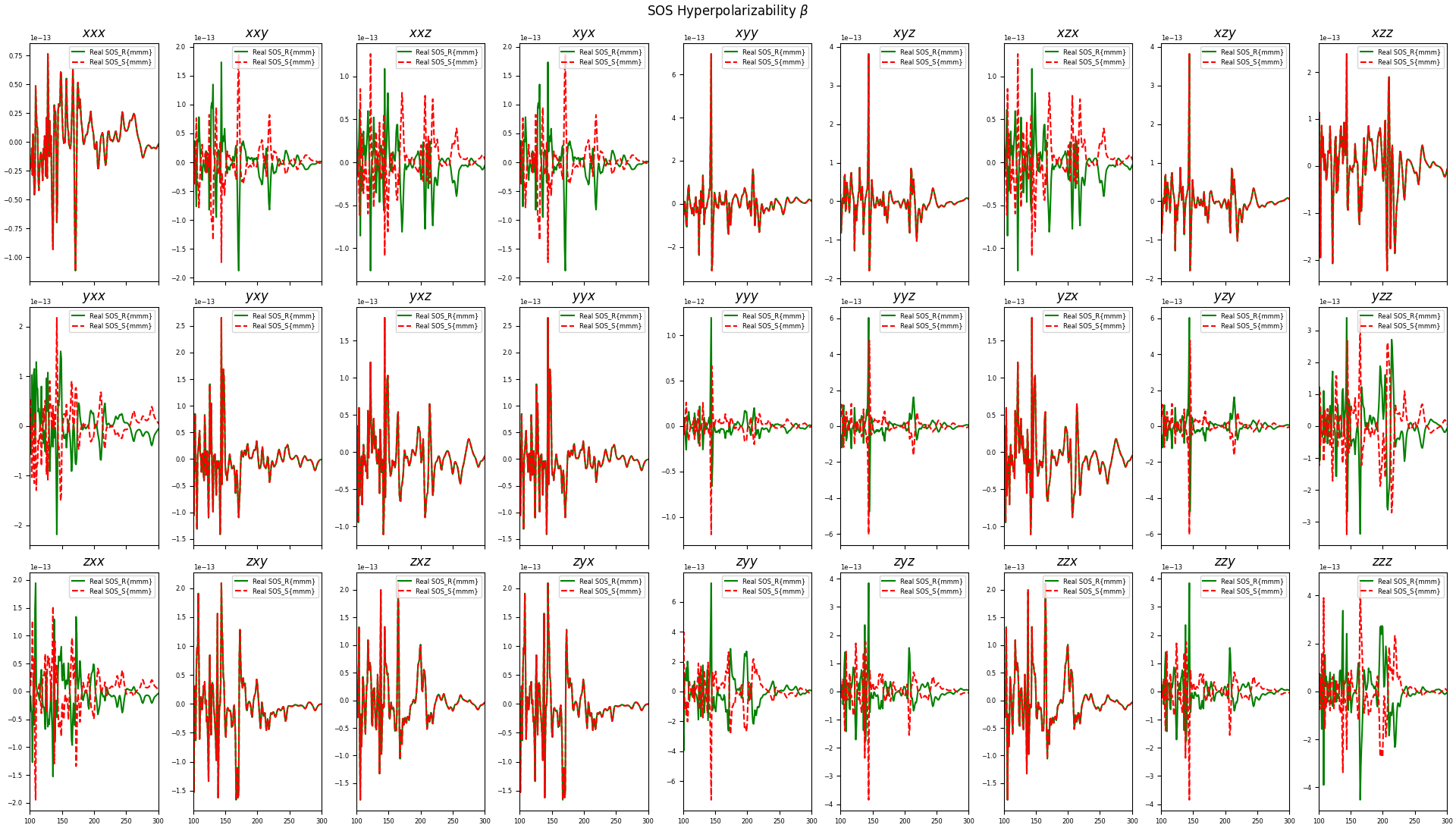}
   \caption{A comparison of calculated first hyperpolarizability tensors $Re(\beta_{mmm})$ using SOS approach for the R-CHBrClF and R-CHBrClF molecules.}
    \label{fig:TM_SOS_beta_mmm_real_R_S}
\end{figure*}

\begin{figure*}[htbp]
    \centering
\includegraphics[width=1.0\linewidth]{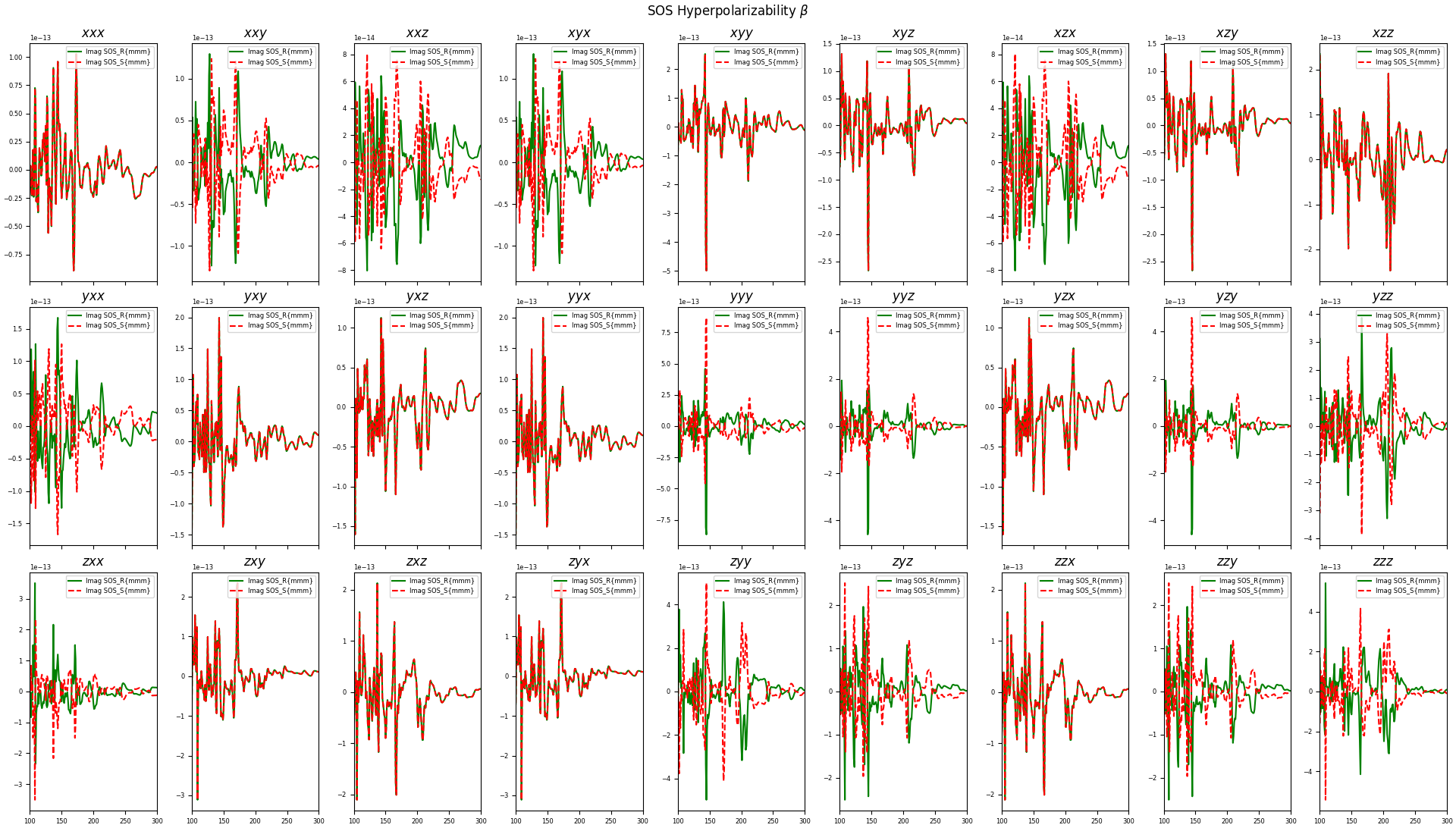}
   \caption{A comparison of calculated first hyperpolarizability tensors $Im(\beta_{mmm})$ using SOS approach for the R-CHBrClF and R-CHBrClF molecules.}
    \label{fig:TM_SOS_beta_mmm_imag_R_S}
\end{figure*}


\begin{figure*}[htbp]
    \centering
\includegraphics[width=1.0\linewidth]{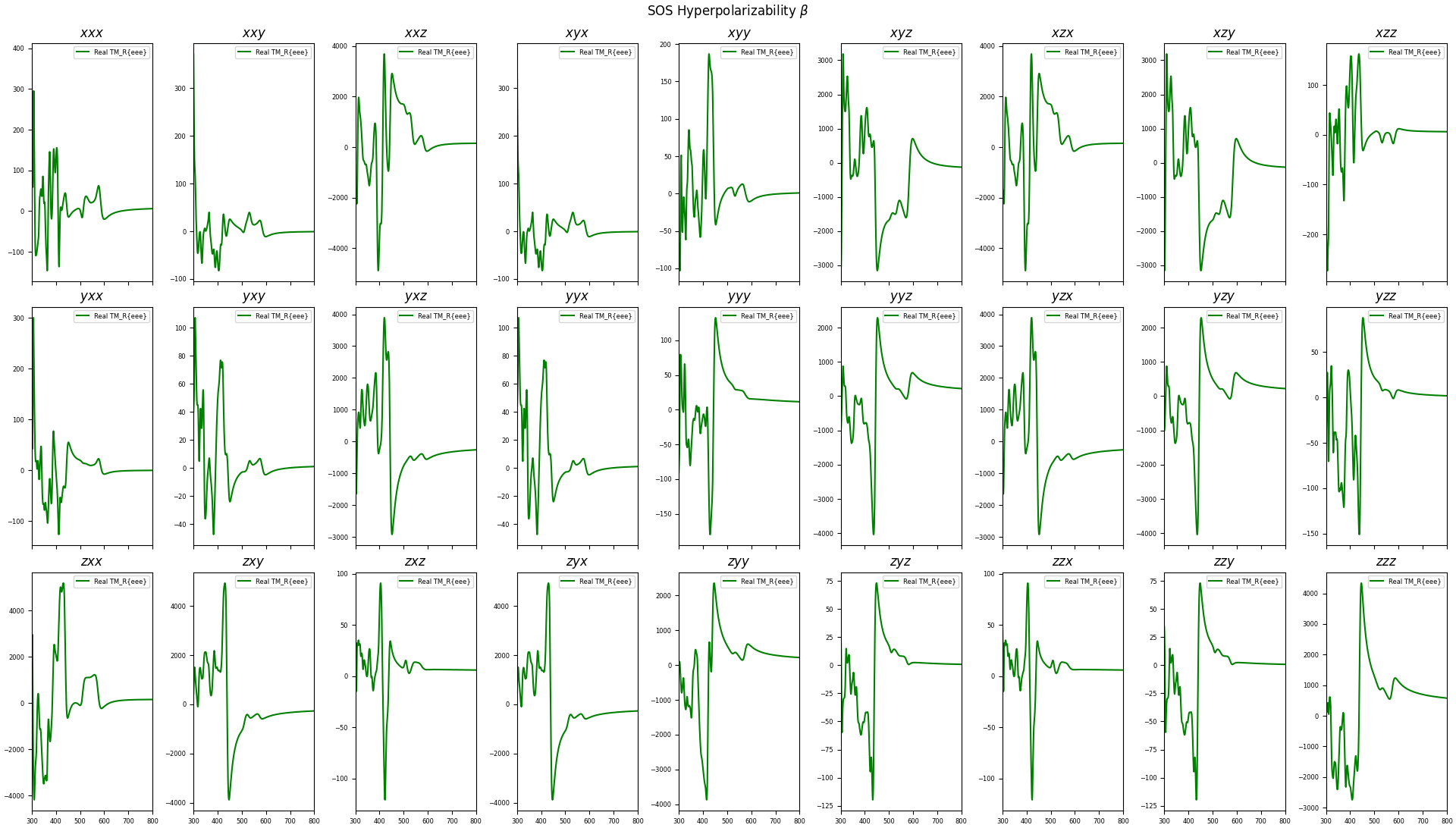}
   \caption{Calculated first hyperpolarizability tensors $Re(\beta_{eee})$ using response theory for the R-BINOL molecule.}
    \label{fig:BINOL_beta_eee_real_R}
\end{figure*}

\begin{figure*}[htbp]
    \centering
\includegraphics[width=1.0\linewidth]{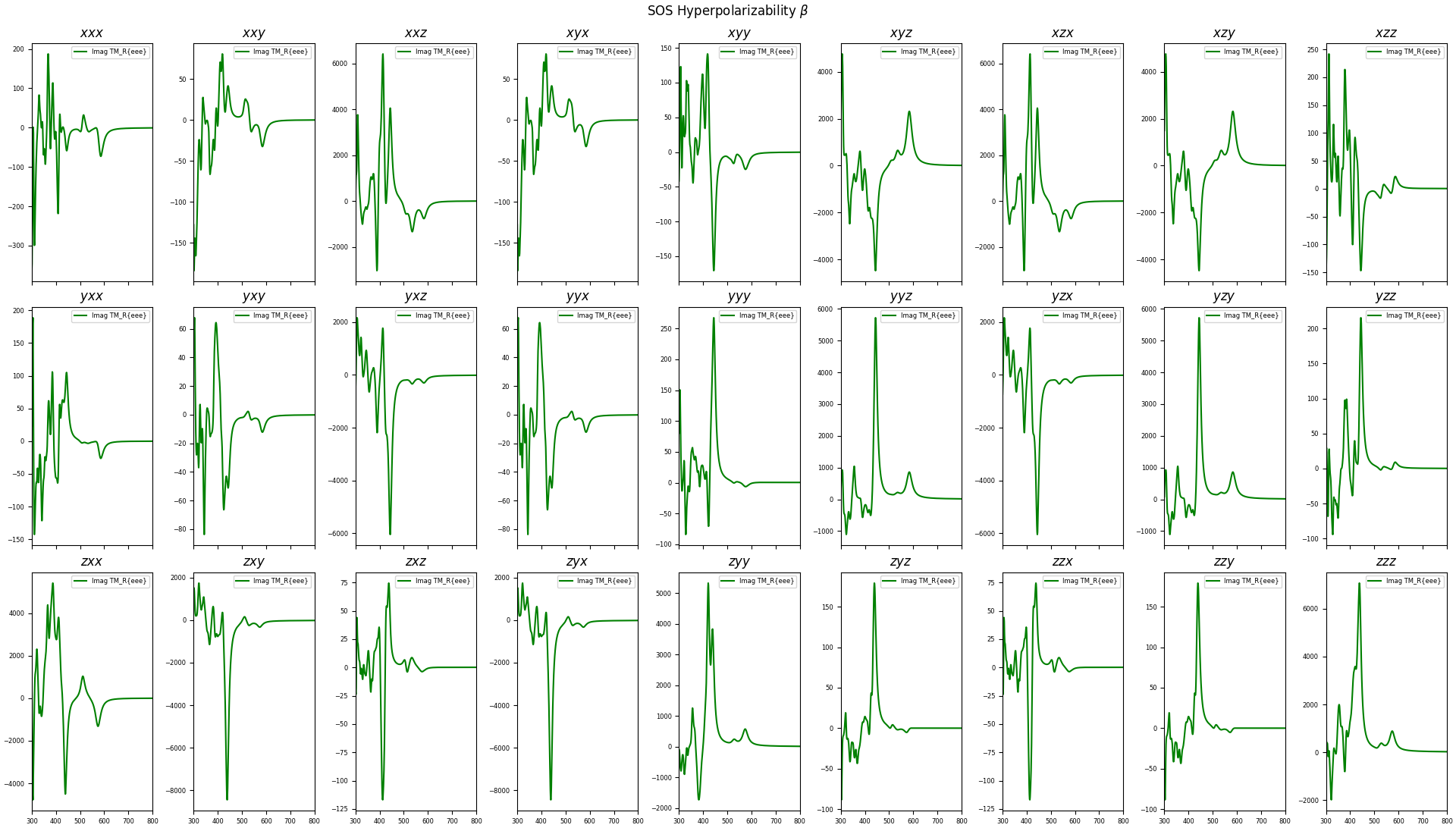}
   \caption{Calculated first hyperpolarizability tensors $Im(\beta_{eee})$ using response theory for the R-BINOL molecule.}
    \label{fig:BINOL_beta_eee_imag_R}
\end{figure*}


\begin{figure*}[htbp]
    \centering
\includegraphics[width=1.0\linewidth]{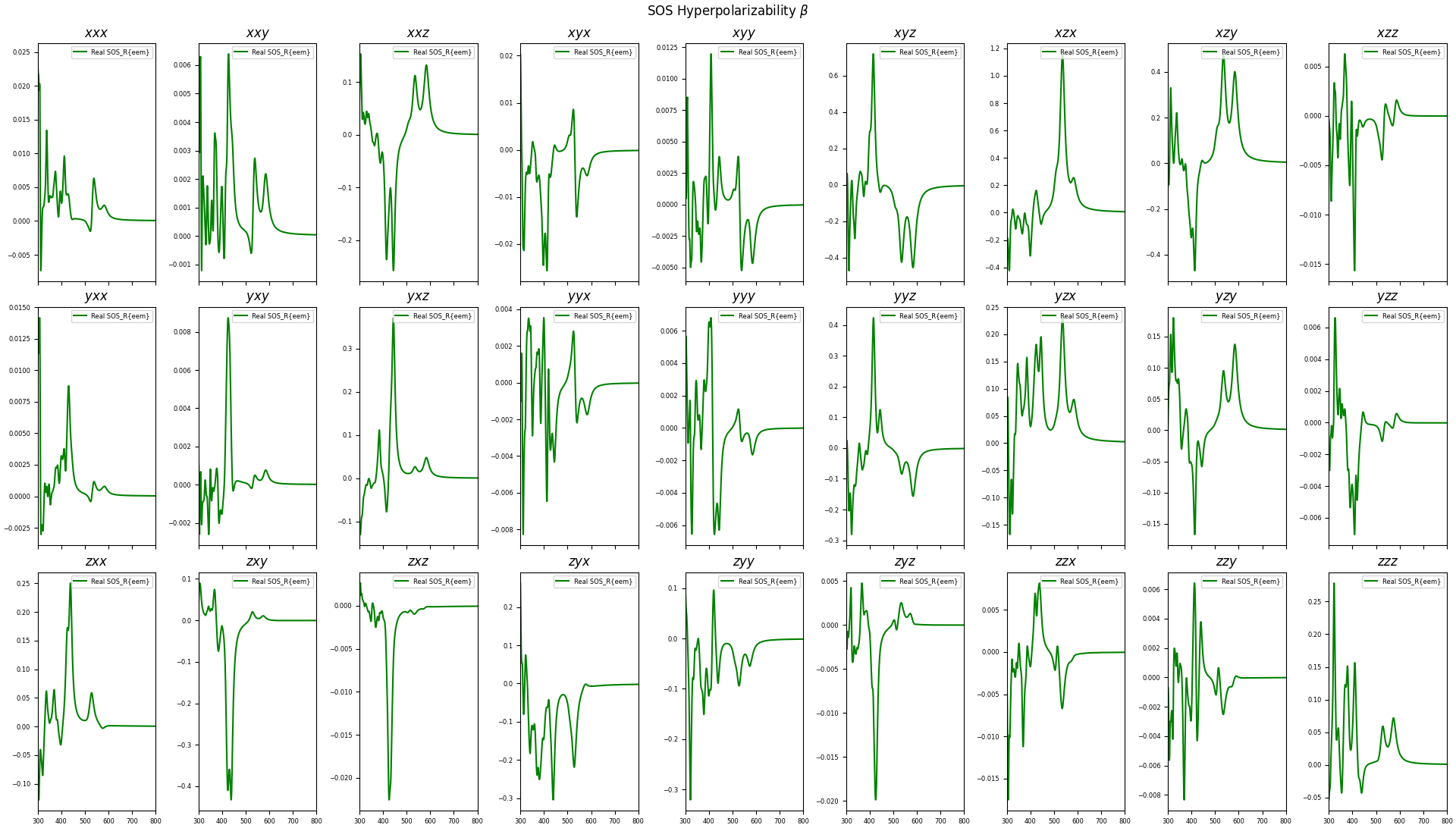}
   \caption{Calculated first hyperpolarizability tensors $Re(\beta_{eem})$ using SOS approach for the R-BINOL molecule.}
    \label{fig:BINOL_beta_eem_real_R}
\end{figure*}

\begin{figure*}[htbp]
    \centering
\includegraphics[width=1.0\linewidth]{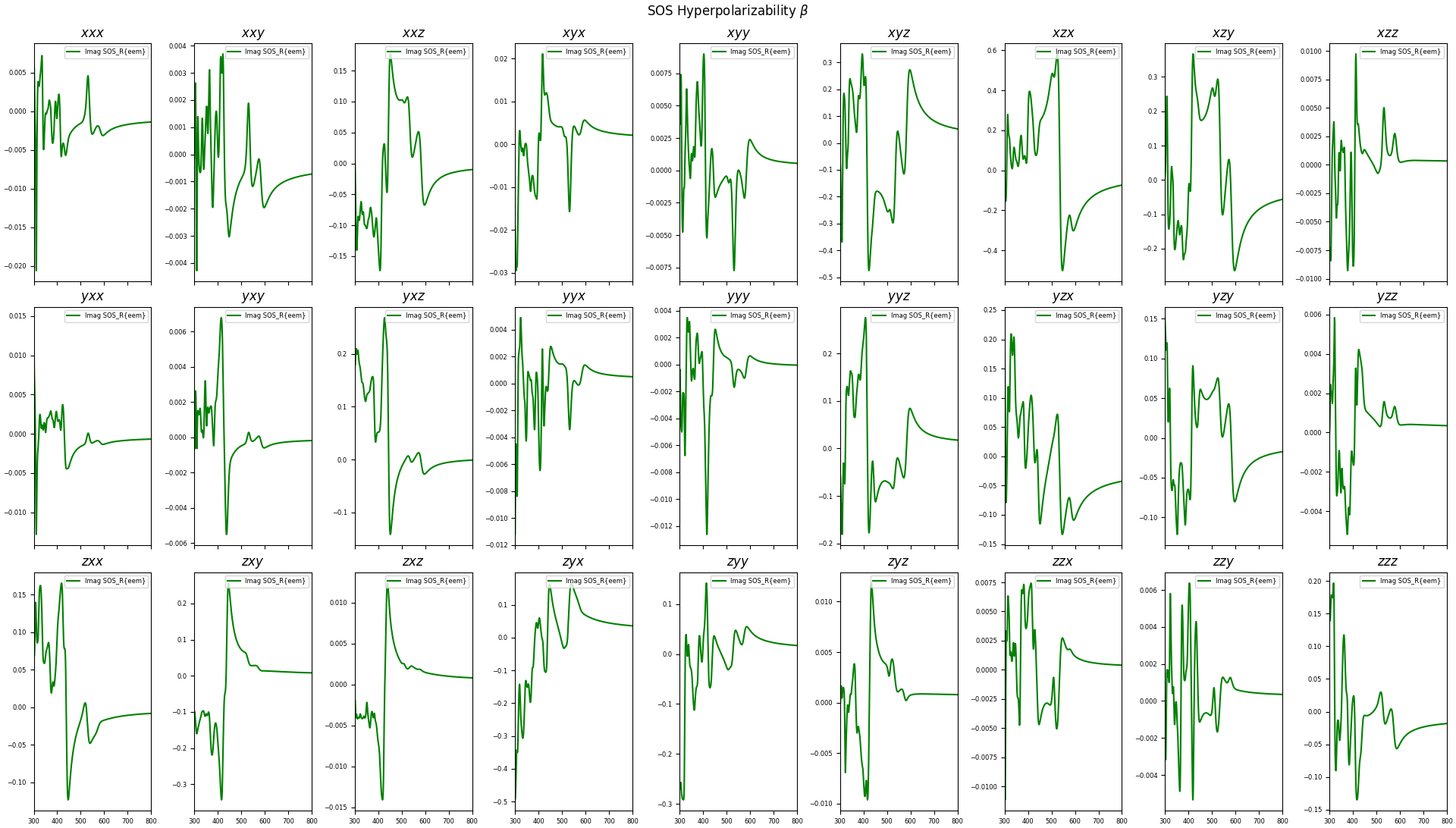}
   \caption{Calculated first hyperpolarizability tensors $Im(\beta_{eem})$ using SOS approach for the R-BINOL molecule.}
    \label{fig:BINOL_beta_eem_imag_R}
\end{figure*}


\begin{figure*}[htbp]
    \centering
\includegraphics[width=1.0\linewidth]{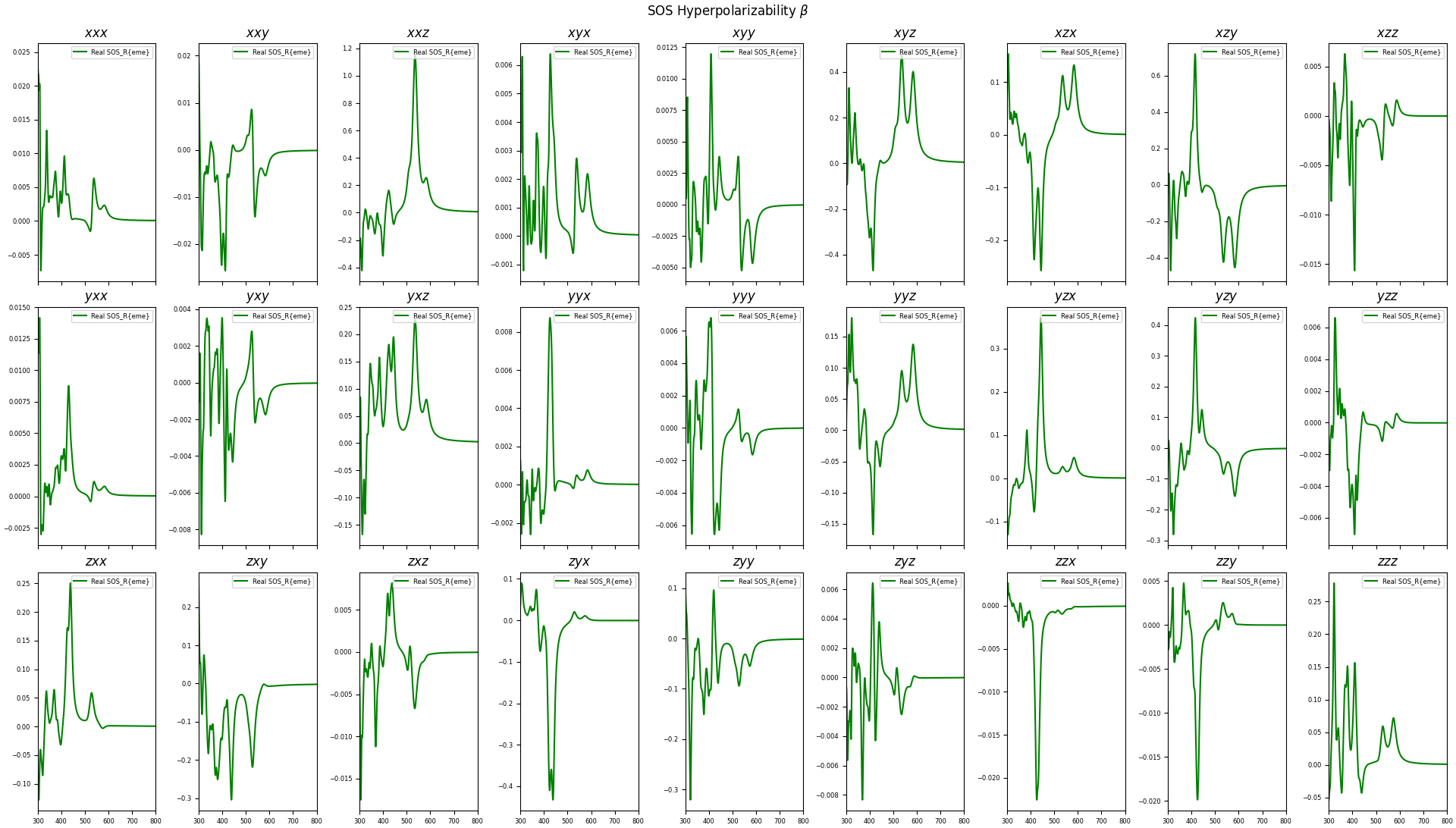}
   \caption{Calculated first hyperpolarizability tensors $Re(\beta_{eme})$ using SOS approach for the R-BINOL molecule.}
    \label{fig:BINOL_beta_eme_real_R}
\end{figure*}

\begin{figure*}[htbp]
    \centering
\includegraphics[width=1.0\linewidth]{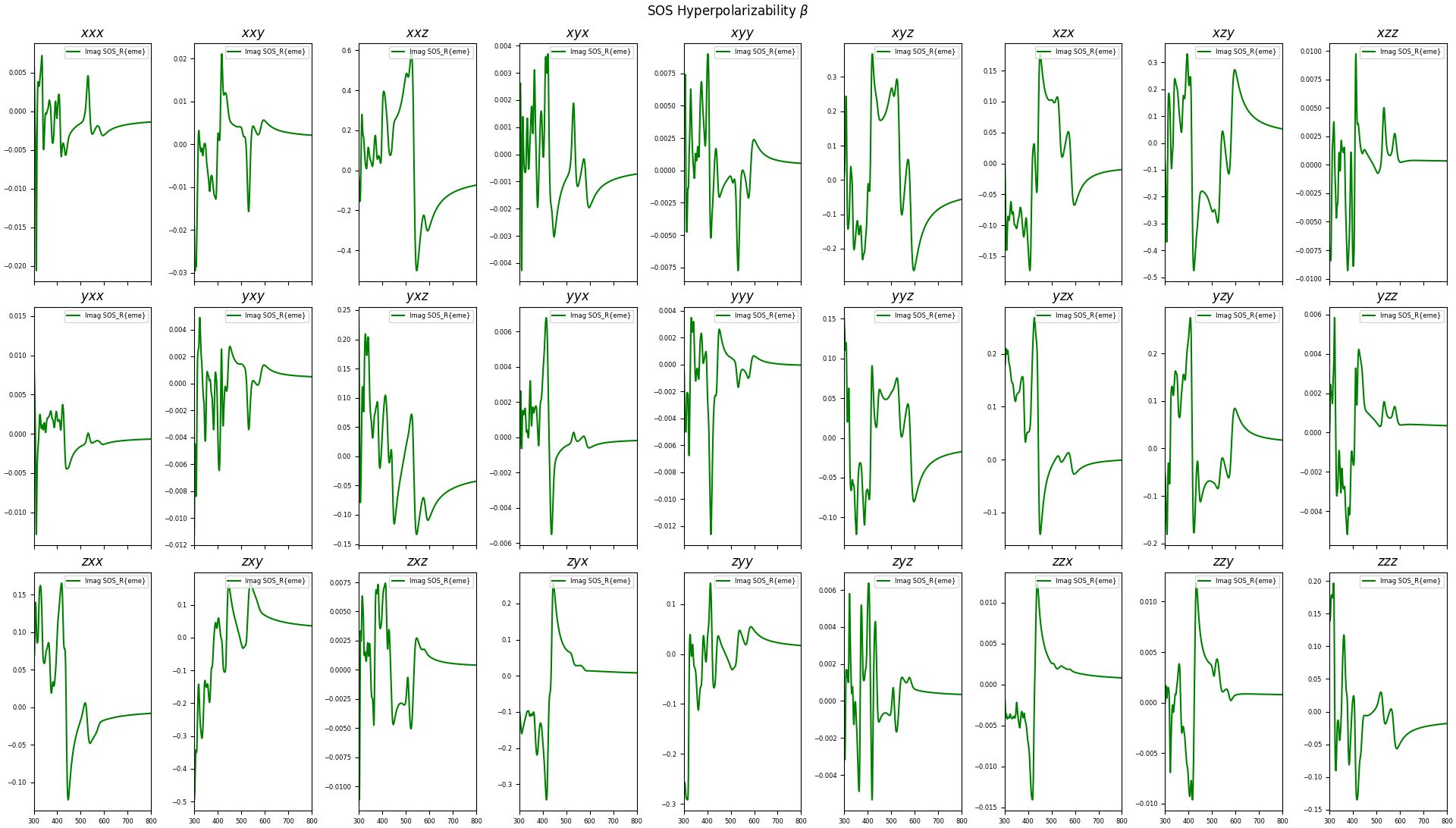}
   \caption{Calculated first hyperpolarizability tensors $Im(\beta_{eme})$ using SOS approach for the R-BINOL molecule.}
    \label{fig:BINOL_beta_eme_imag_R}
\end{figure*}


\begin{figure*}[htbp]
    \centering
\includegraphics[width=1.0\linewidth]{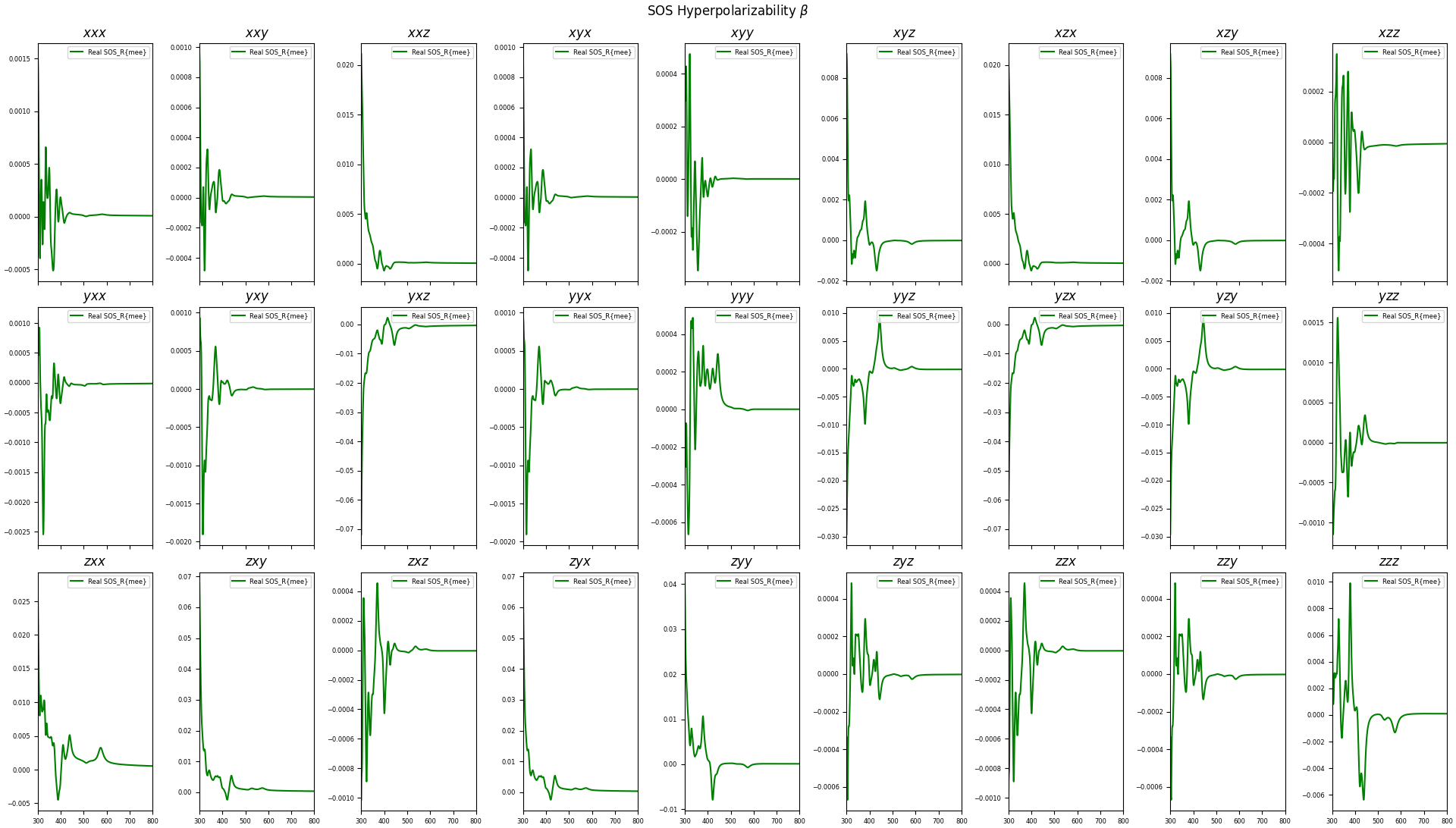}
   \caption{Calculated first hyperpolarizability tensors $Re(\beta_{mee})$ using SOS approach for the R-BINOL molecule.}
    \label{fig:BINOL_beta_mee_real_R}
\end{figure*}

\begin{figure*}[htbp]
    \centering
\includegraphics[width=1.0\linewidth]{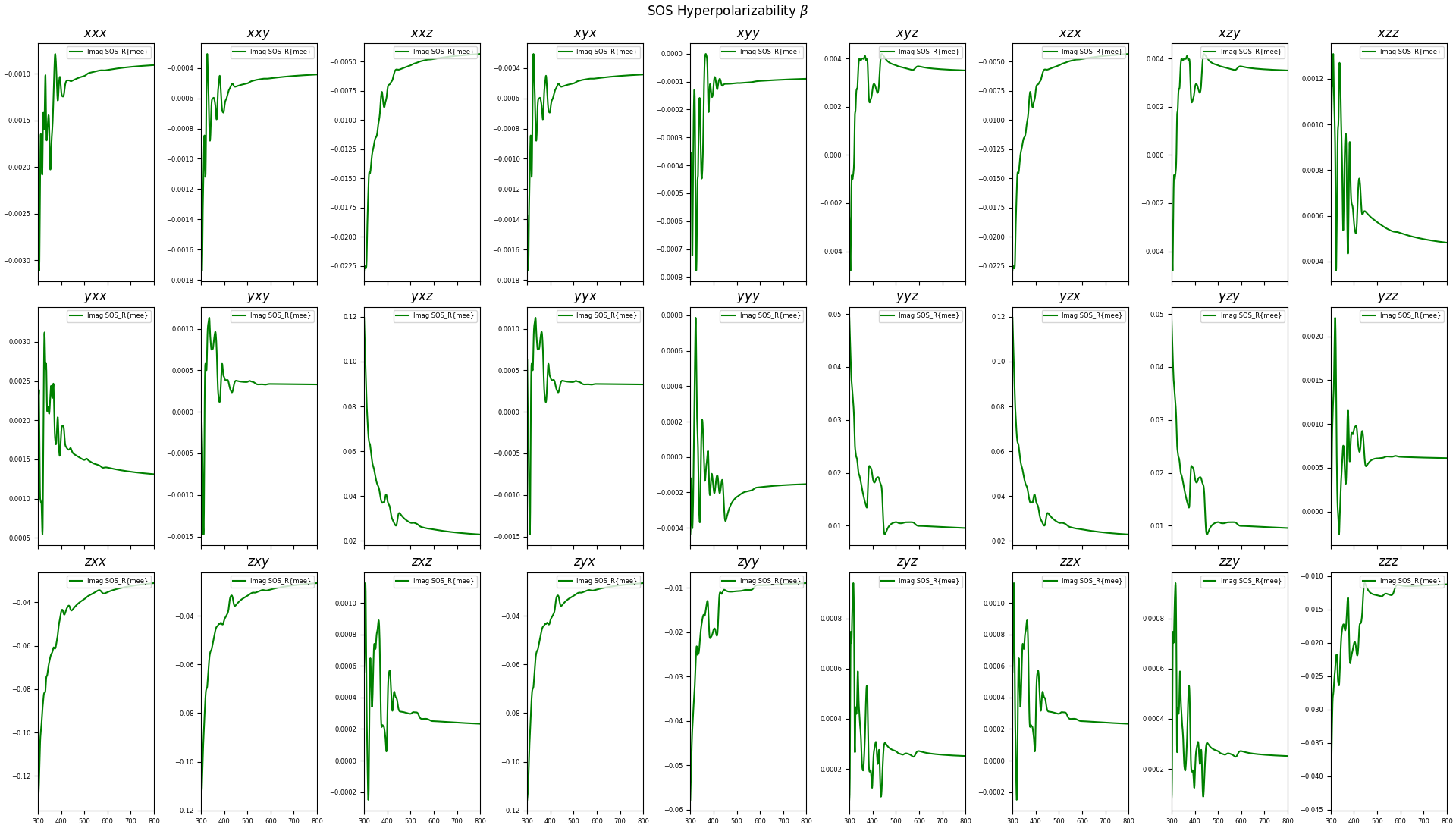}
   \caption{Calculated first hyperpolarizability tensors $Im(\beta_{mee})$ using SOS approach for the R-BINOL molecule.}
    \label{fig:BINOL_beta_mee_imag_R}
\end{figure*}


\begin{figure*}[htbp]
    \centering
\includegraphics[width=1.0\linewidth]{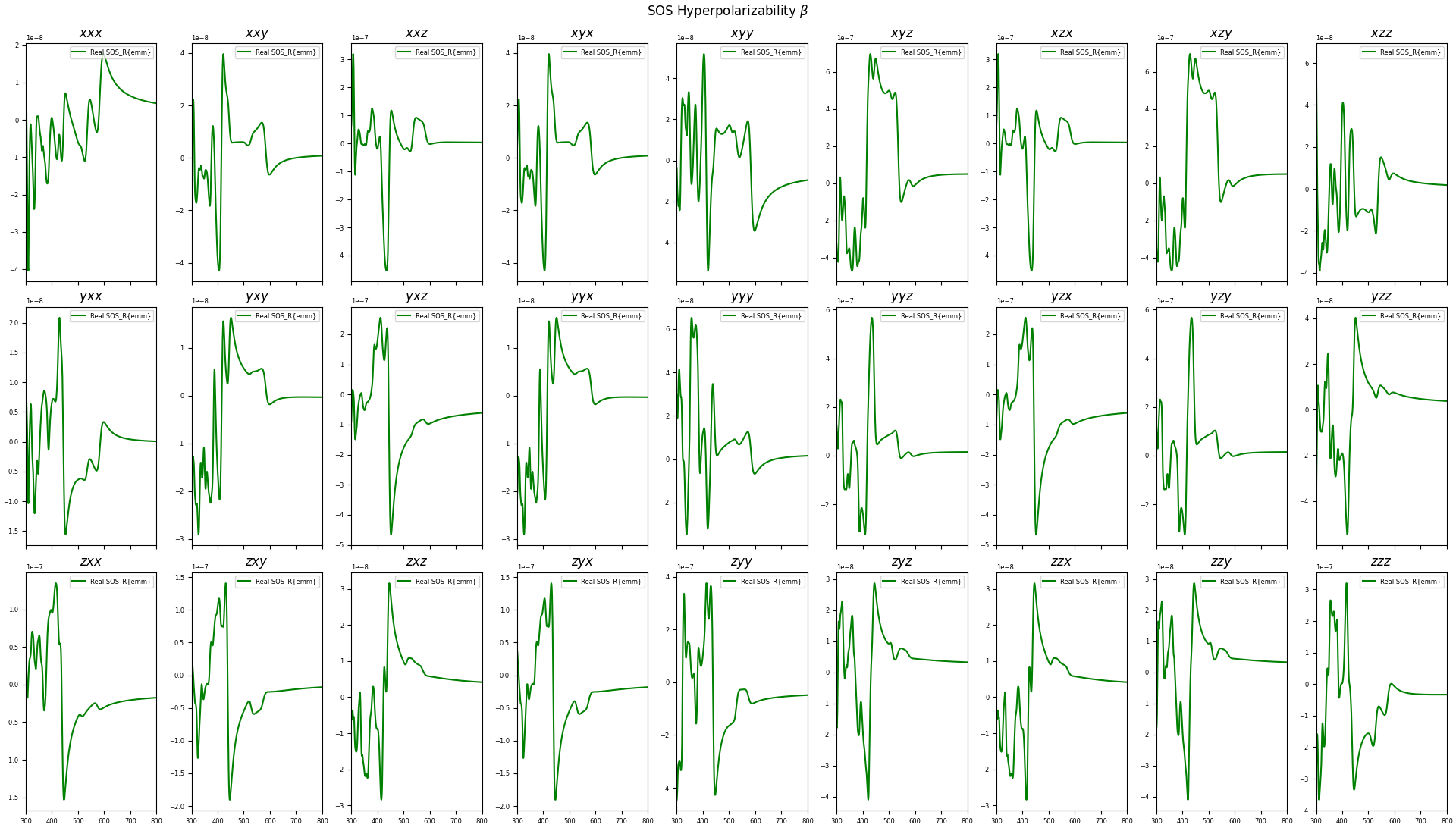}
   \caption{Calculated first hyperpolarizability tensors $Re(\beta_{emm})$ using SOS approach for the R-BINOL molecule.}
    \label{fig:BINOL_beta_emm_real_R}
\end{figure*}

\begin{figure*}[htbp]
    \centering
\includegraphics[width=1.0\linewidth]{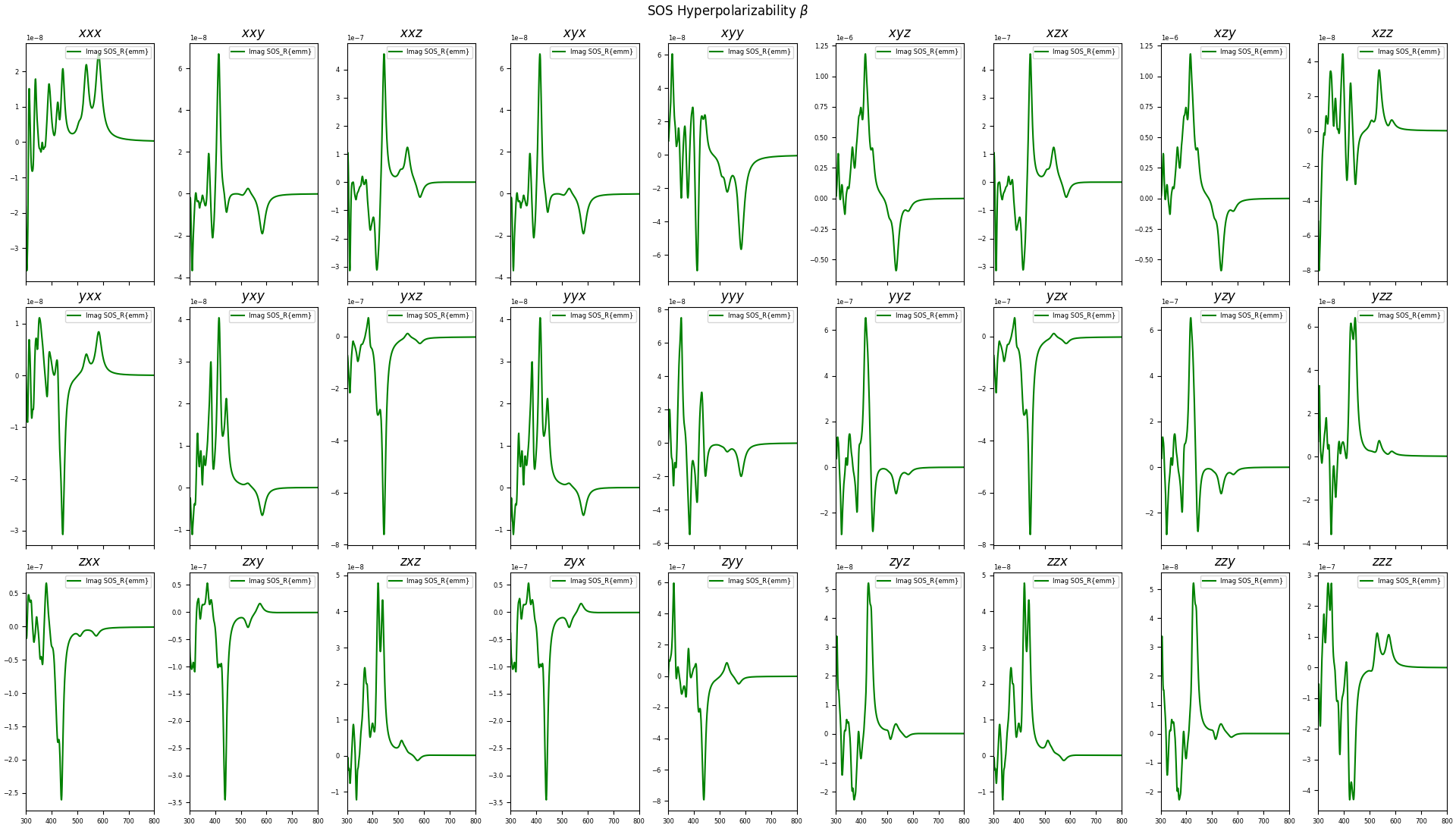}
   \caption{Calculated first hyperpolarizability tensors $Im(\beta_{emm})$ using SOS approach for the R-BINOL molecule.}
    \label{fig:BINOL_beta_emm_imag_R}
\end{figure*}


\begin{figure*}[htbp]
    \centering
\includegraphics[width=1.0\linewidth]{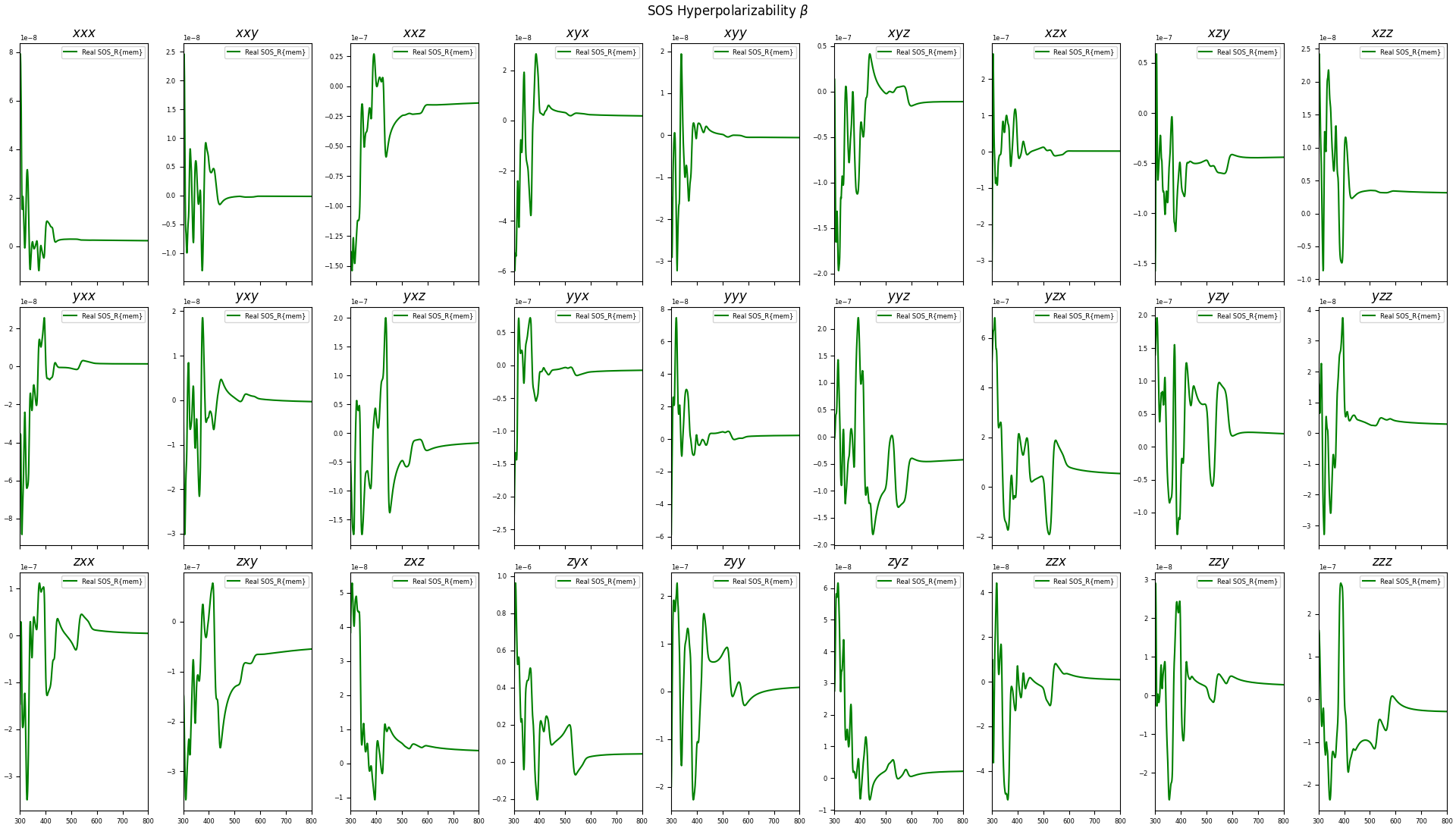}
   \caption{Calculated first hyperpolarizability tensors $Re(\beta_{mem})$ using SOS approach for the R-BINOL molecule.}
    \label{fig:BINOL_beta_mem_real_R}
\end{figure*}

\begin{figure*}[htbp]
    \centering
\includegraphics[width=1.0\linewidth]{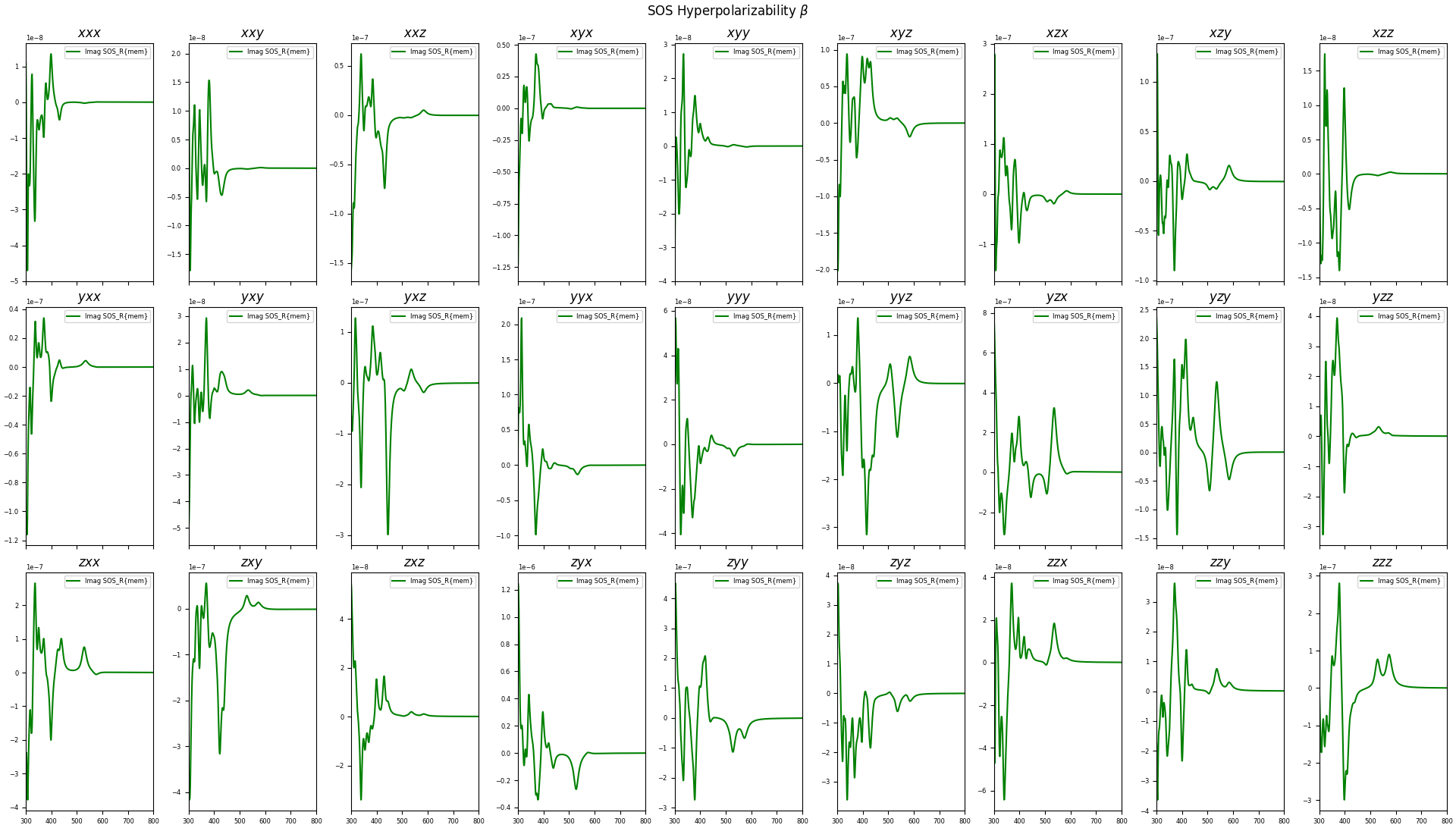}
   \caption{Calculated first hyperpolarizability tensors $Im(\beta_{mem})$ using SOS approach for the R-BINOL molecule.}
    \label{fig:BINOL_beta_mem_imag_R}
\end{figure*}


\begin{figure*}[htbp]
    \centering
\includegraphics[width=1.0\linewidth]{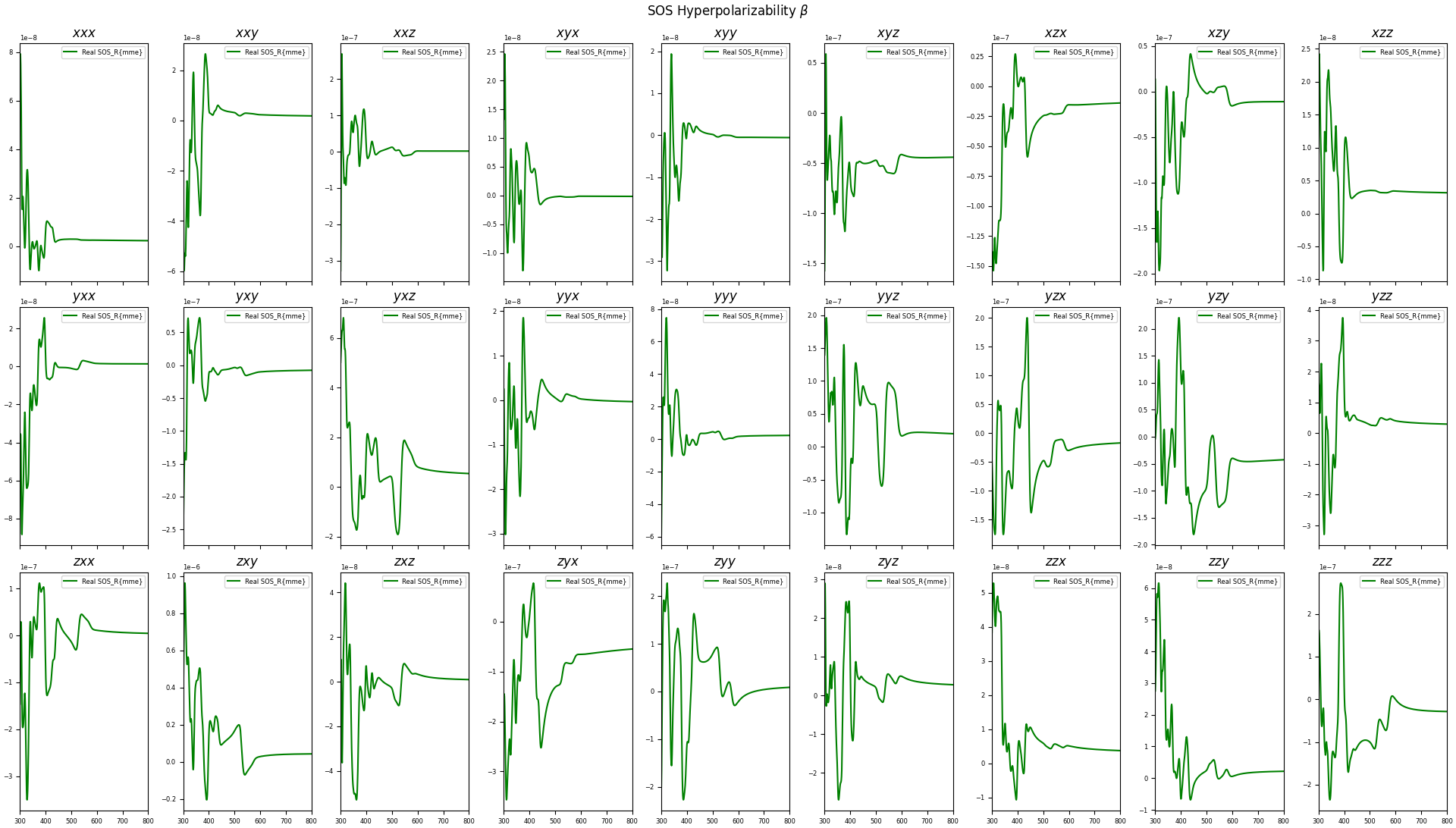}
   \caption{Calculated first hyperpolarizability tensors $Re(\beta_{mme})$ using SOS approach for the R-BINOL molecule.}
    \label{fig:BINOL_beta_mme_real_R}
\end{figure*}

\begin{figure*}[htbp]
    \centering
\includegraphics[width=1.0\linewidth]{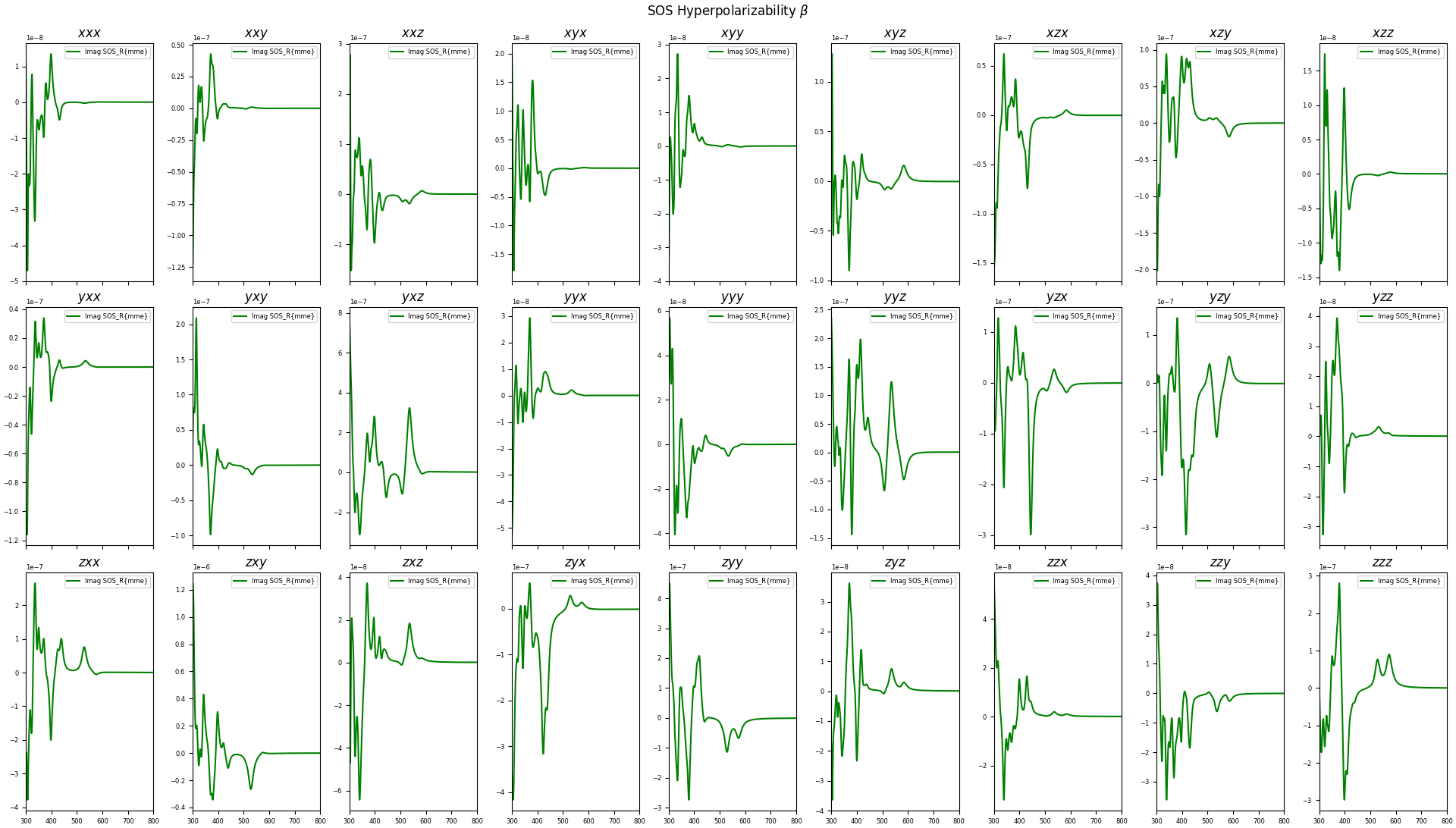}
   \caption{Calculated first hyperpolarizability tensors $Im(\beta_{mme})$ using SOS approach for the R-BINOL molecule.}
    \label{fig:BINOL_beta_mme_imag_R}
\end{figure*}


\begin{figure*}[htbp]
    \centering
\includegraphics[width=1.0\linewidth]{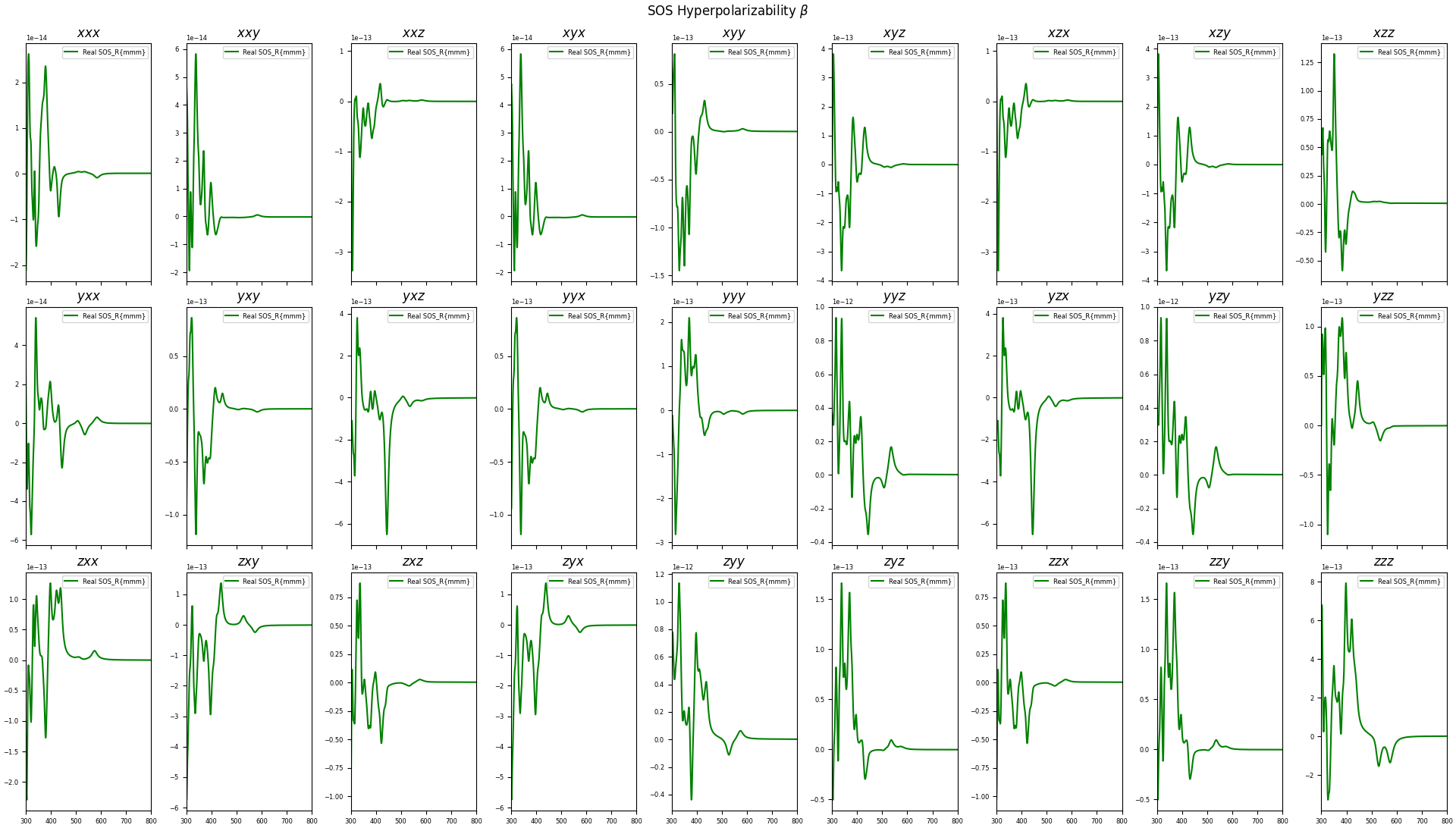}
   \caption{Calculated first hyperpolarizability tensors $Re(\beta_{mmm})$ using SOS approach for the R-BINOL molecule.}
    \label{fig:BINOL_beta_mmm_real_R}
\end{figure*}

\begin{figure*}[htbp]
    \centering
\includegraphics[width=1.0\linewidth]{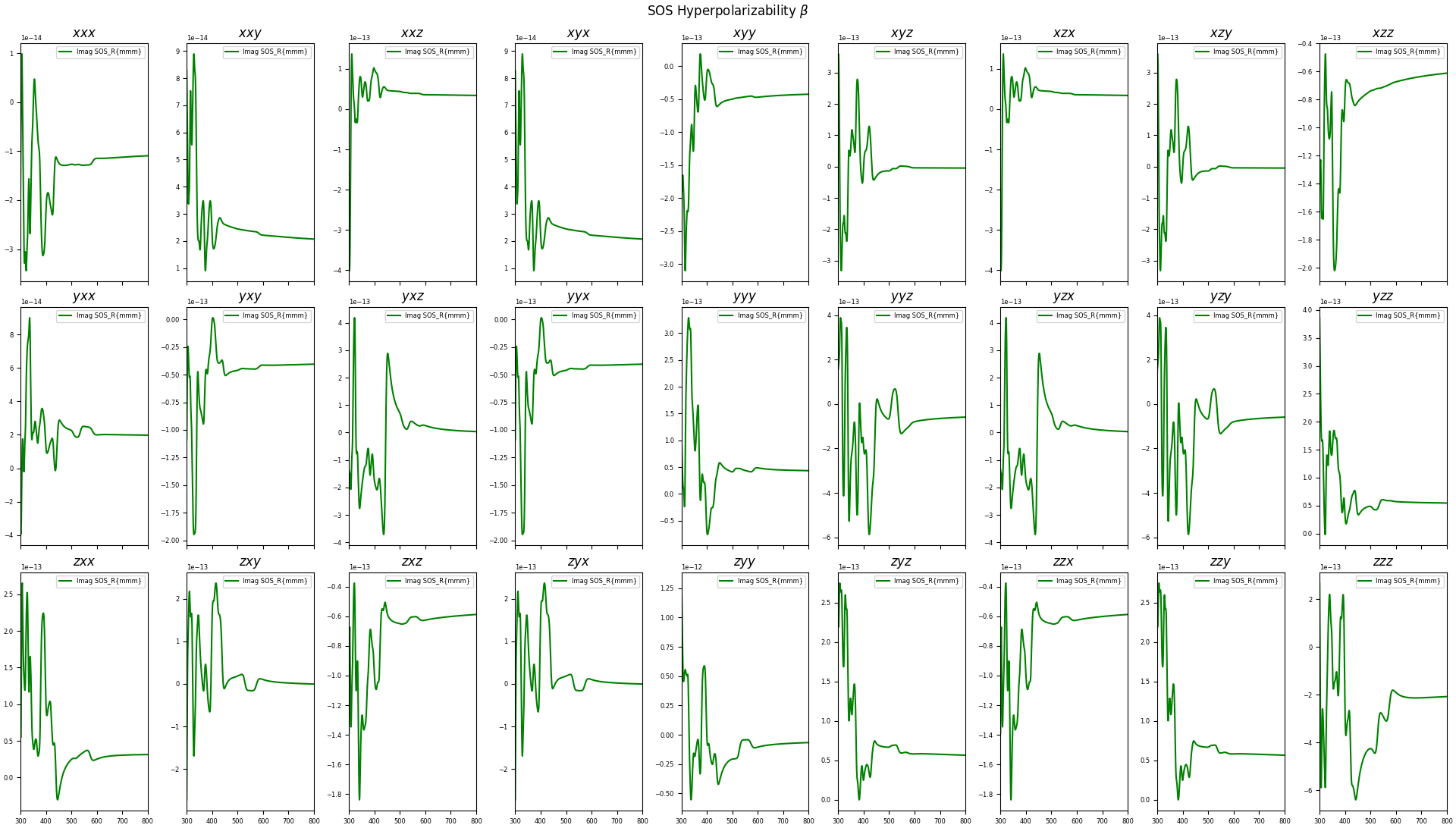}
   \caption{Calculated first hyperpolarizability tensors $Im(\beta_{mmm})$ using SOS approach for the R-BINOL molecule.}
    \label{fig:BINOL_beta_mmm_imag_R}
\end{figure*}


\begin{figure*}[htbp]
    \centering
\includegraphics[width=1.0\linewidth]{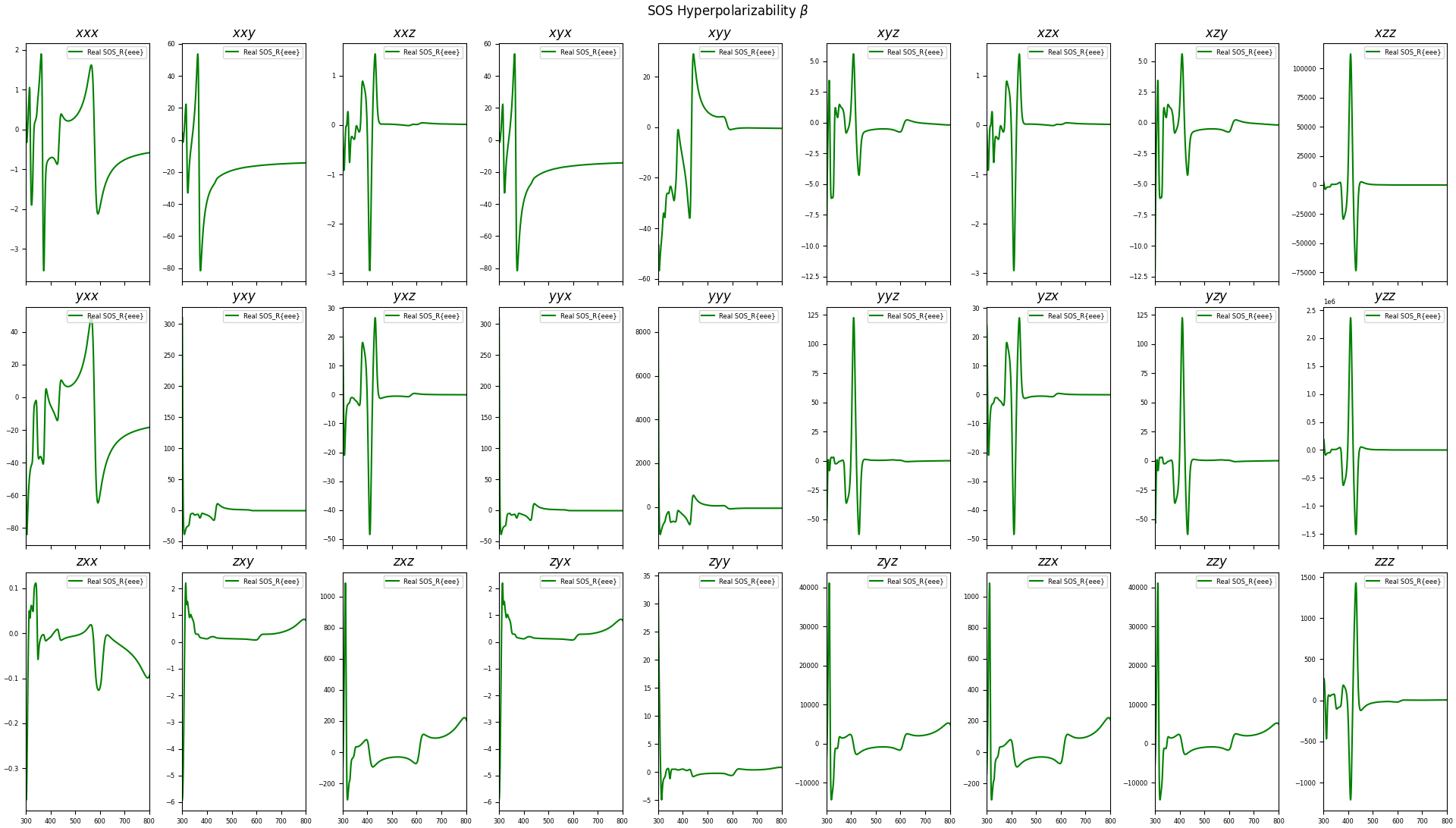}
   \caption{Calculated first hyperpolarizability tensors $Re(\beta_{eee})$ using response theory for the BODIPY molecule.}
    \label{fig:BODIPY_beta_eee_real_R}
\end{figure*}

\begin{figure*}[htbp]
    \centering
\includegraphics[width=1.0\linewidth]{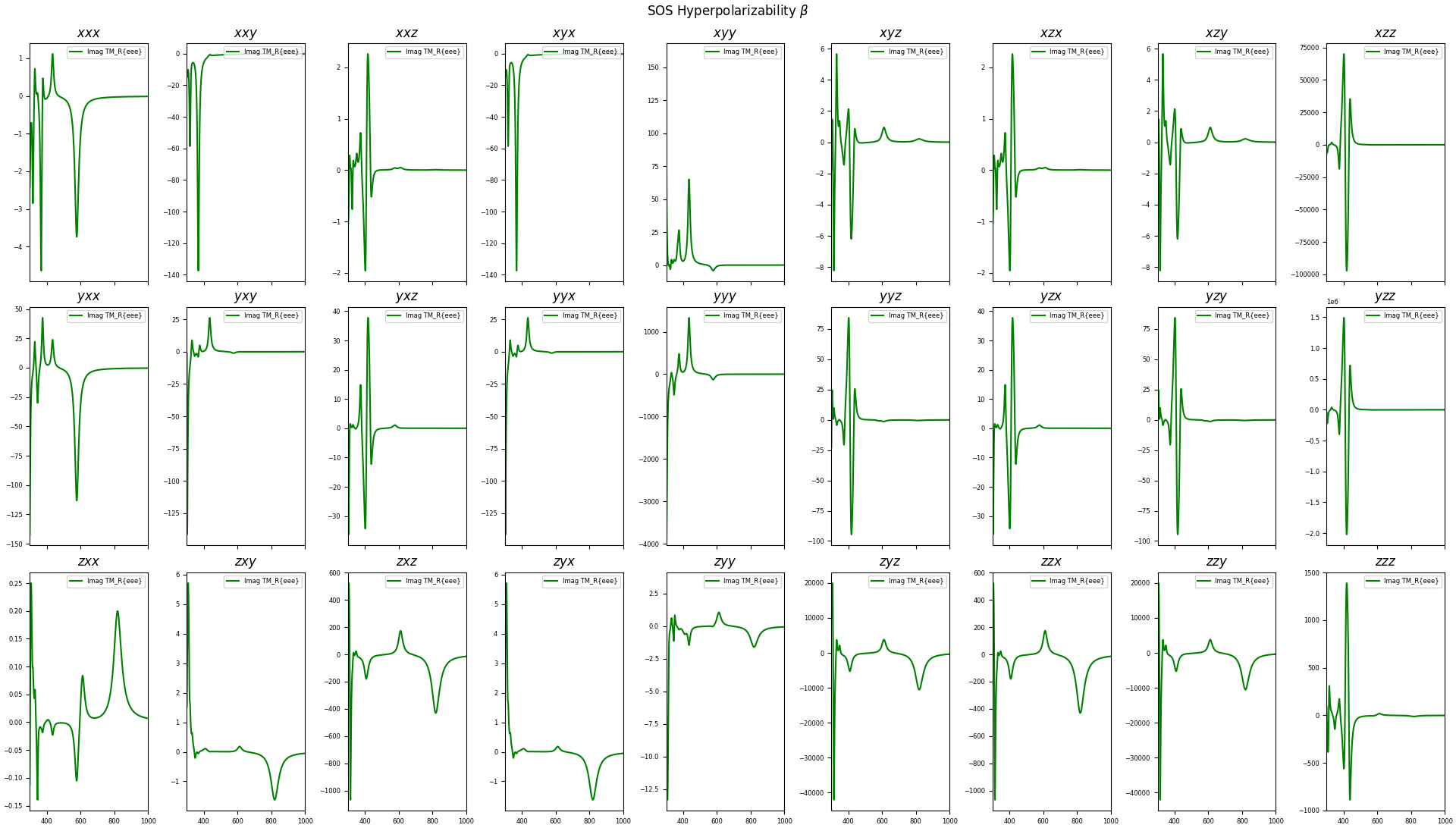}
   \caption{Calculated first hyperpolarizability tensors $Im(\beta_{eee})$ using response theory for the BODIPY molecule.}
    \label{fig:BODIPY_beta_eee_imag_R}
\end{figure*}


\begin{figure*}[htbp]
    \centering
\includegraphics[width=1.0\linewidth]{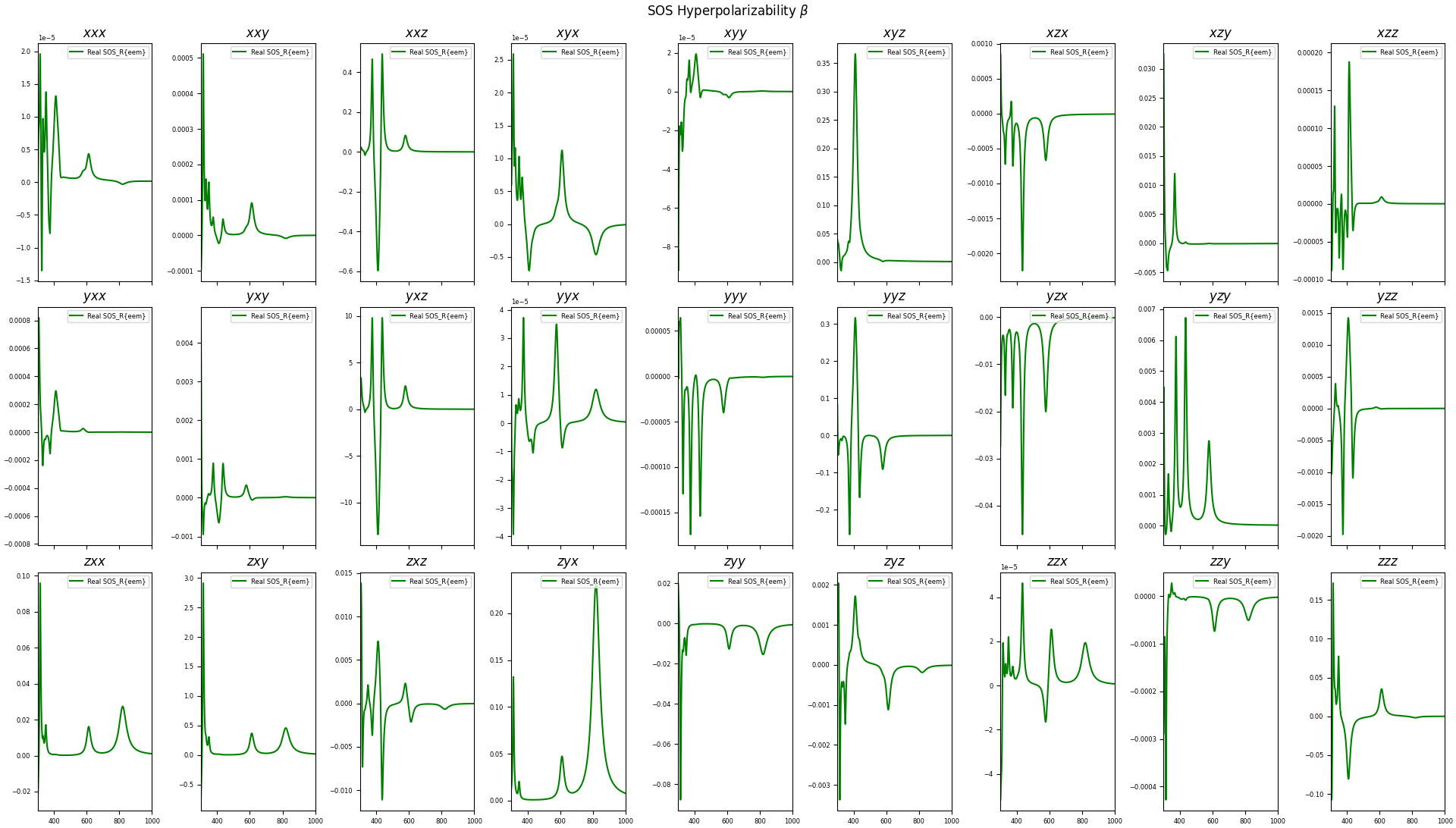}
   \caption{Calculated first hyperpolarizability tensors $Re(\beta_{eem})$ using SOS approach for the BODIPY molecule.}
    \label{fig:BODIPY_beta_eem_real_R}
\end{figure*}

\begin{figure*}[htbp]
    \centering
\includegraphics[width=1.0\linewidth]{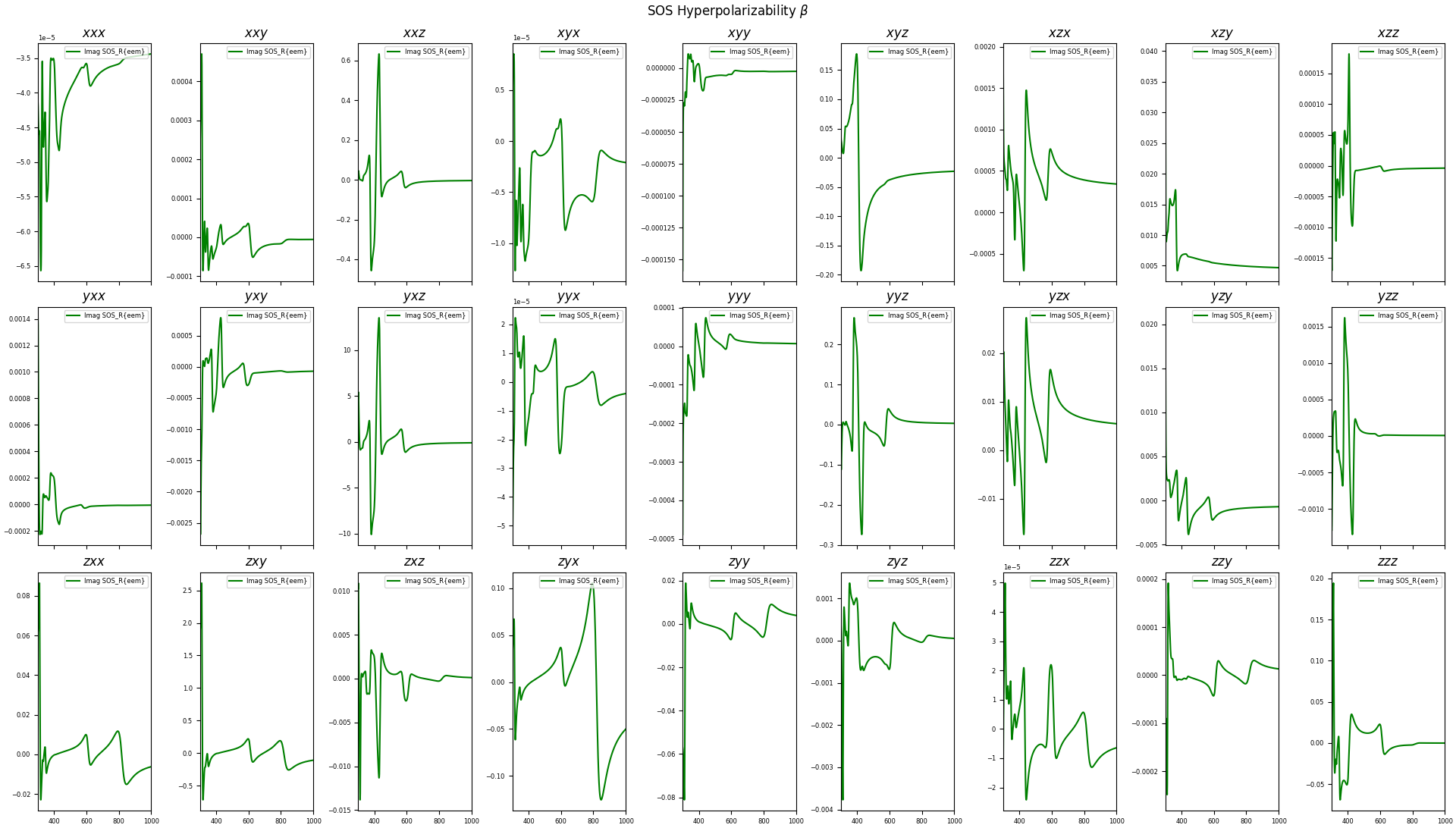}
   \caption{Calculated first hyperpolarizability tensors $Im(\beta_{eem})$ using SOS approach for the BODIPY molecule.}
    \label{fig:BODIPY_beta_eem_imag_R}
\end{figure*}


\begin{figure*}[htbp]
    \centering
\includegraphics[width=1.0\linewidth]{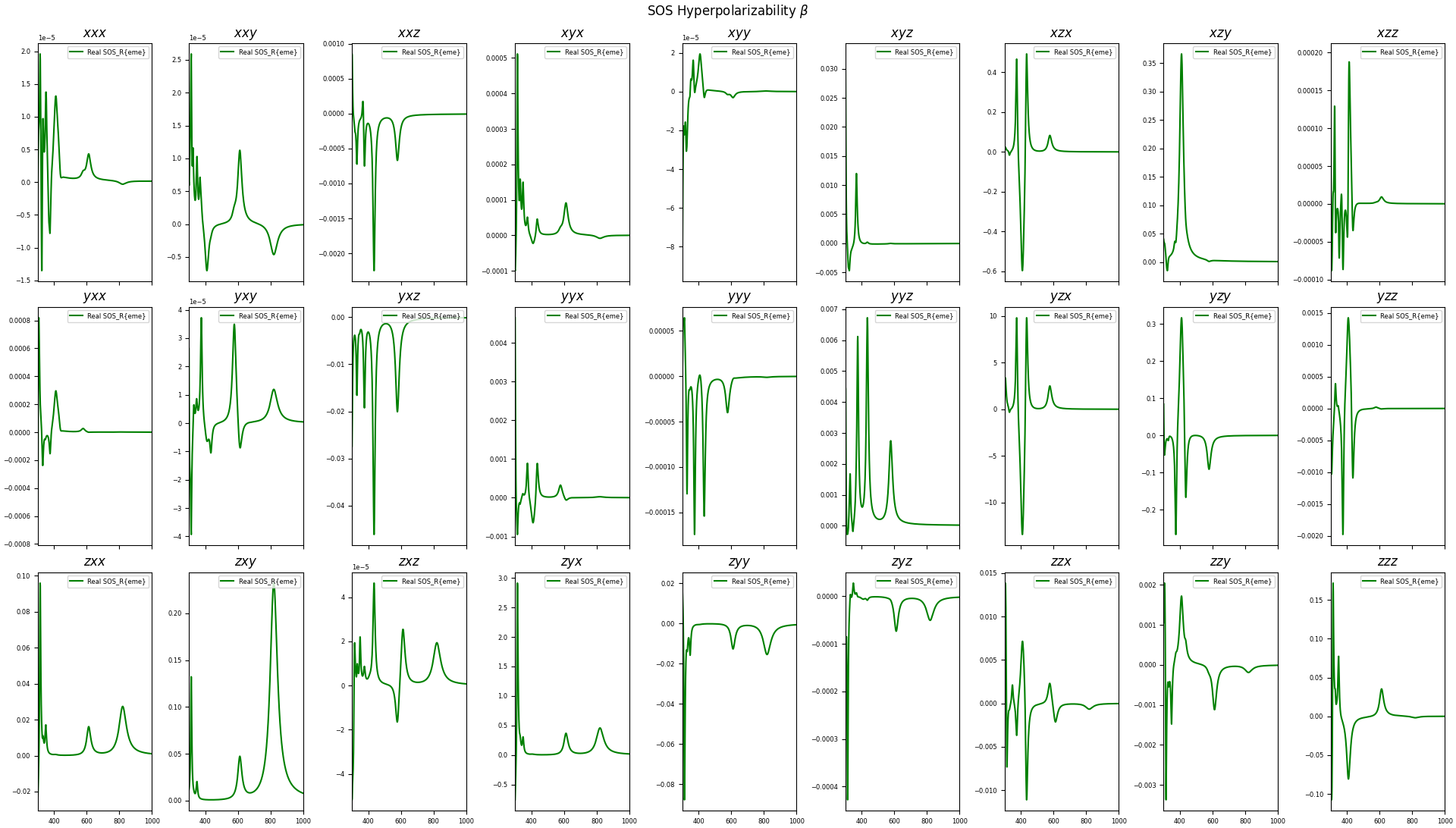}
   \caption{Calculated first hyperpolarizability tensors $Re(\beta_{eme})$ using SOS approach for the BODIPY molecule.}
    \label{fig:BODIPY_beta_eme_real_R}
\end{figure*}

\begin{figure*}[htbp]
    \centering
\includegraphics[width=1.0\linewidth]{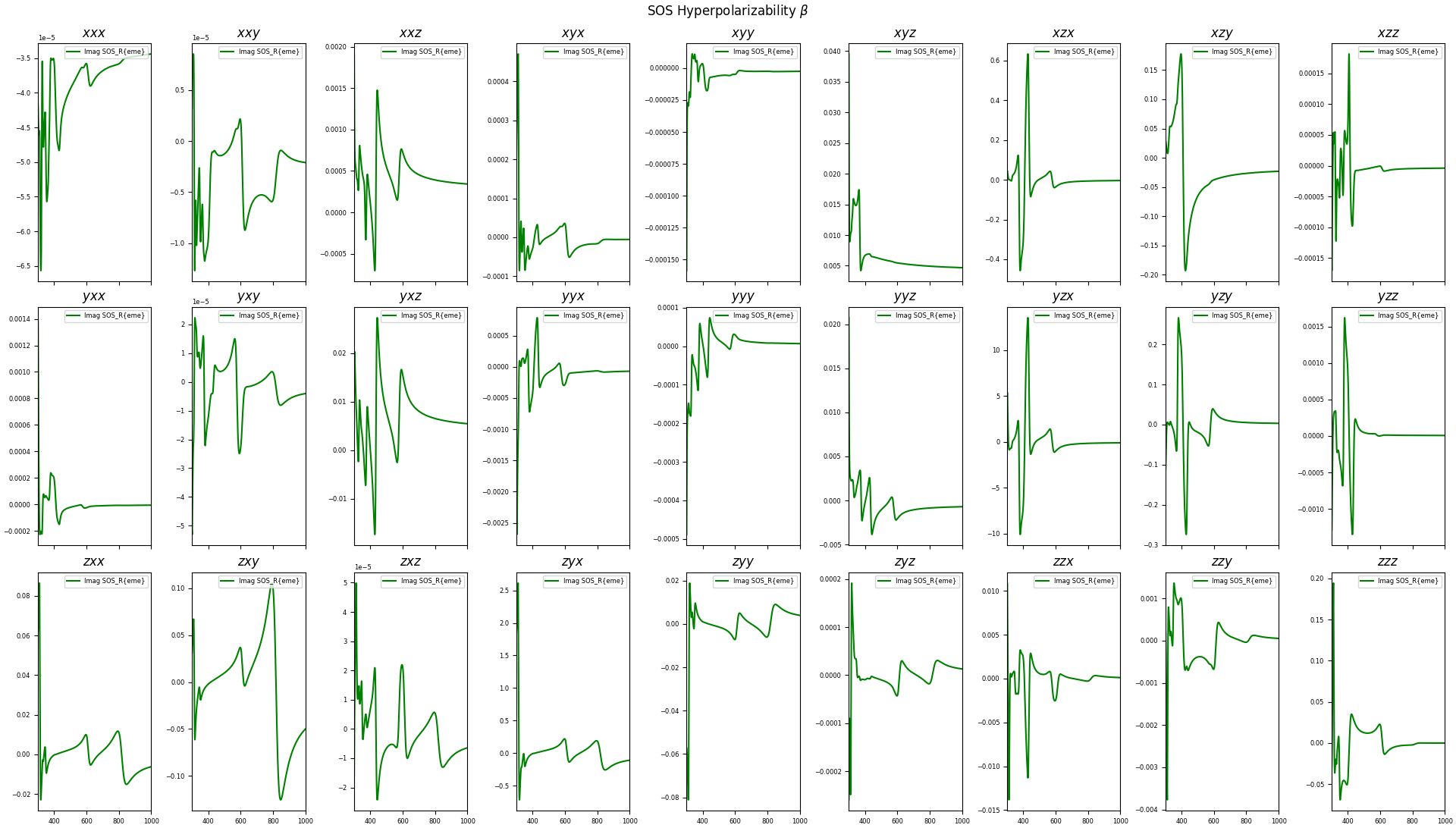}
   \caption{Calculated first hyperpolarizability tensors $Im(\beta_{eme})$ using SOS approach for the BODIPY molecule.}
    \label{fig:BODIPY_beta_eme_imag_R}
\end{figure*}


\begin{figure*}[htbp]
    \centering
\includegraphics[width=1.0\linewidth]{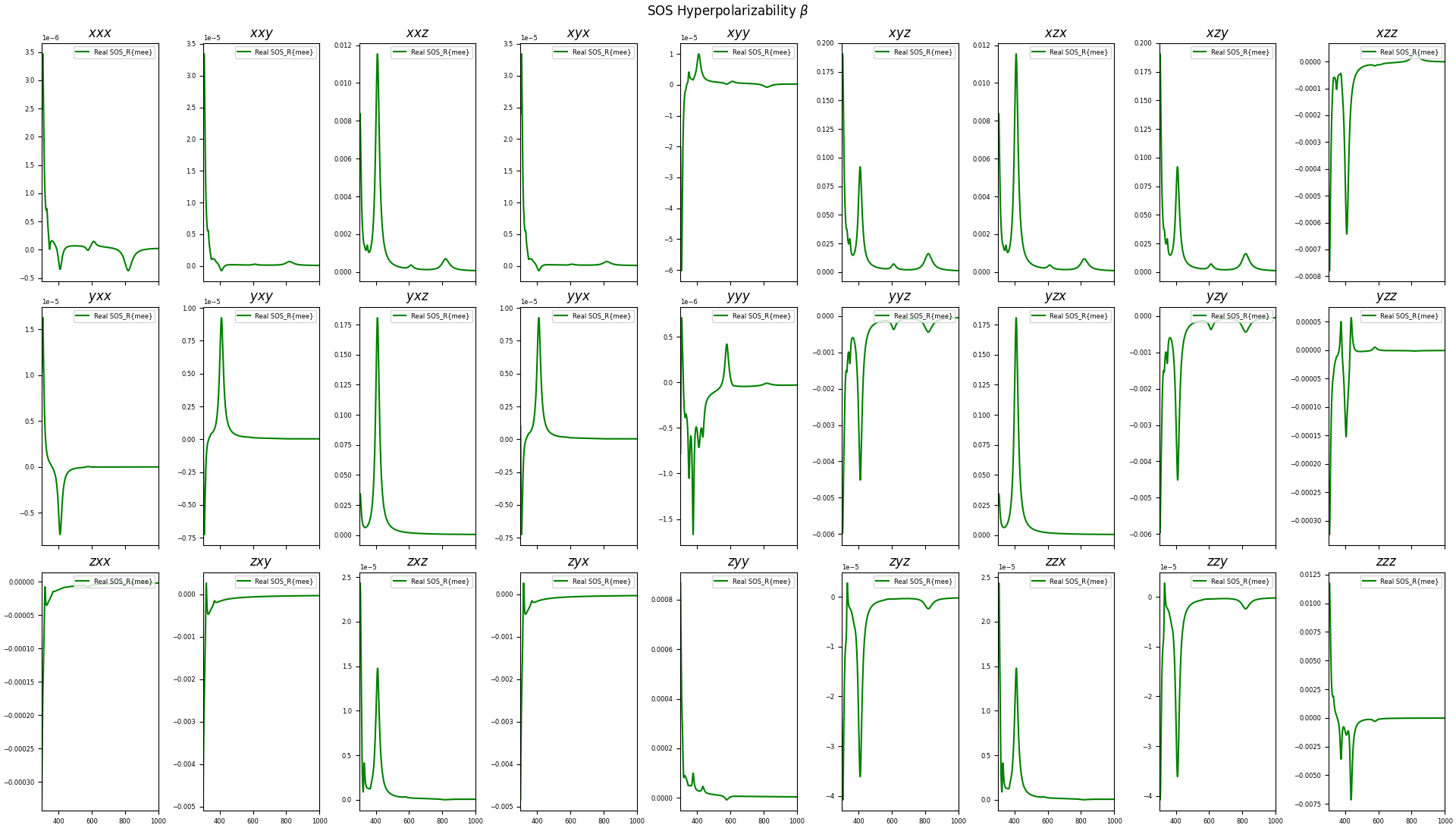}
   \caption{Calculated first hyperpolarizability tensors $Re(\beta_{mee})$ using SOS approach for the BODIPY molecule.}
    \label{fig:BODIPY_beta_mee_real_R}
\end{figure*}

\begin{figure*}[htbp]
    \centering
\includegraphics[width=1.0\linewidth]{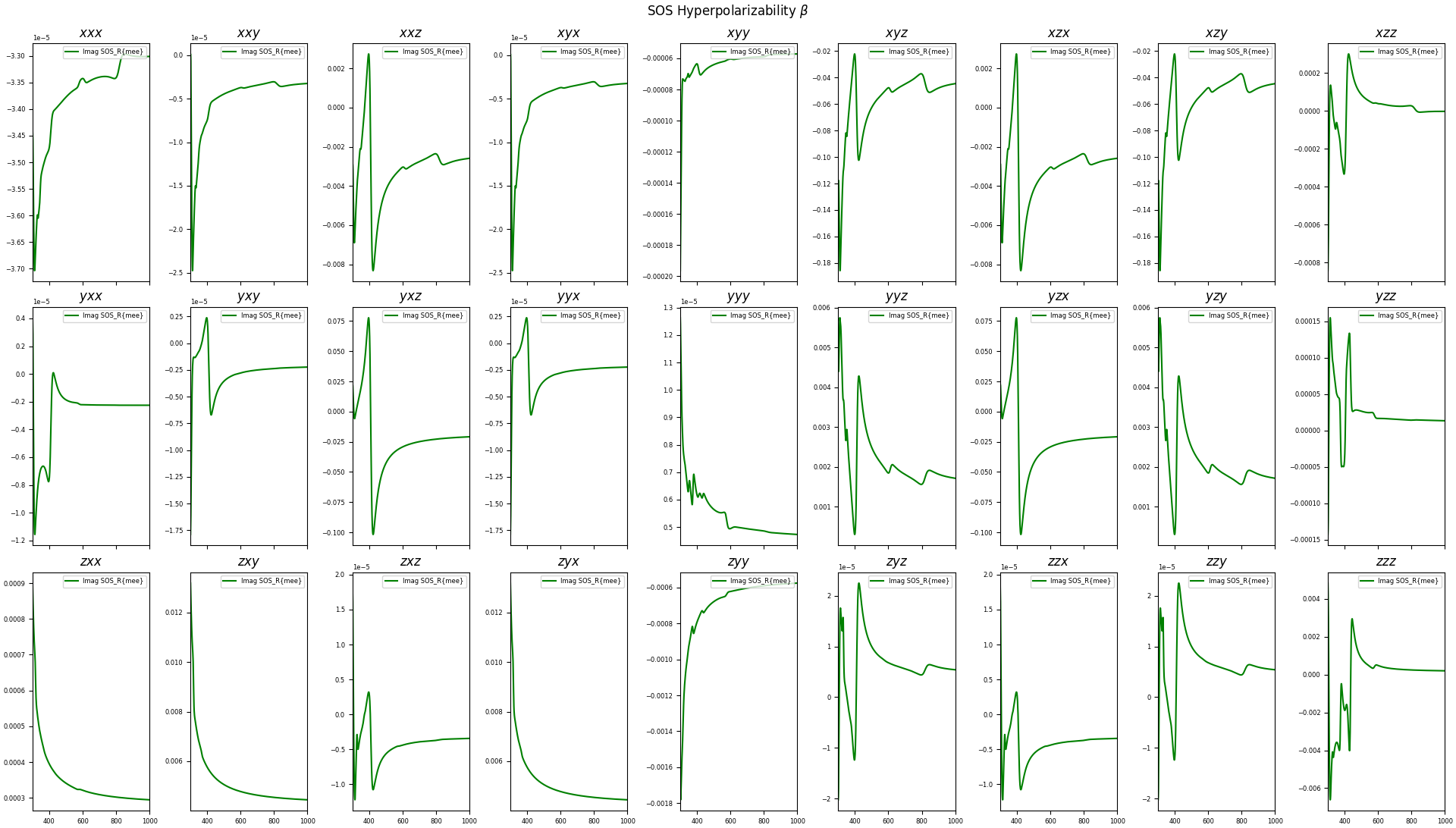}
   \caption{Calculated first hyperpolarizability tensors $Im(\beta_{mee})$ using SOS approach for the BODIPY molecule.}
    \label{fig:BODIPY_beta_mee_imag_R}
\end{figure*}


\begin{figure*}[htbp]
    \centering
\includegraphics[width=1.0\linewidth]{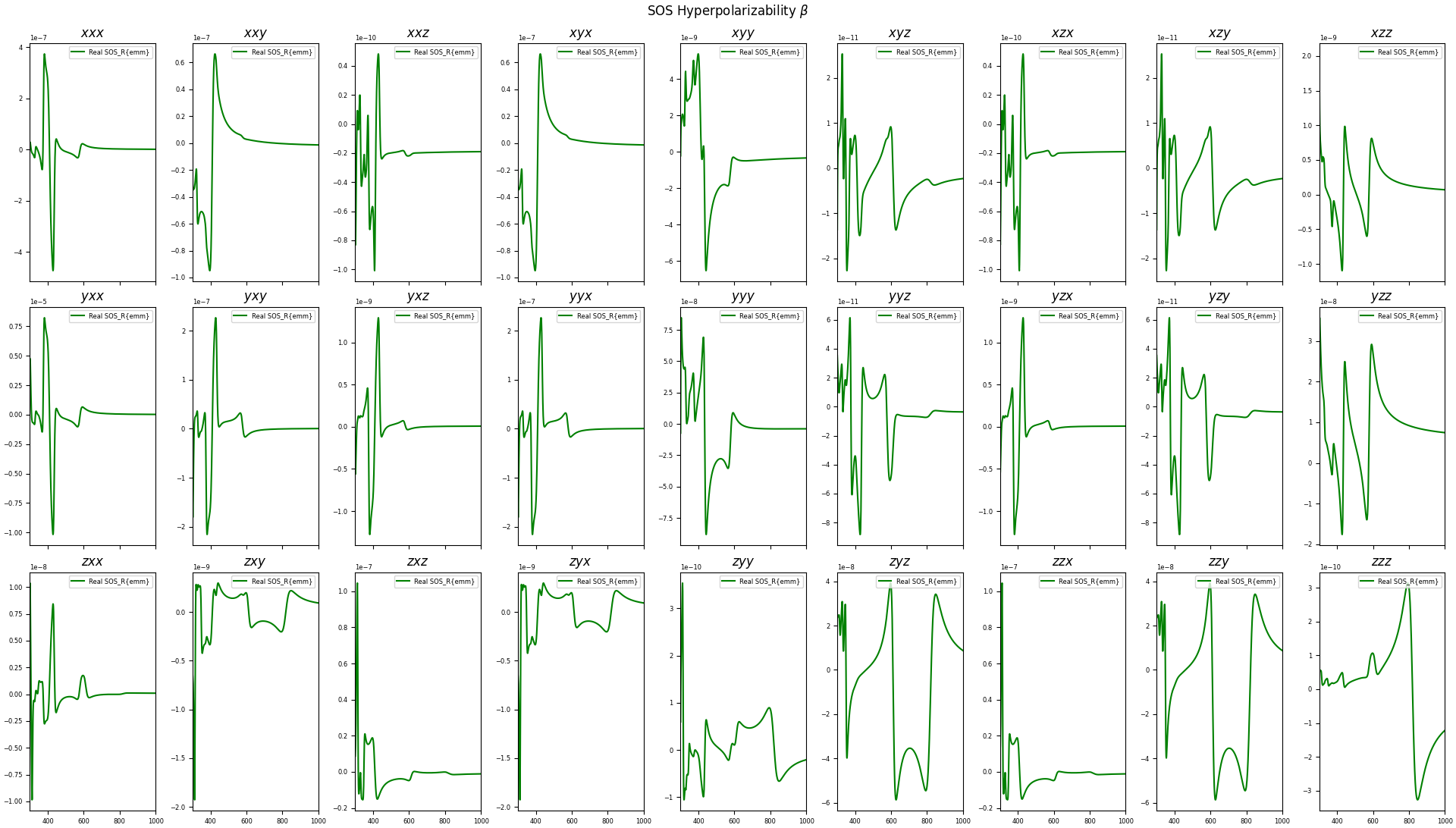}
   \caption{Calculated first hyperpolarizability tensors $Re(\beta_{emm})$ using SOS approach for the BODIPY molecule.}
    \label{fig:BODIPY_beta_emm_real_R}
\end{figure*}

\begin{figure*}[htbp]
    \centering
\includegraphics[width=1.0\linewidth]{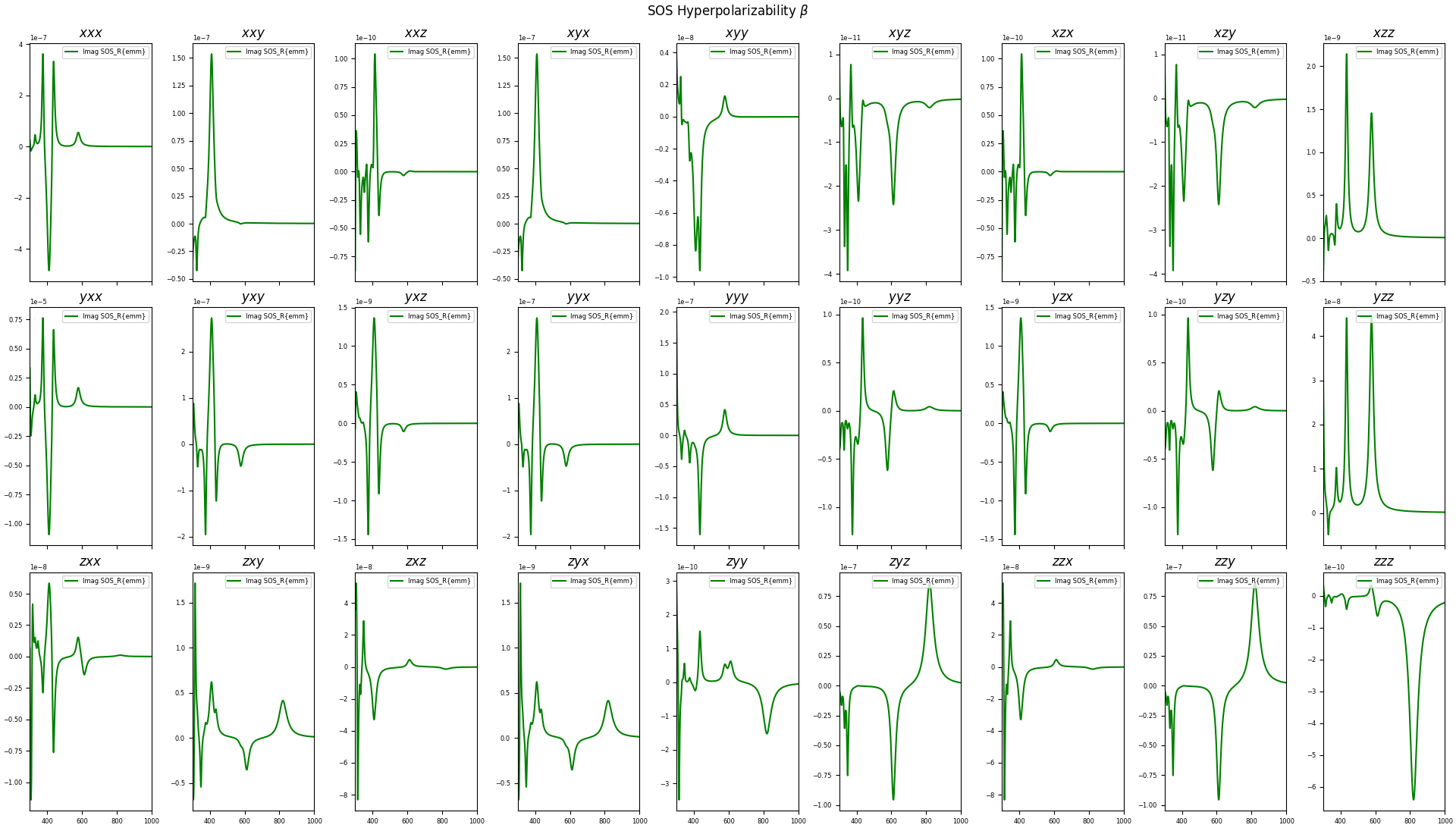}
   \caption{Calculated first hyperpolarizability tensors $Im(\beta_{emm})$ using SOS approach for the BODIPY molecule.}
    \label{fig:BODIPY_beta_emm_imag_R}
\end{figure*}


\begin{figure*}[htbp]
    \centering
\includegraphics[width=1.0\linewidth]{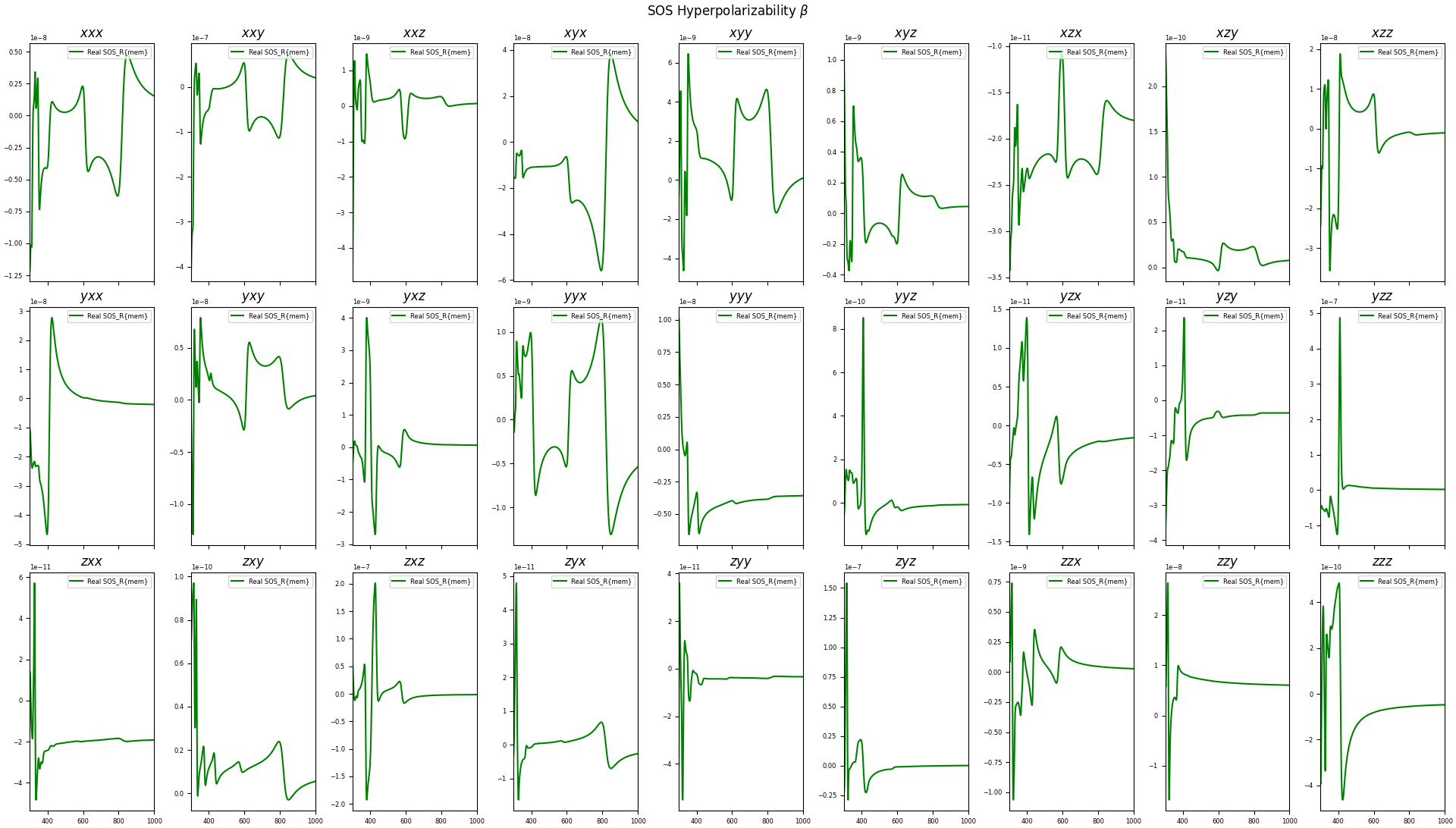}
   \caption{Calculated first hyperpolarizability tensors $Re(\beta_{mem})$ using SOS approach for the BODIPY molecule.}
    \label{fig:BODIPY_beta_mem_real_R}
\end{figure*}

\begin{figure*}[htbp]
    \centering
\includegraphics[width=1.0\linewidth]{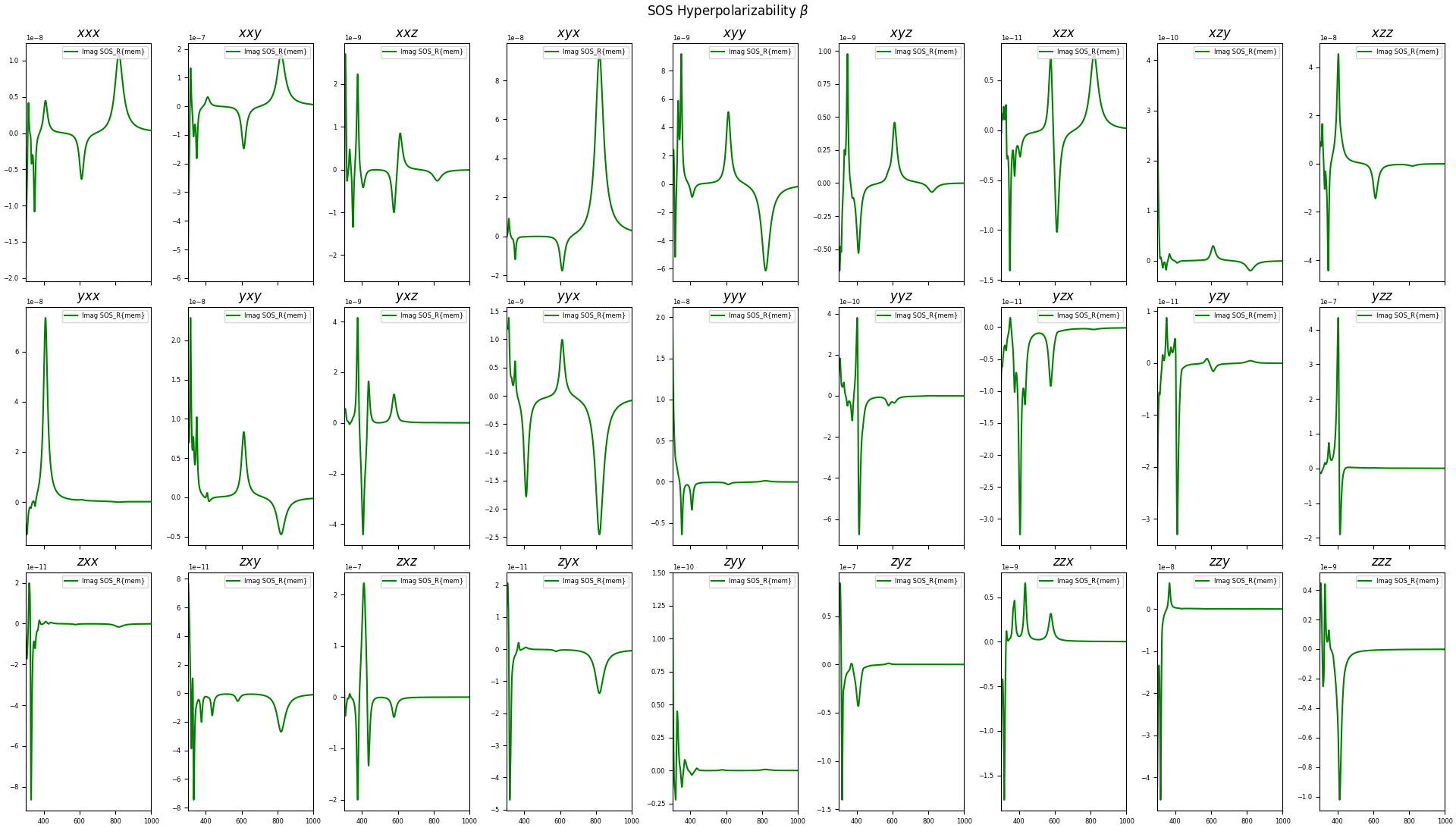}
   \caption{Calculated first hyperpolarizability tensors $Im(\beta_{mem})$ using SOS approach for the BODIPY molecule.}
    \label{fig:BODIPY_beta_mem_imag_R}
\end{figure*}


\begin{figure*}[htbp]
    \centering
\includegraphics[width=1.0\linewidth]{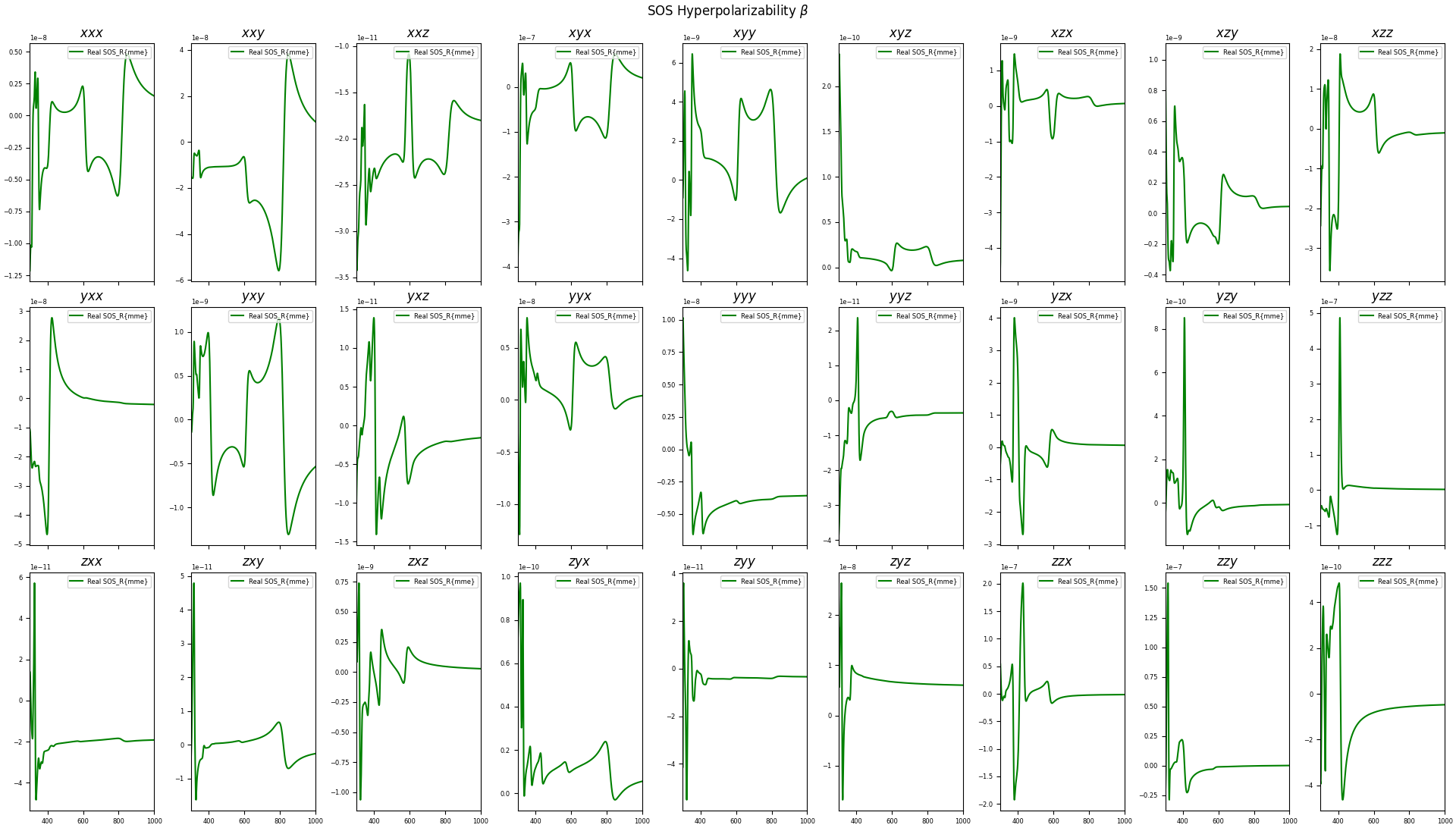}
   \caption{Calculated first hyperpolarizability tensors $Re(\beta_{mme})$ using SOS approach for the BODIPY molecule.}
    \label{fig:BODIPY_beta_mme_real_R}
\end{figure*}

\begin{figure*}[htbp]
    \centering
\includegraphics[width=1.0\linewidth]{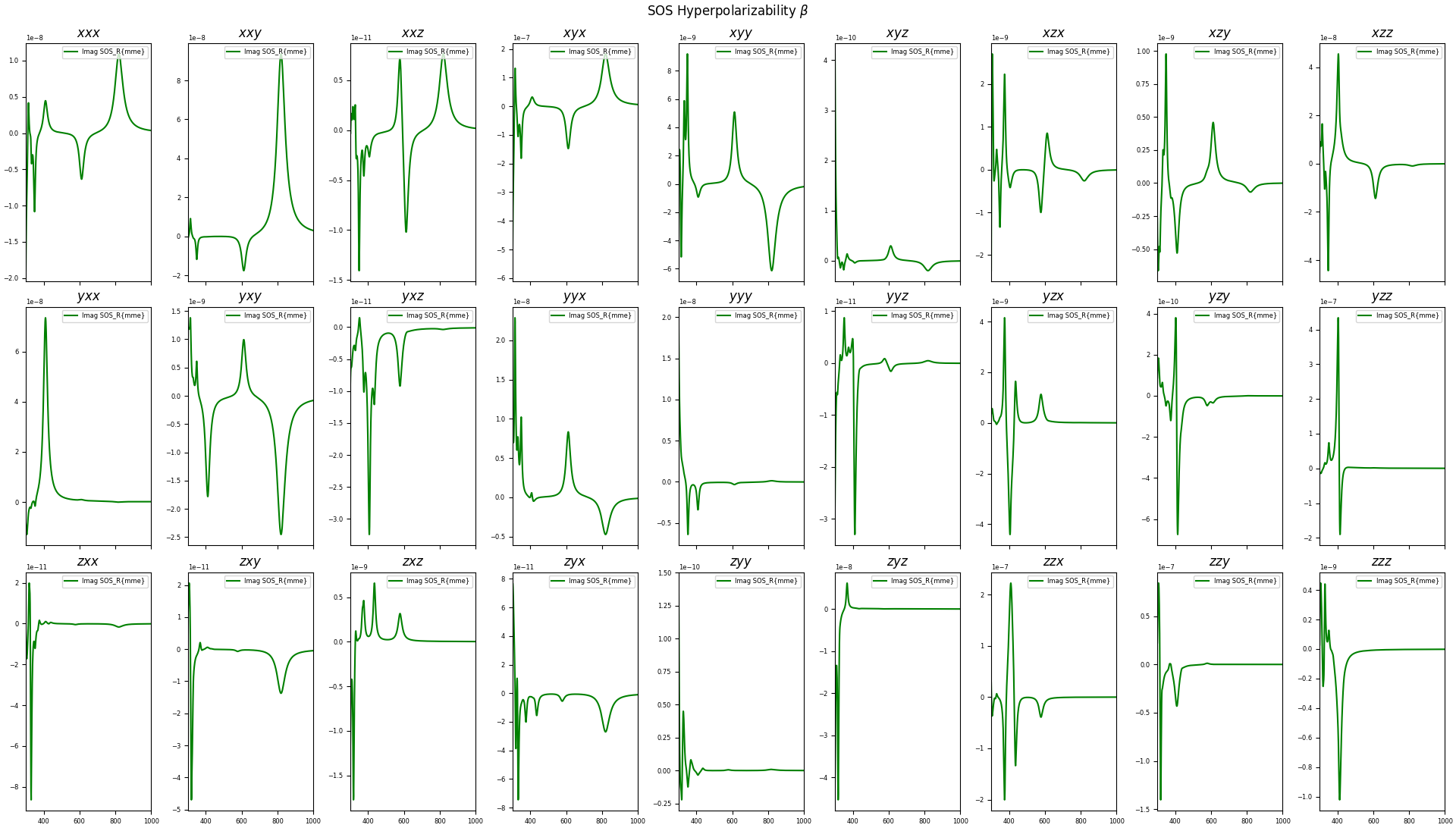}
   \caption{Calculated first hyperpolarizability tensors $Im(\beta_{mme})$ using SOS approach for the BODIPY molecule.}
    \label{fig:BODIPY_beta_mme_imag_R}
\end{figure*}


\begin{figure*}[htbp]
    \centering
\includegraphics[width=1.0\linewidth]{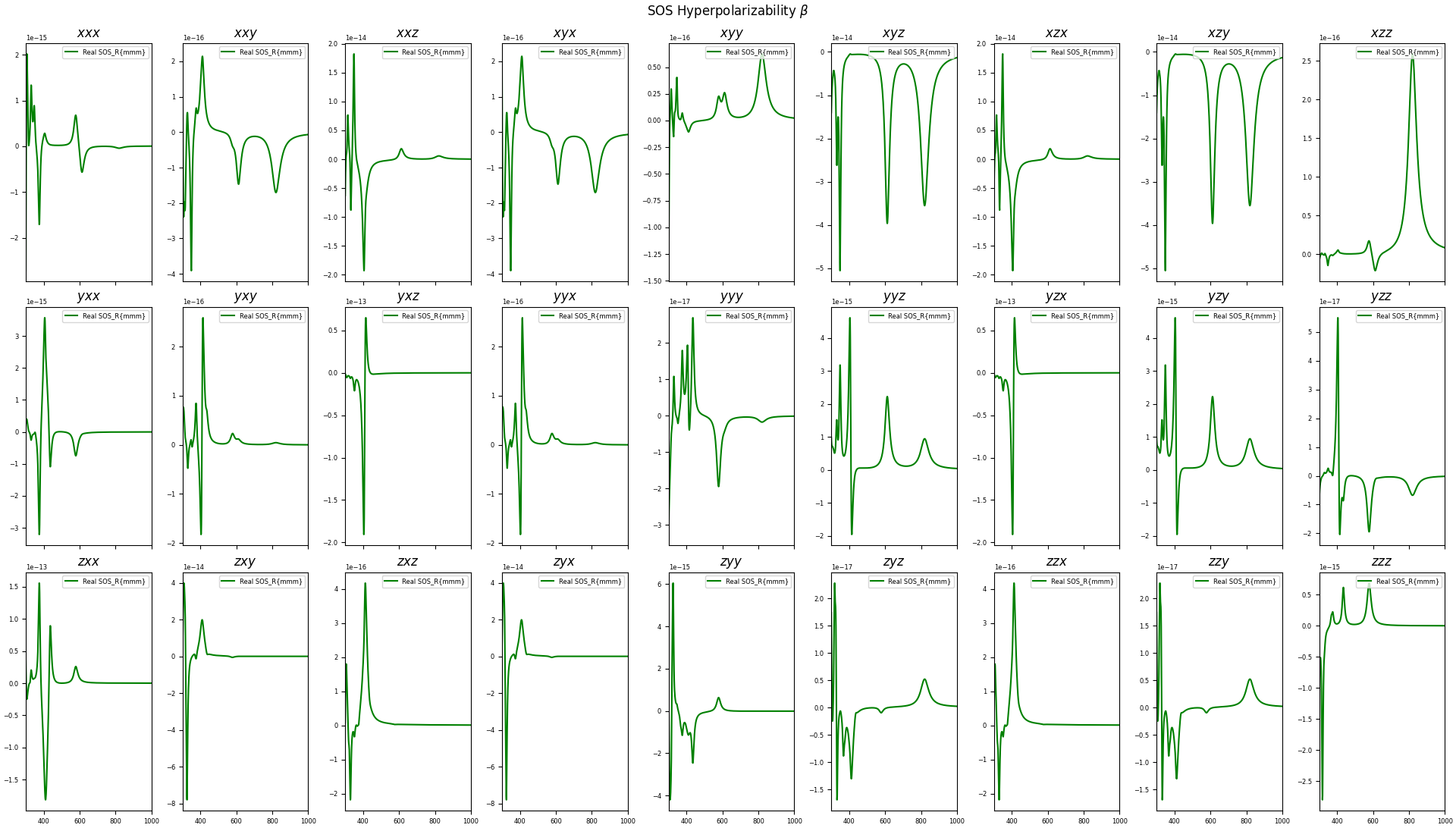}
   \caption{Calculated first hyperpolarizability tensors $Re(\beta_{mmm})$ using SOS approach for the BODIPY molecule.}
    \label{fig:BODIPY_beta_mmm_real_R}
\end{figure*}

\begin{figure*}[htbp]
    \centering
\includegraphics[width=1.0\linewidth]{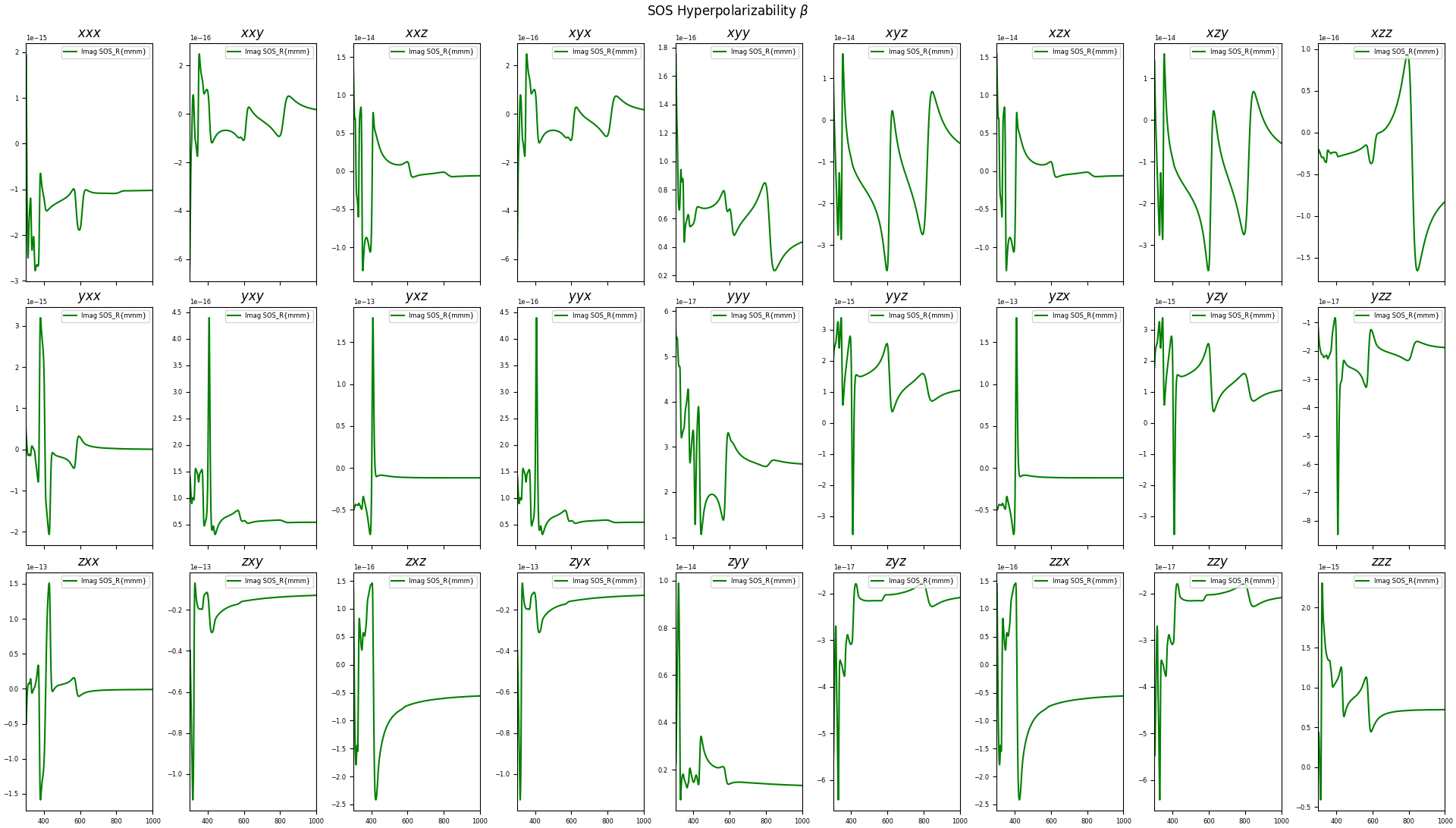}
   \caption{Calculated first hyperpolarizability tensors $Im(\beta_{mmm})$ using SOS approach for the BODIPY molecule.}
    \label{fig:BODIPY_beta_mmm_imag_R}
\end{figure*}

\subsection{Damped sum-over-state approach for the two-photon absorption}

To investigate if there will be a significant impact on the second harmonic generation photon count of circularly polarized two-photon absorption (TPA) process compared to the SHG at the resonances, we needed to calculate the TPA cross-sections of circularly polarized photons $\sigma_{TPA}^{\mathrm{circ.}}$. However, a nonlinear response theory tends to significantly overestimate the TPA cross-sections of high-energy states, especially when there is a resonance of one- and two-photon states. To mitigate this overestimation, taking into account such unrealistically high values of TPA cross-section, we used a damped sum-over-states for transition tensor expression to calculate two-photon transition tensor elements $S_{fi}^{ab}(\omega)$ between the initial state $i$ and final state $f$ \cite{10.1039/c7sc00968b}:
\begin{dmath}\label{eq:TPA_S}
$$S_{fi}^{ij}(\omega) = \frac{1}{2} \sum_{n} \left[ \frac{\mu_{fn}^{i}\mu_{ni}^{j}}{\omega_n-\omega_i-\omega+i\Gamma_n} + \frac{\mu_{fn}^{j}\mu_{ni}^{i}}{\omega_n-\omega_i-\omega+i\Gamma_n} \right]$$\,,
\end{dmath}
where $\omega$ is a fundamental photon frequency and $\Gamma_n = 0.0002~\mathrm{eV} = 0.000007349866~\mathrm{Hartree}$ for CHBrClF and BINOL and $\Gamma_n = 0.00007~\mathrm{eV} = 0.000002572453~\mathrm{Hartree}$ for BODIPY. These damping values were enough to reduce the calculated TPA cross-sections by at least three orders of magnitude for the high-energy resonances, while still obtaining all positive cross-sections for all TPA absorption transitions.  

Finally, the circularly polarized TPA cross-sections $\sigma_{TPA}^{\mathrm{circ.}}$ in SI units were calculated from transition strengths $\delta_{TPA}^{\mathrm{circ.}}(\omega)$ using the following relations:
\begin{dmath}\label{eq:TPA_sigma}
$$\sigma_{TPA}^{\mathrm{circ.}} = \frac{4\pi^{3}\times10^{50}\times\alpha\times a_{0}^{5} \times \omega^{2}}{c*100} \delta_{TPA}^{\mathrm{circ.}}$$
\end{dmath}
where:
$\alpha = 0.0072973525643$ is a fine constant, $a_0 = 5.29177210544\times10^{-9} cm$ is the Bohr radius, and $c$ is the speed of light. 

The transition strengths $\delta_{TPA}^{\mathrm{circ.}}$ for two co-rotating parallel circularly polarized incident photons can be calculated as\cite{FGH, FGH2}:
\begin{dmath}\label{eq:TPA_detla}
$$\delta_{TPA}^{\mathrm{circ.}} = -2dF+3dG+3dF$$
\end{dmath}
where $dF$, $dG$ and $dH$ are calculated from damped two-photon transition tensors $S_{fi}^{ij}$ as presented above:   
\begin{dmath}\label{eq:TPA_dF}
$$dF = \frac{1}{15} \sum_{i,j} S_{fi}^{ii} S_{fi}^{jj}$$  \\
\end{dmath}
\vspace{-1.5cm}
\begin{dmath}\label{eq:TPA_dG}
$$dG = \frac{1}{15} \sum_{i,j} S_{fi}^{ij} S_{fi}^{ij}$$ \\
\end{dmath}
\vspace{-1.5cm}
\begin{dmath}\label{eq:TPA_dH}
$$dH = \frac{1}{15} \sum_{i,j} S_{fi}^{ij} S_{fi}^{ji}$$\,. \\
\end{dmath}
The final TPA spectra were obtained by applying a Lorentzian line shape with 0.1 eV broadening for a half-width at half maximum to each two-photon transition cross-section $\sigma_{TPA}^{\mathrm{circ.}}$ and summing up all contributions. 

\subsection{Conversion factors for the dynamic polarizabilities and the first hyperpolarizabilities}
The first hyperpolarizability tensors are calculated using TURBOMOLE ($\beta_{eee}$) and the sum-over-state approach ($\beta_{eem}$, $\beta_{eme}$, $\beta_{mee}$, $\beta_{emm}$, $\beta_{mem}$, $\beta_{mme}$, $\beta_{mmm}$) in atomic units. In our multiscale approach, we have to convert the atomic units of the hyperpolarizability to the International System of Units (SI). 

However, we only found conversion factors for some first hyperpolarizability tensors previously reported in the literature, but not all of them. Thus, here we present a simple scheme that allows one to readily determine conversion factors between atomic units and SI units for any order of the hyperpolarizability (first - $\beta$, second - $\gamma$, third - $\delta$, etc.). 

Starting with the linear polarizabilities - $\alpha$, the tensor consists of the two fields, one incident and one scattered ($\alpha_{ee}$, $\alpha_{em}$, and $\alpha_{mm}$) that can be either electric (e) or magnetic field (m). 

In such a case, one can write down the conversion factor for each field component in the tensor and then multiply them together as many times as there are fields to obtain the full factor. 
Generally, for the electric field, it would be:
\begin{equation}\label{e_field_conv}
\frac{ea_0}{\sqrt[n]{E_h^{n-1}}}\,,
\end{equation}
where $e=1.602176634\times10^{-19} \mathrm{C}$ is the electron charge, $a_{0}=5.291772109247\times10^{-11} \mathrm{m}$ is the Bohr radius, $E_{h} =4.359744722206048\times10^{-18}$ is the Hartree energy in Joules, and $n$ is the total number of fields in the specific tensor.
Equivalently, for the magnetic field component, the conversion factor is:
\begin{equation}\label{m_field_conv}
\frac{2\mu_{B}}{\sqrt[n]{E_h^{n-1}}}\,,
\end{equation}
where $\mu_{B}=9.274010065779\times10^{-24} \mathrm{J/T}$ is the Bohr magneton.

For example, the conversion factor for the polarizability $\alpha_{ee}$, where $n=2$, is: 
\begin{equation}\label{alpha_ee_conv}
\frac{ea_0}{\sqrt{E_h}}\frac{ea_0}{\sqrt{E_h}}=\frac{e^2{a_{0}}^2}{E_h}=1.6487772744924116\times10^{-41} \mathrm{C^2 m^2 J^{-1}}\,.
\end{equation}
Equivalently, for $\alpha_{em}$ and $\alpha_{me}$ we have:
\begin{equation}\label{alpha_em_conv}
\frac{ea_0}{\sqrt{E_h}}\frac{2\mu_{B}}{\sqrt{E_h}}=\frac{2e{a_{0}}\mu_{B}}{E_h}=3.607015634068456\times10^{-35} \mathrm{C^2m^3s^{-1}J^{-1}}\,,
\end{equation}
as well as for $\alpha_{mm}:$
\begin{equation}\label{alpha_mm_conv}
\frac{2\mu_{B}}{\sqrt{E_h}}\frac{2\mu_{B}}{\sqrt{E_h}}=\frac{4\mu_{B}^2}{E_h}=7.891036579467451\times10^{-29} \mathrm{C^2m^4s^{-2}J^{-1}}\,.
\end{equation}

For the first hyperpolarizability tensors $\beta$, we have three fields, thus $n=3$. The conversion factors for an individual electric and magnetic field will be
\begin{equation}\label{beta_e_field_conv}
\frac{ea_0}{\sqrt[3]{E_h^{2}}}
\end{equation}
and 
\begin{equation}\label{beta_m_field_conv}
\frac{2\mu_{B}}{\sqrt[3]{E_h^{2}}}\,.
\end{equation}
The total conversion factor for $\beta_{eee}$ is:
\begin{equation}\label{beta_eee_conv}
\frac{ea_0}{\sqrt[3]{E_h^{2}}}\frac{ea_0}{\sqrt[3]{E_h^{2}}}\frac{ea_0}{\sqrt[3]{E_h^{2}}}=\frac{e^3{a_0}^3}{E_h^{2}}=3.206361306494524\times10^{-53} \mathrm{C^3m^3J^{-2}}\,.
\end{equation}
The factors for tensors $\beta_{eem}$, $\beta_{eme}$, and $\beta_{mee}$ are the same:
\begin{equation}\label{beta_one_m_conv}
\frac{ea_0}{\sqrt[3]{E_h^{2}}}\frac{ea_0}{\sqrt[3]{E_h^{2}}}\frac{2\mu_B}{\sqrt[3]{E_h^{2}}}=\frac{2e^2{a_0}^2\mu_B}{E_h^{2}}=7.014528608515908\times10^{-47} \mathrm{C^3m^4s^{-1}J^{-2}}\,.
\end{equation}
The conversion factors for the first hyperpolarizability tensors with two magnetic components $\beta_{emm}$, $\beta_{mem}$, and $\beta_{mme}$ are:
\begin{equation}\label{beta_two_m_conv}
\frac{ea_0}{\sqrt[3]{E_h^{2}}}\frac{2\mu_B}{\sqrt[3]{E_h^{2}}}\frac{2\mu_B}{\sqrt[3]{E_h^{2}}}=\frac{4e{a_0}{\mu_B}^2}{E_h^{2}}=1.5345622934017327\times10^{-40} \mathrm{C^3m^5s^{-2}J^{-2}}\,.
\end{equation}
Finally, the conversion factor for the first hyperpolarizability tensor with all three magnetic components $\beta_{mmm}$ is:
\begin{equation}\label{beta_three_m_conv}
\frac{2\mu_B}{\sqrt[3]{E_h^{2}}}\frac{2\mu_B}{\sqrt[3]{E_h^{2}}}\frac{2\mu_B}{\sqrt[3]{E_h^{2}}}=\frac{8{\mu_B}^3}{E_h^{2}}=3.357148518107787\times10^{-34} \mathrm{C^3m^6s^{-3}J^{-2}}\,.
\end{equation}

The extended scheme allows one to systematically calculate conversion factors between atomic units and SI units for any higher-order hyperpolarizability tensors. The following table summarizes all conversions up to the third hyperpolarizability tensors, e.g., $\alpha$, $\beta$, $\gamma$, and $\delta$.

\begin{adjustbox}{angle=90}
\fontsize{13pt}{20pt}\selectfont
\begin{tabular}{|c|c|c|}
\hline
Tensor & Value & Units \\ \hhline{|=|=|=|}
$\alpha_{ee}$~\cite{10.1021/cr00025a001} & $1.6487772744924116\times10^{-41}$ & $\mathrm{C^2 m^2 J^{-1}}$ \\ 
$\alpha_{em}$, $\alpha_{me}$~\cite{https://doi.org/10.1002/qua.24930} & $3.607015634068456\times10^{-35}$ & $\mathrm{C^2m^3s^{-1}J^{-1}}$ \\
$\alpha_{mm}$~\cite{10.1063/5.0019937} & $7.891036579467451\times10^{-29}$ & $\mathrm{C^2m^4s^{-2}J^{-1}}$ \\ \hhline{|=|=|=|}
$\beta_{eee}$~\cite{10.1021/cr00025a001} & $3.206361306494524\times10^{-53}$ & $\mathrm{C^3m^3J^{-2}}$ \\
$\beta_{eem}$, $\beta_{eme}$, $\beta_{mee}$~\cite{https://doi.org/10.1002/bbpc.19890930621,10.1063/1.480118} & $7.014528608515908\times10^{-47}$ & $\mathrm{C^3m^4s^{-1}J^{-2}}$ \\
$\beta_{emm}$, $\beta_{mem}$, $\beta_{mme}$ & $1.5345622934017327\times10^{-40}$ & $\mathrm{C^3m^5s^{-2}J^{-2}}$ \\
$\beta_{mmm}$ & $3.357148518107787\times10^{-39}$ & $C^3m^6s^{-3}J^{-2}$ \\ \hhline{|=|=|=|}
$\gamma_{eeee}$~\cite{10.1021/cr00025a001} & $6.235379991485072\times10^{-65}$ & $\mathrm{C^4m^4J^{-3}}$ \\
$\gamma_{eeem}$, $\gamma_{eeme}$, $\gamma_{emee}$, $\gamma_{meee}$ & $1.3641086313837235\times10^{-58}$ & $\mathrm{C^4m^5s^{-1}J^{-3}}$ \\
$\gamma_{eemm}$, $\gamma_{emem}$, $\gamma_{meem}$, $\gamma_{emme}$, $\gamma_{meme}$, $\gamma_{mmee}$~\cite{https://doi.org/10.1002/bbpc.19890930621,10.1063/1.480118} & $2.984248531375219\times10^{-52}$ & $\mathrm{C^4m^6s^{-2}J^{-3}}$ \\
$\gamma_{emmm}$, $\gamma_{memm}$, $\gamma_{mmem}$, $\gamma_{mmme}$ & $6.5286144315217434\times10^{-46}$ & $\mathrm{C^4m^7s^{-3}J^{-3}}$ \\
$\gamma_{mmmm}$ & $1.428259273560982\times10^{-39}$ & $\mathrm{C^4m^8s^{-4}J^{-3}}$ \\ \hhline{|=|=|=|}
$\delta_{eeeee}$ & $1.2125883492749522\times10^{-76}$ & $\mathrm{C^5m^5J^{-4}}$ \\
$\delta_{eeeem}$, $\delta_{eeeme}$, $\delta_{eemee}$, $\delta_{emeee}$, $\delta_{meeee}$ & $2.652768934403544\times10^{-70}$ & $\mathrm{C^5m^6s^{-1}J^{-4}}$ \\
$\delta_{eeemm}$, $\delta_{eemem}$, $\delta_{emeem}$, $\delta_{meeem}$, $\delta_{eemme}$, $\delta_{ememe}$, $\delta_{meeme}$, $\delta_{emmee}$, $\delta_{memee}$, $\delta_{mmeee}$ & $5.803439414162509\times10^{-64}$ & $\mathrm{C^5m^7s^{-2}J^{-4}}$ \\
$\delta_{eemmm}$, $\delta_{ememm}$, $\delta_{meemm}$, $\delta_{emmem}$, $\delta_{memem}$, $\delta_{mmeem}$, $\delta_{emmme}$, $\delta_{memme}$, $\delta_{mmeme}$, $\delta_{mmmee}$ & $1.2696133687733936\times10^{-57}$ & $\mathrm{C^5m^8s^{-3}J^{-4}}$ \\
$\delta_{emmmm}$, $\delta_{memmm}$, $\delta_{mmemm}$, $\delta_{mmmem}$, $\delta_{mmmme}$ & $2.777522071195328\times10^{-51}$ & $\mathrm{C^5m^9s^{-4}J^{-4}}$ \\
$\delta_{mmmmm}$ & $6.076360761253237\times10^{-45}$ & $\mathrm{C^5m^10s^{-5}J^{-4}}$ \\ \hline
\end{tabular}
\end{adjustbox}

\newpage
\bibliography{suppl}